\documentclass[11pt,a4paper]{article}

\usepackage{mathtools}
\usepackage{amssymb}

\usepackage[
    a4paper,
    margin=2.5cm,
    headheight=16pt,
    headsep=15pt
]{geometry}

\usepackage{graphicx}
\graphicspath{{Images/}}

\usepackage{caption}
\usepackage{subfig}
\usepackage{overpic}

\usepackage{tabularx}
\usepackage{booktabs}

\usepackage{algorithm}
\usepackage{algpseudocode}

\usepackage[authoryear,round,sort]{natbib}

\usepackage{authblk}

\usepackage{xcolor}

\usepackage{fancyhdr}

\fancypagestyle{firstpage}{
    \fancyhf{}
    \fancyhead[C]{\small\textbf{\textit{
        Non-peer-reviewed preprint submitted for consideration}}}
    \fancyfoot[C]{\thepage}
    
}

\usepackage{xcolor}
\usepackage[urlcolor=blue]{hyperref}

\title{A GPU-Accelerated Non-Periodic Spectral Boundary Integral Equation Method for Three-Dimensional Earthquake-Cycle Simulations}

\author[1]{Anubhav Roy}
\author[1,2]{Federico Ciardo}
\author[3,4]{Pierre Romanet}

\affil[1]{\small Department of Civil and Environmental Engineering,
Northwestern University, Evanston, IL, USA}

\affil[2]{\small Theoretical and Applied Mechanics,
Northwestern University, Evanston, IL, USA}

\affil[3]{\small Observatoire de la Côte d'Azur,
Université Côte d'Azur, CNRS, IRD, Géoazur, Valbonne, France}

\affil[4]{\small SAR, Cerema, Valbonne, France}

\date{}

\begin{document}
\maketitle

\thispagestyle{firstpage}

\begin{abstract}
Conventional periodic spectral boundary integral equation methods (SBIEMs) for fully dynamic simulations of sequences of earthquakes and aseismic slip (SEAS) require enlarged Fourier domains to suppress artificial fault-replica interactions. Their temporal kernels have infinite support, and the histories are typically truncated to control computational and storage costs. Building on the formulation of \citet{cochard_spectral_1997}, we implement and verify a three-dimensional non-periodic SBIEM for finite planar faults and clarify its connection with the classical periodic formulation.
The non-periodic formulation eliminates replica interactions while preserving Fourier-space diagonalization. Its auxiliary Fourier domain is twice the physical fault dimensions in each in-plane direction, and its modal kernels have exact, mode-independent finite temporal support. We develop robust procedures for evaluating and pre-integrating the mode-II and mode-III kernels, using analytical limits and Taylor expansions to treat removable singularities and numerically ill-conditioned expressions. The finite-memory structure is combined with GPU parallelization to accelerate computations across earthquake-cycle time scales. During slow deformation, when the adaptive time step spans the memory window, the adopted discrete slip-history representation allows the convolution to be evaluated using pre-summed modal kernels. During rapidly accelerating and coseismic slip, the complete finite-memory convolutions are retained. Both operations are evaluated on the GPU at every Runge--Kutta stage. To our knowledge, this is the first GPU acceleration of the elastodynamic history operator in a three-dimensional fully dynamic SEAS framework. Circular-asperity simulations recover the slip regimes predicted by linear and nonlinear stability analyses, while the SCEC SEAS BP7-FD-A benchmark shows close agreement with independent solutions for on-fault slip rate and shear stress. For the tested CPU and GPU configurations, the ten-year benchmark exhibits an approximately 14.7-fold reduction in time-marching wall-clock time, excluding kernel pre-integration. A supershear rupture application further illustrates off-fault wavefield reconstruction. The resulting shear-wave Mach-front orientation is consistent with a kinematic estimate based on the apparent propagation speed of the rupture front. 
\end{abstract}

\section{Introduction}
\label{sec:Introduction}

Sequences of earthquakes and aseismic slip (SEAS) arise from the coupled evolution of frictional deformation on geological faults and elastic deformation of the surrounding crust over widely different spatial and temporal scales. Numerical models must therefore resolve localized frictional processes over sub-meter to meter scales, earthquake nucleation over larger fault patches, and rupture propagation across faults extending for tens to hundreds of kilometers. At the same time, they must span tectonic loading and creep over years to centuries, as well as dynamic rupture occurring over seconds or fractions of a second \citep{tse_crustal_1986,rice_spatio-temporal_1993,lapusta_elastodynamic_2000}. Resolving these processes within a common framework is central to SEAS modeling, because the stress and state conditions preceding an earthquake emerge naturally from the preceding seismic and aseismic evolution.

Such models not only provide a physics-based framework for investigating long-term fault behavior and interpreting constraints from paleoseismic observations, but also allow increasingly detailed near-fault seismic and geodetic measurements to be related to the underlying rupture processes at much shorter time scales. This requires numerical formulations capable of resolving both the evolving frictional conditions on the fault and the surrounding elastodynamic response.

Geological faults are commonly idealized as lower-dimensional interfaces embedded within an elastic continuum. In many dynamic-rupture and earthquake-cycle models, the surrounding host rock is assumed to remain homogeneous, isotropic, and linear elastic, while frictional and other inelastic processes are localized on the fault interfaces through appropriate constitutive laws. A variety of numerical approaches have been developed to model such systems. Volume-discretization methods, including Finite-Difference, Finite-Element, and Virtual Element Method, offer substantial flexibility for incorporating material heterogeneity, nonlinear bulk rheology, distributed off-fault deformation, and complex fault geometries \citep{luo_3d_2020,zhang_mixed-flux-based_2023,uphoff_discontinuous_2023,droniou_bubble_2024}. Hybrid approaches that combine volume discretization near the fault with spectral boundary-integral treatments of the surrounding medium have also been developed, allowing localized heterogeneity or nonlinear deformation to be represented while retaining some of the efficiency of interface-based methods \citep{albertini_threedimensional_2021}. These approaches, however, require discretization of at least part of the surrounding rock volume.

Boundary Integral Equation Methods (BIEMs) provide an attractive alternative when the host medium can be treated as linear elastic. By exploiting analytical fundamental solutions, the governing equations in the bulk are reformulated as integral equations posed only on the fault interfaces \citep{bonnet_boundary_1999}. The spatial dimensionality of the problem is therefore reduced by one, while the response of the surrounding unbounded medium is represented analytically. This has motivated extensive use of BIEMs for earthquake-cycle simulations, particularly under the quasi-dynamic approximation, in which elastostatic interactions are supplemented by a local radiation-damping term to approximate inertial effects \citep{rice_spatio-temporal_1993}.

Quasi-dynamic BIEMs have enabled increasingly large and geometrically complex three-dimensional earthquake-cycle simulations. Spectral formulations have been developed for configurations retaining translational invariance, such as multiple parallel faults \citep{barbot_spectral_2021}. More general boundary-element formulations allow complex three-dimensional fault geometries to be represented, although the resulting dense elastic interaction operators require additional acceleration strategies, including fast-multipole and hierarchical-matrix techniques \citep{tullis1999application,romanet_fast_2018,thompson_boundary_2019,ozawa_large-scale_2023}. More recently, \citet{cheng_fastdash_2025} introduced \texttt{FASTDASH}, a three-dimensional quasi-dynamic BEM framework for complex fault systems accelerated through hierarchical matrices, while GPU acceleration has also been incorporated into three-dimensional quasi-dynamic earthquake-cycle simulations \citep{tang_pyquake3d_2025}. Related developments have further expanded the capabilities of three-dimensional boundary-element formulations for frictional and tensile-fracture problems \citep{lecampion_three_2027}. Quasi-dynamic BIEM simulations have also reproduced emergent statistical properties of earthquake sequences, including Gutenberg--Richter scaling, Omori and inverse-Omori laws, and moment--duration scaling \citep{almakari_fault_2026}. These developments demonstrate the growing maturity and efficiency of quasi-dynamic BIEMs for earthquake-cycle simulations on complex fault systems.

The quasi-dynamic approximation, however, does not resolve the complete wave-mediated stress transfer associated with inertia. Fully dynamic BIEMs retain the complete elastodynamic response, but at a substantially greater computational cost. In a conventional space--time BIEM, the traction on the fault is expressed through a convolution of the elastodynamic Green's function with the fault-slip history, involving both an integration over the fault surface and a convolution in time. Direct evaluation therefore requires repeated application of dense, history-dependent operators and becomes particularly expensive in three dimensions.

For planar faults embedded in homogeneous media, spectral BIEMs provide a much more efficient alternative. The pioneering formulations of \citet{geubelle_spectral_1995} and \citet{perrin_self-healing_1995} showed that translational invariance along the fault allows the spatial convolution to be diagonalized in Fourier space. The resulting Spectral Boundary Integral Equation Method (SBIEM) replaces dense spatial matrix--vector operations by independent modal calculations combined with Fast Fourier Transforms (FFTs), while retaining the temporal convolutions required by elastodynamics. This approach was subsequently applied to simulations spanning earthquake nucleation and dynamic rupture \citep{lapusta_elastodynamic_2000} and extended to fully dynamic three-dimensional earthquake cycles by \citet{lapusta_three-dimensional_2009}.

The SBIEM framework has since been extended in several directions. \citet{geubelle_numerical_1997} and \citet{breitenfeld_numerical_1998} considered dynamic rupture along interfaces separating dissimilar elastic solids, while \citet{gupta_spectral_2024} developed spectral formulations for two- and three-dimensional dynamic slip rupture at bimaterial interfaces. Spectral boundary-integral methods have also been extended to poroelastic media, including coupled fault slip, fluid flow, dilatancy, and compaction \citep{heimisson_spectral_2022,noda_dynamic_2022}. \citet{romanet_fully_2021} extended periodic SBIEM to mildly non-planar faults through a small-slope approximation, allowing fully dynamic earthquake-cycle simulations on rough and curved faults while retaining the efficiency of the spectral formulation. The continuing development of SBIEMs is also reflected in open-source computational libraries. \citet{kammer_uguca_2021} developed \texttt{UGUCA}, a parallel C++ implementation for dynamic fracture and friction along planar interfaces, while \citet{roch_cracklet_2022} introduced \texttt{cRacklet} for dynamic interfacial rupture simulations.

Despite their computational efficiency, conventional SBIEMs have an important limitation. The discrete Fourier representation implicitly embeds the physical domain within an infinite periodic array of identical replicas. Elastodynamic disturbances generated on neighboring replicas may therefore reach the physical fault and contaminate the solution. In conventional implementations, these artificial interactions are suppressed by enlarging the Fourier domain so that the replicas remain sufficiently far from the physical fault over the time interval of interest. This requires discretizing a domain substantially larger than the fault itself.

\citet{noda_dynamic_2021} quantified this effect for a two-dimensional earthquake-sequence problem. For the configuration considered there, a replication distance of four fault lengths still produced an error of approximately $0.7\%$ in the earthquake recurrence interval, whereas reducing the error below $0.1\%$ required a replication distance exceeding ten fault lengths. The computational penalty becomes more severe in three dimensions because increasing the replication distance enlarges the Fourier domain in both in-plane directions. The number of additional grid points, and therefore the associated memory and computational cost, consequently grows quadratically with the replication distance.

An exact alternative was introduced by \citet{cochard_spectral_1997}, who derived a spectral boundary-integral formulation for a finite rectangular fault without spatial replication. Rather than suppressing artificial replica interactions by increasing their separation, the formulation modifies the elastodynamic convolution kernels so that the response of the isolated finite fault is recovered directly. The required auxiliary Fourier domain is only twice the physical fault dimension in each in-plane direction. Moreover, the resulting kernels have exact finite temporal support, eliminating the need for approximate long-time truncation of the elastodynamic histories.

\citet{noda_dynamic_2021} subsequently developed a two-dimensional earthquake-sequence implementation that combines a non-periodic elastostatic contribution with a temporally truncated dynamic contribution constructed using an auxiliary domain. \citet{ciardo_divideandconquer_2026} also employed non-replicating spectral self-interactions within a hybrid two-dimensional antiplane framework for fully dynamic earthquake sequences. These developments motivate implementation of the complete three-dimensional non-periodic shear kernels for simulations spanning seismic and aseismic slip.

The extension from two to three dimensions is not simply an increase in the number of degrees of freedom. In two dimensions, the non-periodic construction involves a single spatial coordinate and a shifted integration interval, whereas in three dimensions the integration domain is rectangular and the expanding elastodynamic causality cone successively intersects its edges and corners. This produces multiple analytical branches of the convolution kernels and several limiting cases that must be treated carefully for robust numerical evaluation. Moreover, three-dimensional shear slip has two in-plane components, so that mode-II and mode-III contributions are coupled through the spectral elastodynamic operator. Each Fourier mode therefore requires four complex temporal convolutions, rather than a single scalar history operation. Finally, uniform spatial refinement increases not only the number of two-dimensional Fourier modes but also the number of time levels within the finite elastodynamic memory window. Consequently, the storage and direct evaluation of the complete three-dimensional history operator grow approximately as $\mathcal{O}(n^3)$ for an $n\times n$ spectral grid. These features make an efficient three-dimensional implementation substantially more demanding than its two-dimensional counterpart.\\

\begin{figure}[t]
  \includegraphics[width=0.8\textwidth]{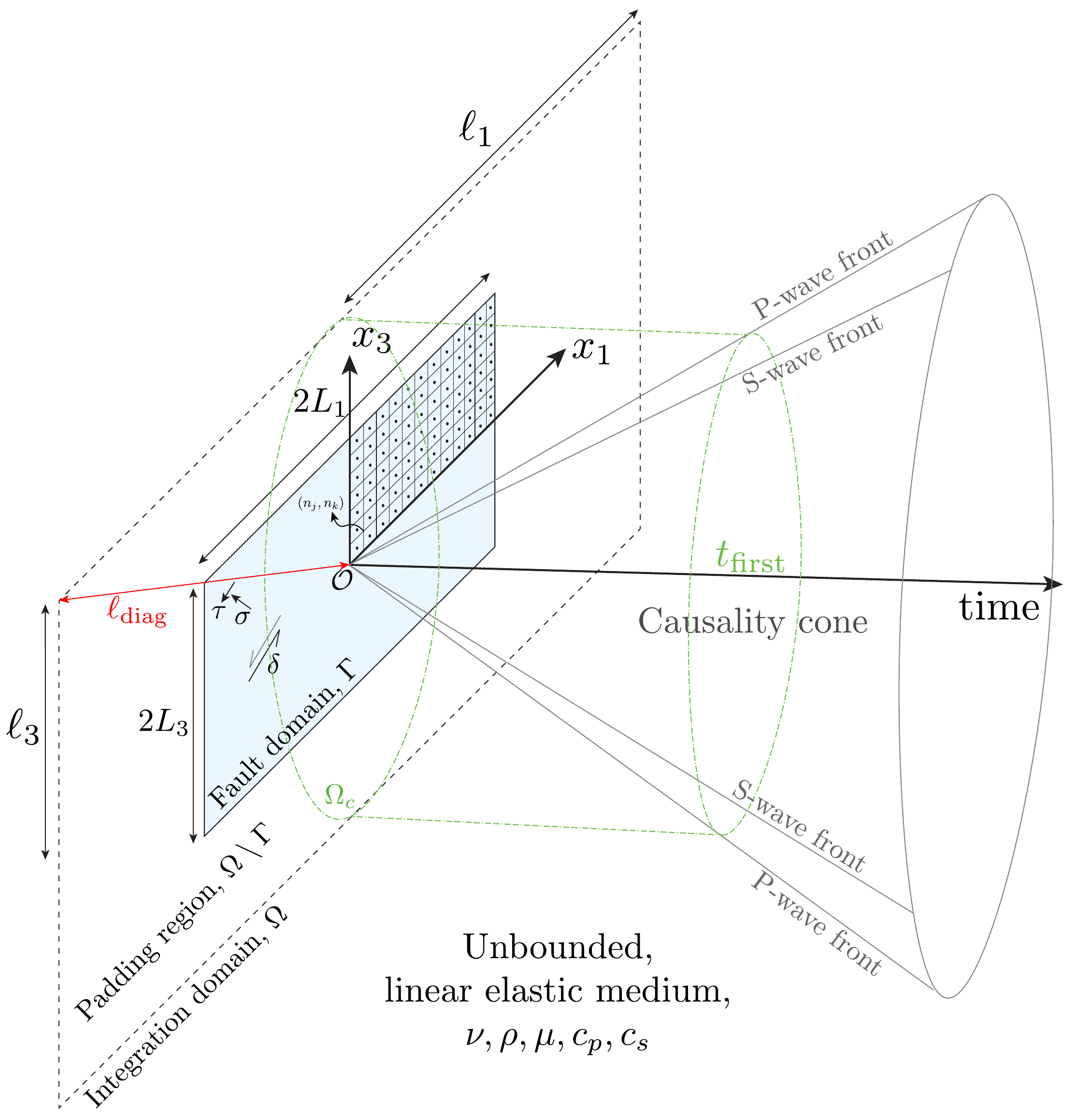}
  \caption{Geometry of the three-dimensional non-periodic spectral boundary integral formulation. The physical rectangular fault $\Gamma$, of dimensions $2L_1\times2L_3$, is embedded in an unbounded, homogeneous, isotropic, linear elastic medium. The shifted integration domain, shown here for an observation point located at the fault center, has dimensions $2\ell_1\times2\ell_3$ and includes the physical fault and the surrounding padding region. For a different observation point, the integration domain shifts so as to remain centered on that point while containing the entire physical fault. Also shown are the elastodynamic causality cone and the associated $P$- and $S$-wave fronts.}
  \label{fig:3D_fault_geometry}
\end{figure}

The principal objective of the present work is to implement and verify the three-dimensional non-periodic formulation of \citet{cochard_spectral_1997} for fully dynamic simulations of sequences of earthquakes and aseismic slip on finite planar faults. To our knowledge, this is the first implementation of their complete finite-support mode-II and mode-III kernels within a three-dimensional fully dynamic SEAS framework.

A complementary objective is to make the non-periodic construction of \citet{cochard_spectral_1997} more transparent. Starting from the classical periodic SBIEM, we revisit the derivation in a common notation and show explicitly how restricting the spatial integration to a finite domain removes artificial replica interactions while preserving Fourier-space diagonalization. We also explain how the piecewise structure and exact finite temporal support of the kernels arise from the propagation of elastic waves across the finite integration domain. This presentation clarifies the mathematical and physical basis of the formulation and provides the foundation for its numerical implementation.

The numerical developments include the evaluation of the piecewise kernel branches, analytical treatment of removable singularities and numerically ill-conditioned expressions, and kernel pre-integration for use in an adaptive earthquake-cycle solver. We further accelerate the elastodynamic history operator through GPU parallelization. The implementation exploits the finite temporal support of the three-dimensional kernels to organize the spectral slip histories in fixed-length circular buffers. Complete finite-memory convolutions are evaluated when the adaptive time step is shorter than the memory window. When the step spans the entire window, the adopted piecewise-constant history representation permits evaluation using pre-summed modal kernels. Both operations are performed on the GPU at each Runge--Kutta stage.

The implementation is assessed through two complementary verification problems. First, simulations of a circular velocity-weakening asperity are compared with the linear and nonlinear stability predictions of \citet{viesca_garagash_2025}. Second, the implementation is tested against independent solutions of the three-dimensional fully dynamic SCEC SEAS BP7-FD-A benchmark \citep{lambert_seas_nodate}. We then apply the solver to a three-dimensional supershear rupture using an image-based approximation of the free surface and reconstruct the associated off-fault elastodynamic wavefield.

\section{Formulation}

\subsection{Notation, geometry and equilibrium of forces}

Throughout this work, bold symbols denote vectors and second-order tensors. Lowercase Latin indices $j,k,l,\ldots$ take values in \{1,2,3\} unless otherwise specified, and repeated indices imply summation according to Einstein's convention. The symbol $i=\sqrt{-1}$ denotes the imaginary unit. Time derivatives are denoted by an overdot, e.g.,
$\dot{\delta}_j=\partial\delta_j/\partial t$. Superscripts $(\cdot)^+$ and $(\cdot)^-$ indicate quantities evaluated on the positive and negative sides of the fault, respectively.

We consider a planar fault surface embedded in a three-dimensional, unbounded, homogeneous, isotropic and linear elastic medium of density $\rho$, shear modulus $\mu$, and Poisson's ratio $\nu$ (see Fig.~\ref{fig:3D_fault_geometry}). The shear and compressional wave speeds are given by
\begin{equation}
c_s=\sqrt{\frac{\mu}{\rho}},
\qquad
c_p=\sqrt{\frac{\lambda+2\mu}{\rho}},
\end{equation}
where $\lambda$ denotes Lamé's first parameter. The two wave speeds satisfy
\begin{equation}
\left(\frac{c_p}{c_s}\right)^2
=
\frac{2(1-\nu)}{1-2\nu}.
\end{equation}

We introduce a local Cartesian coordinate system attached to the fault. The $x_1$-axis is oriented along strike, the $x_3$-axis lies within the fault plane and points downdip, and the $x_2$-axis is normal to the fault plane. The fault occupies the finite rectangular domain
\begin{equation}
\Gamma=[-L_1,L_1]\times[-L_3,L_3],
\end{equation}
where $L_1$ and $L_3$ are the fault half-lengths along the strike and downdip directions, respectively. In the present formulation, the strike dimension is taken to be larger than the downdip dimension, so that $L_1\geq L_3$.

A far-field stress tensor $\Sigma_{jk}^{\infty}(x_1,x_2,x_3,t)$ is assumed to act in the elastic medium. Different tectonic regimes (e.g., normal, strike-slip, or reverse faulting) are prescribed through the principal components of $\boldsymbol{\Sigma}^{\infty}$ and their relative magnitudes. Denoting by $\mathbf{n}$ the unit normal to the fault surface, and assuming $\mathbf{n}=\mathbf{e}_2$, the background traction vector is $T_j^{\infty} = \Sigma_{jk}^{\infty}n_k$. Its tangential and normal components define the background shear and normal (compressive) tractions acting on the fault plane, denoted by $\tau_j^{\infty}(x_1,x_3,t)$ ($j=1,3$) and $\sigma^{\infty}(x_1,x_3,t)$, respectively.

Fault slip is defined as the displacement discontinuity between the two opposing fault surfaces,
\begin{equation}
\delta_j(x_1,x_3,t) = u_j^{+}(x_1,x_3,t) - u_j^{-}(x_1,x_3,t), \qquad j=1,3.
\end{equation}

The elastodynamic traction balance along the fault plane is
\begin{equation}
\tau_j(x_1,x_3,t) = \tau_j^{\infty}(x_1,x_3,t) + \Delta\tau_j(x_1,x_3,t), \qquad j=1,3,
\end{equation}
where $\tau_j$ is the total shear traction and $\Delta\tau_j$ is the traction perturbation induced by fault slip.

This perturbation consists of an instantaneous radiation-damping contribution \citep{rice_spatio-temporal_1993} and a history-dependent functional that accounts for wave-mediated interactions. Specifically,
\begin{equation}
\Delta\tau_j(x_1,x_3,t) = -\frac{\mu}{2c_s} \dot{\delta}_j(x_1,x_3,t) + f_j(x_1,x_3,t),
\label{eq:elastodynamic_equilibrium}
\end{equation}
where $\dot{\delta}_j$ denotes the slip-rate component in direction $j$.

The history-dependent functional $f_j$ couples the two in-plane slip components and contains contributions from fracture modes II and III. In the space--time domain, it is expressed as a double convolution over the fault surface and the slip-rate history. Efficient evaluation of this history-dependent operator is a central objective of the present work.

In the following subsection, we introduce the friction law governing fault slip before deriving the spectral representation of the elastodynamic functional.

\subsection{Rate-and-state friction}
\label{sec:friction}

Fault slip is governed by the classical rate-and-state friction framework of \citet{dieterich_modeling_1979,ruina_slip_1983}. Although alternative constitutive formulations have recently been proposed (e.g., \citep{barbot_rate-_2022}), the elastodynamic formulation presented below is independent of the particular friction law adopted. Let $V=\sqrt{\dot{\delta}_1^2+\dot{\delta}_3^2}$ denote the slip-rate magnitude and let $\sigma'=\sigma-p$ denote the effective normal stress, where $p$ is the pore-fluid pressure. The frictional strength is
\begin{equation}
\tau_f(V,\Theta) = f_c(V,\Theta)\,\sigma',
\label{eq:frictionStrength}
\end{equation}
where
\begin{equation}
f_c(V,\Theta) = f_0 + a\ln\left(\frac{V}{V_0}\right) + b\,\Theta,
\label{eq:frictionCoefficient}
\end{equation}
and
\begin{equation}
\Theta = \ln\left(\frac{V_0\theta}{D_c}\right)
\end{equation}
is the dimensionless logarithmic state variable. Following \citet{cortes_dual_nodate}, we evolve $\Theta$ rather than the physical state variable $\theta$. This transformation has two useful numerical properties: since $\theta = (D_c/V_0) \exp{\Theta}$, the physical state variable remains strictly positive by construction, and the logarithmic transformation compresses the large dynamic range of $\Theta$ into a much narrower range.

Here, $a$ and $b$ are the direct- and evolution-effect parameters, respectively, $V_0$ is the reference slip rate, $f_0$ is the reference friction coefficient and $D_c$ is the characteristic slip distance.

The state variable evolves according to the Dieterich--Ruina aging law,
\begin{equation}
\frac{d\theta}{dt}
=
1-\frac{V\theta}{D_c},
\label{eq:agingLaw}
\end{equation}
which can be written equivalently in terms of $\Theta$ as
\begin{equation}
\frac{d\Theta}{dt}
=
\frac{V_0}{D_c}e^{-\Theta}
-
\frac{V}{D_c}.
\label{eq:agingLawLog}
\end{equation}

Together with the elastodynamic traction balance, the constitutive relations above govern the local evolution of fault slip. The following subsection derives the history-dependent elastodynamic functional $f_j$ through the non-periodic spectral boundary integral formulation.

\subsection{Spectral representation of the elastodynamic functional}
\label{sec:spectral}

Application of Betti's reciprocal theorem together with the elastodynamic Green's function yields the following boundary integral representation of the history-dependent functional $f_j$ appearing in Eq.~\eqref{eq:elastodynamic_equilibrium},
\begin{equation}
f_j(\mathbf{x},t)
=
\int_{-\infty}^{t}
\int_{\Gamma}
K_{jl}(\mathbf{x}-\boldsymbol{\xi},t-\theta)
\delta_l(\boldsymbol{\xi},\theta)
\,\mathrm{d}\Gamma(\boldsymbol{\xi})
\,\mathrm{d}\theta,
\label{eq:SpaceTimeConvolution}
\end{equation}
where $\mathbf{x}=(x_1,x_3)$ and $\boldsymbol{\xi}=(\xi_1,\xi_3)$ denote the observation and source points on the fault, respectively, and $K_{jl}$ is the corresponding elastodynamic traction kernel associated with the Green's function \citep{bonnet_boundary_1999}. Equation~\eqref{eq:SpaceTimeConvolution} is a double convolution in space and time that accounts for wave-mediated stress interactions throughout the slip history. Its direct numerical evaluation rapidly becomes the dominant computational cost of fully elastodynamic earthquake-cycle simulations.

The spectral boundary integral equation method (SBIEM) exploits the translational invariance of the elastodynamic operator to diagonalize the spatial convolution using the Fourier transform. The original space--time convolution is reduced to a collection of uncoupled temporal convolutions, one for each Fourier mode. The classical periodic formulation, first proposed by \citet{perrin_self-healing_1995,geubelle_spectral_1995} and summarized below, provides the starting point for the finite-support reformulation proposed later by \citet{cochard_spectral_1997}.

The fault slip is represented by the double Fourier series
\begin{equation}
\delta_j(x_1,x_3,t)
=
\sum_{n_1=-\infty}^{\infty}
\sum_{n_3=-\infty}^{\infty}
D_j(n_1,n_3,t)
e^{i(k_1x_1+k_3x_3)},
\qquad
j=1,3,
\label{eq:FourierSlip}
\end{equation}
where
\begin{equation}
k_1=\frac{2\pi n_1}{\Lambda_1},
\qquad
k_3=\frac{2\pi n_3}{\Lambda_3},
\qquad
n_1,n_3\in\mathbb{Z},
\end{equation}
are the discrete wave numbers associated with the Fourier modes $(n_1,n_3)$, while $\Lambda_1$ and $\Lambda_3$ denote the spatial periods of the Fourier representation along the strike and downdip directions, respectively.

By linearity, the elastodynamic functional admits the same spectral representation,
\begin{equation}
f_j(x_1,x_3,t)
=
\sum_{n_1=-\infty}^{\infty}
\sum_{n_3=-\infty}^{\infty}
F_j(n_1,n_3,t)
e^{i(k_1x_1+k_3x_3)}.
\label{eq:FourierFunctional}
\end{equation}

Substituting Eqs.~\eqref{eq:FourierSlip} and \eqref{eq:FourierFunctional} into Eq.~\eqref{eq:SpaceTimeConvolution}, and applying the convolution theorem to the spatial convolution, diagonalizes the elastodynamic operator with respect to the Fourier modes. The modal coefficients therefore satisfy
\begin{equation}
F_j(n_1,n_3,t)
=
-\frac{\mu c_s}{2}
A_{jl}^{\,M}(k_1,k_3)
\int_{-\infty}^{t}
C_M\!\left(qc_s(t-\theta)\right)
D_l(n_1,n_3,\theta)
\,\mathrm{d}\theta,
\label{eq:ReplicatedKernel}
\end{equation}
where $q=\sqrt{k_1^2+k_3^2}$ is the magnitude of the wave vector, $A_{jl}^{\,M}(k_1,k_3)$ are the homogeneous quadratic polynomials in the wavenumbers that describe the spatial coupling between slip and traction components for fracture mode $M$ (see Appendix~\ref{App:Appendix_A} for their expressions), and $C_M$ is the corresponding dimensionless temporal convolution kernel. The repeated indices $l$ and $M$ imply summation over the in-plane slip components $l=1,3$ and the shear fracture modes $M=2,3$, respectively. The explicit expressions for $A_{jl}^{\,M}$ and $C_M$ are provided in Appendix~\ref{App:Appendix_A}. 

Equation~\eqref{eq:ReplicatedKernel} is the fundamental relation of the classical periodic SBIEM in the displacement formulation. The spatial convolution of the original boundary integral equation has been diagonalized in Fourier space, reducing the elastodynamic problem to a set of independent one-dimensional temporal convolutions, one for each Fourier mode. An equivalent velocity formulation, expressed in terms of the spectral slip-rate coefficients $\dot{D}_l$, can be obtained by integration by parts in time \citep{geubelle_spectral_1995}. Here, we retain the displacement formulation, as it provides the natural starting point for the non-periodic construction of \citet{cochard_spectral_1997}.

The diagonalization of the spatial operator relies on representing the slip field as a Fourier series. This representation is computationally efficient, but it also imposes spatial periodicity through the Fourier basis functions. Indeed,
\begin{equation}
e^{ik_1(x_1+\Lambda_1)}
=
e^{ik_1x_1},
\qquad
e^{ik_3(x_3+\Lambda_3)}
=
e^{ik_3x_3},
\end{equation}
so that the slip field satisfies
\begin{equation}
\delta_j(x_1+\Lambda_1,x_3,t) = \delta_j(x_1,x_3,t),
\qquad
\delta_j(x_1,x_3+\Lambda_3,t) = \delta_j(x_1,x_3,t).
\end{equation}
Consequently, the classical spectral representation does not describe an isolated finite fault, but rather an infinite two-dimensional lattice of identical fault replicas separated by $\Lambda_1$ and $\Lambda_3$ along the strike and downdip directions, respectively. Elastodynamic disturbances generated by these replicas can eventually reach the physical fault and contaminate its traction evolution. In conventional periodic SBIEM calculations, this artificial interaction is suppressed by enlarging the Fourier domain so that waves radiated by neighboring replicas do not return to the physical fault over the time interval of interest.

The non-periodic formulation of \citet{cochard_spectral_1997} removes these artificial replica interactions while preserving the diagonal Fourier structure of the spatial elastodynamic operator. We now revisit this construction in three dimensions.

\subsection{Elimination of spatial replication}

Let $\ell_1=2L_1$ and $\ell_3=2L_3$ denote the total fault dimensions along the strike ($x_1$) and downdip ($x_3$) directions, respectively, so that $\Gamma= [-\ell_1/2,\ell_1/2] \times [-\ell_3/2,\ell_3/2]$.

Following \citet{cochard_spectral_1997}, the physical fault is embedded within the auxiliary Fourier cell $\Omega= [-\ell_1,\ell_1] \times [-\ell_3,\ell_3]$, whose dimensions are twice those of the physical fault in each in-plane direction. The region $\Omega\setminus\Gamma$ is referred to as the \emph{padding region}. The slip field is extended by zero into this padding region. As shown below, this is the smallest rectangular auxiliary cell for which an integration domain of the same dimensions can remain centered at any observation point on the physical fault while containing the entire fault.

We represent the slip field and the elastodynamic functional on $\Omega$ using Fourier series of the same form as in the classical periodic formulation,
\begin{equation}
\delta_j(x_1,x_3,t)
=
\sum_{n_1=-\infty}^{\infty}
\sum_{n_3=-\infty}^{\infty}
D_j(n_1,n_3,t)
e^{i(h_1x_1+h_3x_3)},
\qquad j=1,3,
\label{eq:NP_FourierSlip}
\end{equation}
and
\begin{equation}
f_j(x_1,x_3,t)
=
\sum_{n_1=-\infty}^{\infty}
\sum_{n_3=-\infty}^{\infty}
F_j(n_1,n_3,t)
e^{i(h_1x_1+h_3x_3)},
\label{eq:desiredFourierForm}
\end{equation}
where
\begin{equation}
h_1=\frac{\pi n_1}{\ell_1},
\qquad
h_3=\frac{\pi n_3}{\ell_3},
\qquad
n_1,n_3\in\mathbb{Z}.
\end{equation}
The corresponding Fourier series therefore have periods $2\ell_1$ and $2\ell_3$. Although the discrete Fourier basis remains periodic on the auxiliary cell, the non-periodic construction modifies the modal elastodynamic kernels so that the traction evaluated on the physical fault corresponds to an isolated finite fault rather than to an infinite array of replicas.

To expose how this modification arises, it is convenient to return temporarily to the continuous Fourier representation underlying the discrete modal equations. We denote by
\begin{equation}
\widehat{\delta}_l(\mathbf{k},t)
=
\int_{\mathbb{R}^2}
\delta_l(\boldsymbol{\xi},t)
e^{-i\mathbf{k}\cdot\boldsymbol{\xi}}
\,\mathrm{d}\boldsymbol{\xi}
\end{equation}
the continuous Fourier transform of the slip field, where
$\mathbf{k}=(k_1,k_3)$. The corresponding inverse transform is
\begin{equation}
\delta_l(\mathbf{x},t)
=
\frac{1}{(2\pi)^2}
\int_{\mathbb{R}^2}
\widehat{\delta}_l(\mathbf{k},t)
e^{i\mathbf{k}\cdot\mathbf{x}}
\,\mathrm{d}\mathbf{k}.
\end{equation}
Here, $\widehat{\delta}_l(\mathbf{k},t)$ denotes the continuous Fourier transform, whereas $D_l(n_1,n_3,t)$ denotes the discrete Fourier-series coefficient associated with the modal wavenumbers $(h_1,h_3)$.

Using this transform pair, the displacement formulation of the elastodynamic functional can be written as
\begin{equation}
\begin{aligned}
f_j(\mathbf{x},t)
=
-\frac{\mu c_s}{8\pi^2}
A_{jl}^{M}
\left(
-i\frac{\partial}{\partial x_1},
-i\frac{\partial}{\partial x_3}
\right)
\int_{-\infty}^{\infty}
\int_{-\infty}^{\infty}
&
\int_{-\infty}^{t}
C_M\!\left(qc_s(t-\theta)\right)
\widehat{\delta}_l(\mathbf{k},\theta)
\,\mathrm{d}\theta
\\
&\times
e^{i(k_1x_1+k_3x_3)}
\,\mathrm{d}k_1\,\mathrm{d}k_3,
\end{aligned}
\label{eq:exactSpectralFunctional}
\end{equation}
where $q=\sqrt{k_1^2+k_3^2}$. Recall that $A_{jl}^{M}(k_1,k_3)$ is a homogeneous quadratic polynomial
in the wavenumber components $k_1$ and $k_3$. For the continuous Fourier representation, the corresponding spatial differential operator is obtained through the substitutions $k_1\rightarrow-i\partial/\partial x_1$ and $k_3\rightarrow-i\partial/\partial x_3$. Acting on a Fourier mode therefore gives
\begin{equation}
A_{jl}^{M} \left( -i\frac{\partial}{\partial x_1}, -i\frac{\partial}{\partial x_3} \right)
e^{i(k_1x_1+k_3x_3)} = A_{jl}^{M}(k_1,k_3) e^{i(k_1x_1+k_3x_3)}.
\end{equation}
Thus, $A_{jl}^{M}(k_1,k_3)$ may equivalently be represented by the corresponding spatial differential operator acting on each Fourier mode.

The essential distinction between the periodic and non-periodic formulations enters through the evaluation of the spatial Fourier transform. Let $\mathbf{x}=(x_1,x_3)\in\Gamma$ denote an observation point on the physical fault and introduce the shifted integration domain
\begin{equation}
\Omega(\mathbf{x}) = [x_1-\ell_1,x_1+\ell_1] \times [x_3-\ell_3,x_3+\ell_3].
\end{equation}
This domain has the same dimensions as the auxiliary Fourier cell but is translated so that it is centered at the observation point $\mathbf{x}$. For every $\mathbf{x}\in\Gamma$, $\Omega(\mathbf{x})$ contains the entire physical fault.

Because the slip field has been extended by zero outside $\Gamma$, and because $\Gamma\subset\Omega(\mathbf{x})$ for every $\mathbf{x}\in\Gamma$, the continuous Fourier transform may be evaluated exactly over this shifted finite domain:
\begin{equation}
\widehat{\delta}_l(\mathbf{k},\theta)
=
\widehat{\delta}_l(\mathbf{k},\theta;\mathbf{x})
=
\int_{x_1-\ell_1}^{x_1+\ell_1}
\int_{x_3-\ell_3}^{x_3+\ell_3}
\delta_l(\boldsymbol{\xi},\theta)
e^{-i(k_1\xi_1+k_3\xi_3)}
\,\mathrm{d}\xi_3\,\mathrm{d}\xi_1,
\qquad
\mathbf{x}\in\Gamma.
\label{eq:shiftedFiniteTransform}
\end{equation}

Substituting the Fourier-series representation of the slip field,
Eq.~\eqref{eq:NP_FourierSlip}, into
Eq.~\eqref{eq:shiftedFiniteTransform} gives
\begin{align}
\widehat{\delta}_l(\mathbf{k},\theta;\mathbf{x})
&=
\sum_{n_1=-\infty}^{\infty}
\sum_{n_3=-\infty}^{\infty}
D_l(n_1,n_3,\theta)
\int_{x_1-\ell_1}^{x_1+\ell_1}
e^{-i(k_1-h_1)\xi_1}
\,\mathrm{d}\xi_1
\int_{x_3-\ell_3}^{x_3+\ell_3}
e^{-i(k_3-h_3)\xi_3}
\,\mathrm{d}\xi_3
\\
&=
\sum_{n_1=-\infty}^{\infty}
\sum_{n_3=-\infty}^{\infty}
D_l(n_1,n_3,\theta)
e^{-i(k_1x_1+k_3x_3)}
e^{i(h_1x_1+h_3x_3)}
W_1(k_1,n_1;\ell_1)
W_3(k_3,n_3;\ell_3),
\label{eq:finiteTransformResult}
\end{align}
where
\begin{equation}
W_\alpha(k_\alpha,n_\alpha;\ell_\alpha)=\frac{2\sin\!\left[(k_\alpha-h_\alpha)\ell_\alpha\right]}{k_\alpha-h_\alpha},
\qquad
\alpha=1,3.
\label{eq:windowFunctions}
\end{equation}
The value of equation \eqref{eq:windowFunctions} when $k_\alpha = h_\alpha$ can be extended by continuity
and $W_\alpha(h_\alpha,n_\alpha;\ell_\alpha)=2\ell_\alpha$. The functions $W_\alpha$ arise directly from restricting the continuous spatial transform to the finite intervals defining $\Omega(\mathbf{x})$. Equivalently, they are the Fourier transforms of the corresponding rectangular spatial windows.

Equation~\eqref{eq:finiteTransformResult} is the central step of the non-periodic construction. When it is substituted into Eq.~\eqref{eq:exactSpectralFunctional}, the factor $e^{-i(k_1x_1+k_3x_3)}$ arising from the shifted finite transform cancels exactly with the inverse-transform factor $e^{i(k_1x_1+k_3x_3)}$. The remaining dependence on the observation point is therefore entirely contained in the discrete Fourier basis $e^{i(h_1x_1+h_3x_3)}$. Consequently, the elastodynamic functional retains the same Fourier-series structure as the slip field.

The differential operator in Eq.~\eqref{eq:exactSpectralFunctional} then acts only on this discrete Fourier basis,
\begin{equation}
A_{jl}^{M}
\left(
-i\frac{\partial}{\partial x_1},
-i\frac{\partial}{\partial x_3}
\right)
e^{i(h_1x_1+h_3x_3)}
=
A_{jl}^{M}(h_1,h_3)
e^{i(h_1x_1+h_3x_3)}.
\end{equation}
The diagonal structure with respect to the Fourier modes is therefore preserved. The corresponding modal coefficients are
\begin{equation}
F_j(n_1,n_3,t)
=
-\frac{\mu c_s}{2}
A_{jl}^{M}(h_1,h_3)
\int_{-\infty}^{t}
\mathcal{K}^{M}(n_1,n_3,t-\theta)
D_l(n_1,n_3,\theta)
\,\mathrm{d}\theta,
\label{eq:finiteSupportModal}
\end{equation}
where repeated indices imply summation over $l=1,3$ and $M=2,3$. The non-periodic modal kernels are
\begin{equation}
\mathcal{K}^{M}(n_1,n_3,t)
=
\frac{1}{4\pi^2}
\int_{-\infty}^{\infty}
\int_{-\infty}^{\infty}
C_M(qc_st)
W_1(k_1,n_1;\ell_1)
W_3(k_3,n_3;\ell_3)
\,\mathrm{d}k_1\,\mathrm{d}k_3.
\label{eq:finiteSupportKernel}
\end{equation}

Thus, the non-periodic construction preserves both the Fourier-series representation and the diagonal modal structure of the classical SBIEM. The modification is entirely contained in the temporal convolution kernels: the periodic kernels $C_M$ are replaced by the non-periodic kernels $\mathcal{K}^{M}$ of Eq.~\eqref{eq:finiteSupportKernel}. The window functions $W_\alpha$, which encode the finite extent of the spatial integration domain, can equivalently be written as
\[
W_\alpha(k_\alpha,n_\alpha;\ell_\alpha)
=
2\ell_\alpha\,
\operatorname{sinc}
\!\left[(k_\alpha-h_\alpha)\ell_\alpha\right],
\]
where $\operatorname{sinc}(x)=\sin(x)/x$.

\subsection{Elastodynamic convolution kernels}

The kernels in Eq.~\eqref{eq:finiteSupportKernel} could, in principle, be evaluated directly by numerical integration of the two-dimensional Fourier integral for every Fourier mode and time lag. Such an approach, however, is computationally prohibitive. To overcome this difficulty, \citet{cochard_spectral_1997} exploited the analytical structure of the window functions together with an appropriate change of variables in Fourier space to reduce the original two-dimensional integral to a set of one-dimensional integrals over the wavefront geometry. The resulting expressions are exactly equivalent to Eq.~\eqref{eq:finiteSupportKernel} and read
\begin{equation}
\mathcal{K}^{3}(n_1,n_3,t)
=
\frac{1}{2\pi c_s^2 t^2}
K^b(c_s),
\label{eq:KernelModeIII}
\end{equation}

\begin{equation}
\mathcal{K}^{2}(n_1,n_3,t)
= \mathcal{K}^{3}(n_1,n_3,t)
-\frac{1}{2\pi c_s^2 t}K^a(c_s)
+\frac{2c_s t}{\pi}
\left[
K^c(c_p)-K^c(c_s)
\right],
\label{eq:KernelModeII}
\end{equation}
where the explicit expressions of the auxiliary kernel functions $K^a$, $K^b$, and $K^c$ are reported in Appendix~\ref{App:Appendix_A}. As discussed in the next subsection, these functions are piecewise because they reflect the successive interactions of the elastodynamic causality cone with the boundaries of the shifted integration domain. Unlike the two-dimensional formulation, where the shifted integration domain is an interval and only a single geometric transition occurs, the three-dimensional rectangular geometry introduces additional edge and corner transitions.

\begin{figure}[t!]
\includegraphics[width=0.495\textwidth]{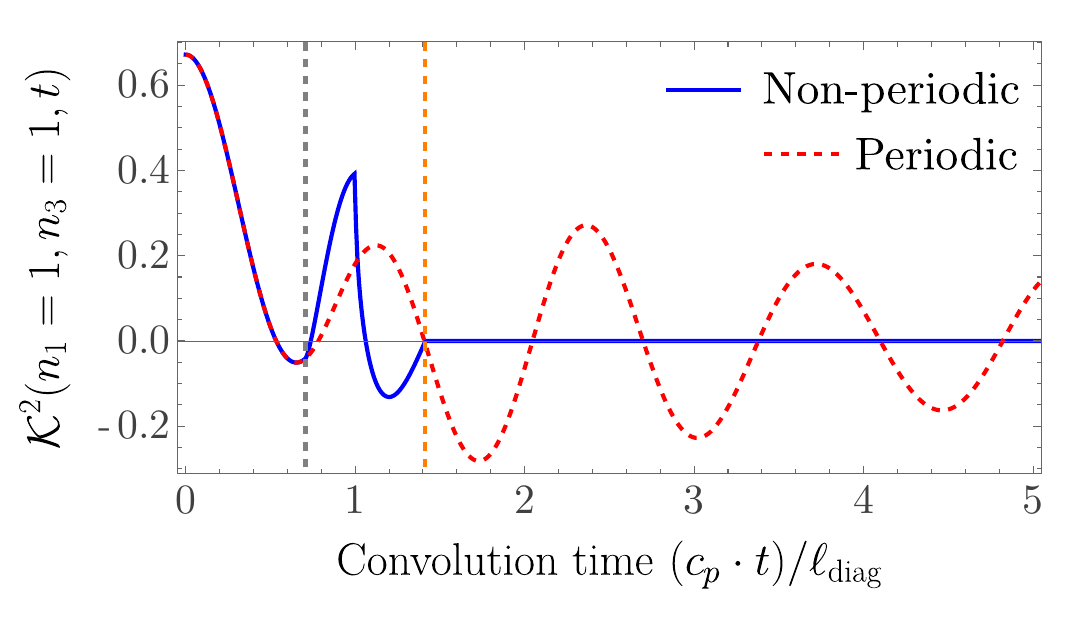}
\includegraphics[width=0.495\textwidth]{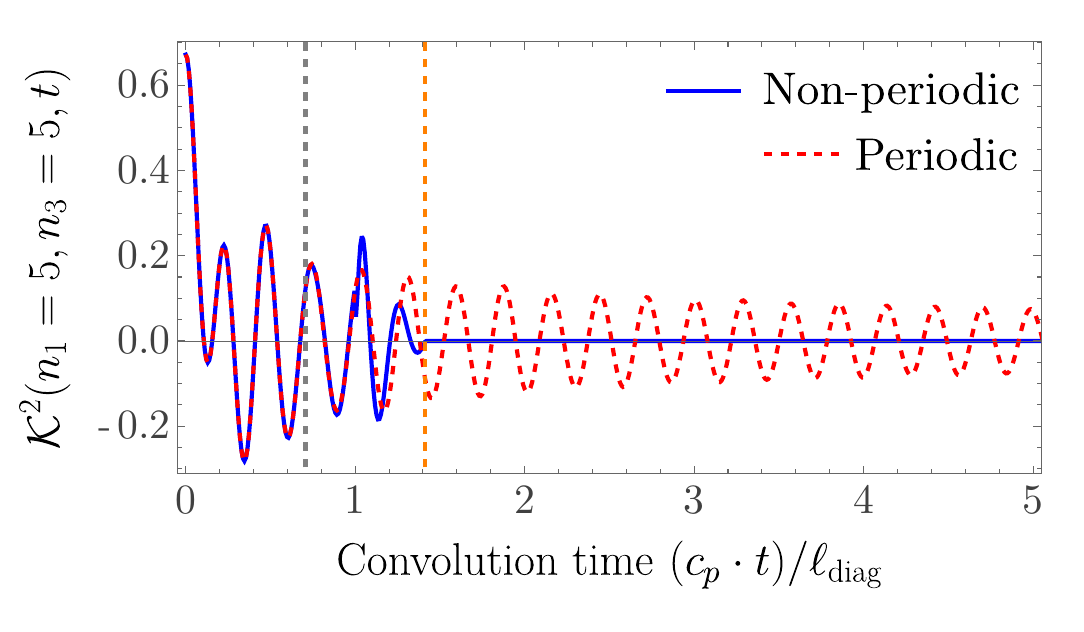}
\includegraphics[width=0.495\textwidth]{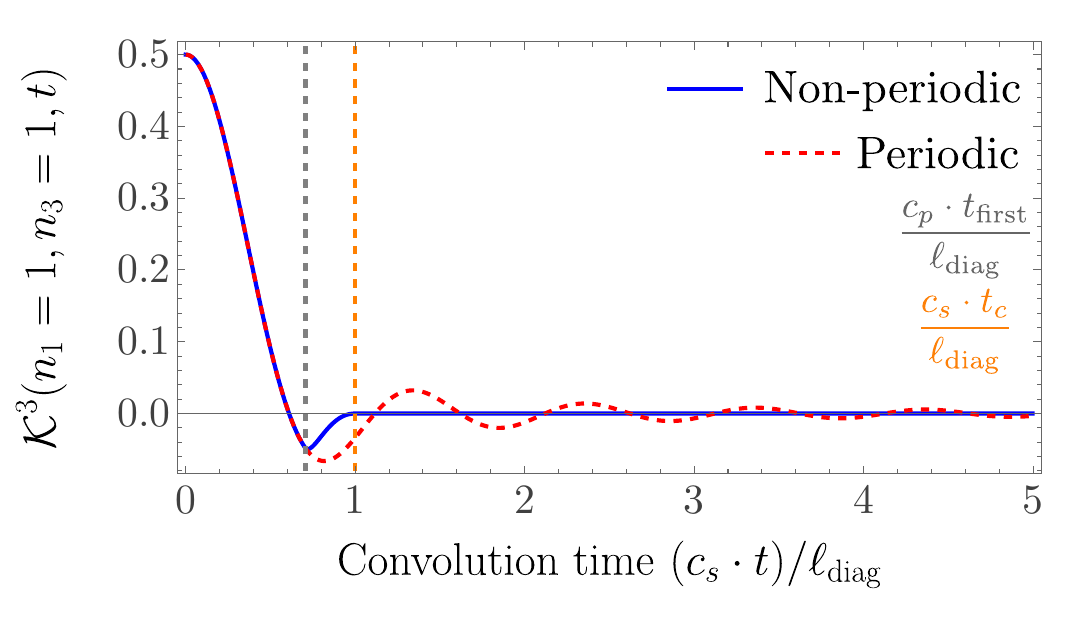}
\includegraphics[width=0.495\textwidth]{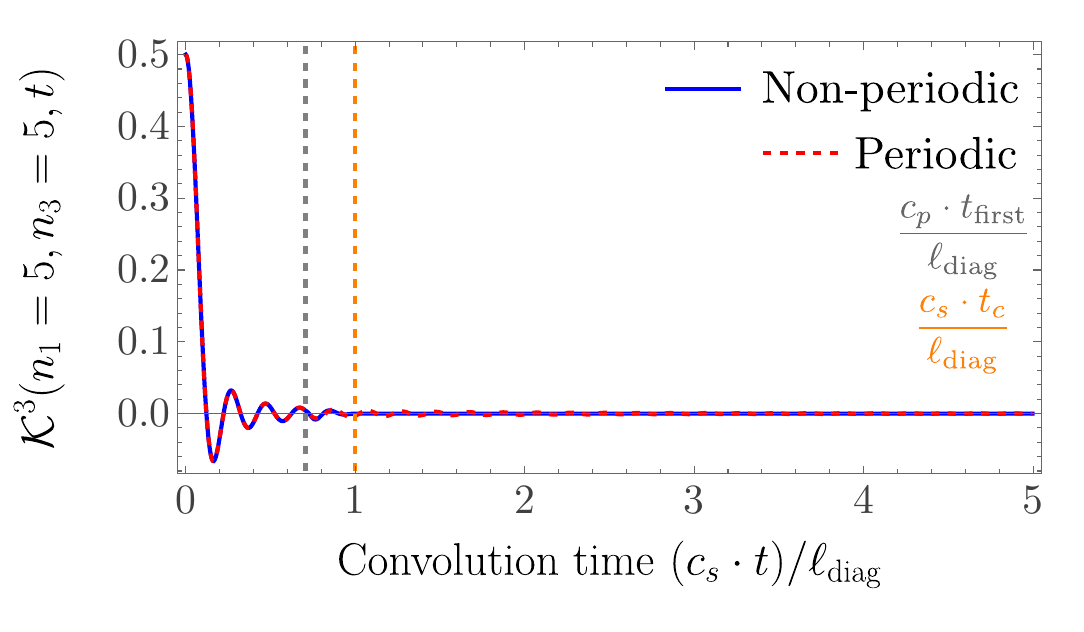}
\caption{Comparison between the non-periodic (solid blue) and classical periodic (dashed red) elastodynamic convolution kernels for a square fault with $\ell_1=\ell_3=\ell$, so that $\ell_{\rm diag}=\sqrt{2}\,\ell$. The Poisson ratio is $\nu=0$, corresponding to $c_s/c_p=1/\sqrt{2}$. Top: mode-II kernels $\mathcal{K}^{2}$ for Fourier modes $(n_1,n_3)=(1,1)$ (left) and $(5,5)$ (right). Bottom: corresponding mode-III kernels $\mathcal{K}^{3}$. The gray dashed lines indicate the first interaction of the wavefront with the boundary of the integration domain, $t_{\rm first}$, while the orange dashed lines indicate the exact finite-support cutoff time $t_c$. The periodic and non-periodic kernels coincide at early times, diverge after $t_{\rm first}$, and the non-periodic kernels vanish exactly at $t_c$.}
\label{fig:KernelComparison}
\end{figure}

\subsubsection{Causality cone and piecewise structure of the convolution kernels}
The piecewise form of the convolution kernels reported in Appendix~\ref{App:Appendix_A} is a direct consequence of elastodynamic causality. Since elastic disturbances propagate at finite speed, the kernel at time $t$ receives contributions only from the portion of the shifted integration domain $\Omega(\mathbf{x})$ enclosed by the corresponding causality cone $\mathcal{C}(\mathbf{x},t)$. Denoting this active region by $\Omega_c(\mathbf{x},t) = \Omega(\mathbf{x})\cap\mathcal{C}(\mathbf{x},t)$, the kernel integrals are effectively restricted to $\Omega_c(\mathbf{x},t)$. As the wavefront expands, the geometry of $\Omega_c$ changes whenever the causality cone reaches an edge or a corner of the shifted integration domain. These geometric transitions produce the different analytical branches of the auxiliary functions $K^a$, $K^b$, and $K^c$.

The first transition occurs when the fastest elastic wave contributing to a given fracture mode reaches the nearest boundary of the shifted integration domain. Since this domain is centered at the observation point, the shortest propagation distance is independent of the observation point and is simply $\ell_{\min}=\min(\ell_1,\ell_3)$. 
The corresponding transition time is therefore
\begin{equation}
t_{\mathrm{first}} = \frac{\ell_{\min}}{c_{\mathcal{M}}},
\end{equation}
where
\[
c_{\mathcal{M}}=
\begin{cases}
c_p, & \mathcal{M}=2,\\
c_s, & \mathcal{M}=3.
\end{cases}
\]
For mode II, the first transition is governed by the compressional ($P$) wave, which propagates faster than the shear ($S$) wave and therefore reaches the boundary first. For mode III, only shear waves contribute, so the transition is governed by $c_s$. For $t<t_{\mathrm{first}}$, the wavefront remains entirely within the shifted integration domain, and the non-periodic and periodic kernels are therefore identical. Beyond this time, the wavefront successively reaches the edges and corners of the shifted integration domain, giving rise to the additional analytical branches of the kernels.

Figure~\ref{fig:KernelComparison} compares representative non-periodic and periodic kernels for two Fourier modes for the special case of a square fault, with
$\ell_{\min}=\ell_1=\ell_3=\ell$,
$\ell_{\rm diag}=\sqrt{2}\,\ell$, and
$c_p/c_s=\sqrt{2}$ ($\nu=0$).
The mode-II kernels are plotted against $c_p t/\ell_{\rm diag}$, whereas the mode-III kernels are plotted against $c_s t/\ell_{\rm diag}$. Accordingly, the first transition, indicated by the gray dashed lines, occurs at $c_p t_{\mathrm{first}}/\ell_{\rm diag}=1/\sqrt{2}$ for mode II and $c_s t_{\mathrm{first}}/\ell_{\rm diag}=1/\sqrt{2}$ for mode III.
The orange dashed lines indicate the end of the transient kernel response. Their normalized positions are
$c_p t_c/\ell_{\rm diag}=\sqrt{2}$ for mode II and
$c_s t_c/\ell_{\rm diag}=1$ for mode III.
Thus, the separation between the gray and orange lines is a factor $\sqrt{2}$ in normalized time for mode III and a factor $2$ for mode II, owing to the different horizontal-axis scalings.

These two characteristic times delimit the interval over which the finite extent of the integration domain affects the kernel. At early times, the periodic and non-periodic kernels coincide because the wavefront remains entirely within the shifted integration domain. After $t_{\rm first}$, the non-periodic kernels depart from their periodic counterparts as the wavefront interacts with the edges and corners of the finite domain. Once even the slowest elastic disturbance has traversed the maximum distance within the integration domain, no transient contribution remains. The non-periodic kernels therefore possess an exact finite temporal support.

This finite support defines the cutoff time $t_c$. Since the shifted integration domain is centered at the observation point, the maximum propagation distance is its diagonal,
$\ell_{\rm diag}=\sqrt{\ell_1^2+\ell_3^2}$, independent of the observation point. The latest dynamic interaction is controlled by the slower shear wave, giving
\begin{equation}
t_c = \frac{\ell_{\rm diag}}{c_s} = \frac{\sqrt{\ell_1^2+\ell_3^2}}{c_s}.
\end{equation}
For $t>t_c$, therefore, the transient elastodynamic response has vanished and the solution has reached its exact static limit. In other words,
\begin{equation}
\mathcal{K}^{M}(n_1,n_3,t)=0, \qquad t>t_c,
\end{equation}
independently of the Fourier mode $(n_1,n_3)$. The temporal convolution therefore has an exact, mode-independent finite memory determined solely by the fault geometry and the shear-wave speed.

This finite-support structure also clarifies the connection with the 2D approach of \citet{noda_dynamic_2021}. Rather than evaluating the complete non-periodic transient kernel, \citet{noda_dynamic_2021} decomposed the stress transfer into a recent dynamic contribution and a long-term elastostatic contribution. The recent dynamic history is evaluated using the conventional SBIEM over a finite time window chosen such that waves generated by periodic replicas cannot reach the physical fault, while the elastostatic contribution is computed using the non-periodic static kernel derived from the construction of \citet{cochard_spectral_1997}. Since the periodic and non-periodic transient kernels are identical before the first interaction with a periodic replica, the approach of \citet{noda_dynamic_2021} can be viewed as truncating the transient kernel within this unaffected time window and accounting for the remaining long-term contribution through the non-periodic static kernel. The present formulation instead evaluates the complete non-periodic transient kernel up to its exact cutoff time $t_c$.

In the classical periodic SBIEM, by contrast, elastic disturbances continue to propagate through the periodic replicas. Consequently, the replicated kernels possess infinite temporal support and decay only asymptotically. In practice, the temporal convolutions must therefore be truncated after a finite time, introducing an error whose magnitude depends on the adopted history length. \citet{lapusta_three-dimensional_2009} proposed a mode-dependent truncation strategy, where long-wavelength Fourier modes retain longer histories than short-wavelength modes. Although effective in practice, this approach remains approximate because the replicated kernels never vanish exactly after a finite time. The non-periodic formulation instead reaches the exact static solution after $t_c$, allowing an exact, mode-independent truncation of the temporal convolution.

\subsubsection{Pre-integration of convolution kernels}
\label{sec:kernel_preintegration}

This subsection describes the numerical evaluation of the finite-support kernels and their pre-integration prior to the time-marching procedure presented in the next section. Since the modal kernels vanish for \(t>t_c\), they only need to be evaluated over the finite interval
\begin{equation}
0<t<t_c,
\qquad
t_c=
\frac{\ell_{\mathrm{diag}}}{c_s}.
\end{equation}

The finite-memory time window is discretized using the minimum simulation time step, whose definition is given in the next section, such that the kernels are evaluated at discrete positive time lags:
\begin{equation}
t_m = \epsilon\Delta t_{\min} + m\Delta t_{\min}, \qquad m=0,\ldots,N_t.
\end{equation}
Here, \(\epsilon\) is a small delay parameter, taken as \(\epsilon=10^{-4}\), that shifts the first kernel evaluation from \(t=0\) to \(t_0=\epsilon\Delta t_{\min}\). This avoids evaluating the kernel expressions exactly at the origin, where they contain explicit factors of \(1/t\) and \(1/t^2\). The kernels are then evaluated at the time lags \(t_m\) using \eqref{eq:KernelModeIII}-\eqref{eq:KernelModeII} and the piecewise expressions reported in Appendix~\ref{App:Appendix_A}.

Note, however, that some expressions used to evaluate the auxiliary kernels $K^{a}$, $K^{b}$, and $K^{c}$ become numerically ill-conditioned for certain combinations of time lag, Fourier mode, and integration angle. Although the kernels themselves remain finite, loss of accuracy may arise from subtractive cancellation for small arguments, indeterminate ratios in which both numerator and denominator approach zero, and formally singular intermediate expressions whose combined contributions have finite limits. These cases are treated using Taylor expansions and analytical limiting expressions.

The first limiting case occurs in the auxiliary functions \(C(r,\psi)\) and \(D(r,\psi)\) when
\begin{equation}
B(r,\psi) = r\left(h_1\cos\psi+h_3\sin\psi\right)
\end{equation}
approaches zero. Both functions remain finite in this limit. However, the direct expression for \(C(r,\psi)\) contains the numerically delicate ratios $\left[\cos(B)-1\right]/B^2$ and $\sin(B)/B$.
For sufficiently small \(B\), the first ratio becomes inaccurate because the numerator \(\cos(B)-1\) is obtained by subtracting two nearly equal numbers. Although \(D(r,\psi)\) is less affected by this loss of precision, it is also evaluated using its small-\(B\) expansion to ensure a consistent and accurate treatment near the origin. Accordingly, whenever \(|B|<10^{-2}\), both functions are replaced by their Taylor expansions:
\begin{equation}
C(r,\psi)
=
r^2
\left[
1-\frac{B^2}{4}
+\frac{B^4}{72}
-\frac{B^6}{2880}
+\frac{B^8}{201600}
+\mathcal{O}(B^{10})
\right],
\label{eq:C_small_B}
\end{equation}
and
\begin{equation}
D(r,\psi)
=
\frac{1}{r}
\left[
-2-B^2
+\frac{B^4}{36}
-\frac{B^6}{1800}
+\frac{B^8}{141120}
+\mathcal{O}(B^{10})
\right].
\label{eq:D_small_B}
\end{equation}
These expansions provide stable and accurate evaluations of both functions near $B=0$.

A second limiting case arises in the edge contributions to \(K^{b}\). Introducing
\begin{equation} A(\psi) = h_1\cos\psi+h_3\sin\psi, 
\end{equation}
these contributions are defined by
\begin{equation}
S(\psi) =
-\frac{4\sin\psi}{h_1A(\psi)}
\sin^2
\left[
\frac{\ell_{\min}A(\psi)}
{2\sin\psi}
\right],
\label{eq:S_edge}
\end{equation}
and
\begin{equation}
T(\psi) = \frac{4\cos\psi}{h_3A(\psi)}
\sin^2
\left[
\frac{\ell_{\max}A(\psi)}
{2\cos\psi}
\right].
\label{eq:T_edge}
\end{equation}
For nonzero \(h_1\) and \(h_3\), both functions remain finite as \(A(\psi)\rightarrow0\). However, direct evaluation becomes inaccurate because the factor \(A(\psi)\) in the denominator is combined with a squared sine whose argument also approaches zero.
To evaluate this limit accurately, we define
\begin{equation}
z_S
=
\frac{\ell_{\min}A(\psi)}
{2\sin\psi},
\qquad
z_T
=
\frac{\ell_{\max}A(\psi)}
{2\cos\psi},
\end{equation}
and use
\begin{equation}
\frac{\sin^2 z}{z^2}
=
1-\frac{z^2}{3}
+\frac{2z^4}{45}
-\frac{z^6}{315}
+\frac{2z^8}{14175}
+\mathcal{O}(z^{10}).
\label{eq:sin_squared_polynomial}
\end{equation}
Accordingly, whenever \(|z_S|<10^{-2}\), \(S(\psi)\) is evaluated as
\begin{equation}
S(\psi)
=
-\frac{\ell_{\min}^2A(\psi)}
{h_1\sin\psi}
\left[
1-\frac{z_S^2}{3}
+\frac{2z_S^4}{45}
-\frac{z_S^6}{315}
+\frac{2z_S^8}{14175}
\right],
\label{eq:S_small_argument}
\end{equation}
whereas, whenever \(|z_T|<10^{-2}\), \(T(\psi)\) is evaluated as
\begin{equation}
T(\psi)
=
\frac{\ell_{\max}^2A(\psi)}
{h_3\cos\psi}
\left[
1-\frac{z_T^2}{3}
+\frac{2z_T^4}{45}
-\frac{z_T^6}{315}
+\frac{2z_T^8}{14175}
\right].
\label{eq:T_small_argument}
\end{equation}

The small-\(A\) expansions above apply when the corresponding denominator wavenumber is nonzero. A separate treatment is required for axis-aligned Fourier modes. Specifically, $S$ is undefined when $h_1=0$ and $h_3\neq0$, whereas $T$ is undefined when $h_3=0$ and $h_1\neq0$, owing to the explicit factors $1/h_1$ and $1/h_3$ in their respective definitions.
The individual functions, however, do not enter \(K^b\) separately. Instead, they appear through the differences
\begin{equation}
\Delta S(\psi_\alpha)
=
S(-\psi_\alpha)-S(\psi_\alpha),
\label{eq:Sdiff_definition}
\end{equation}
and
\begin{equation}
\Delta T(\psi_\beta)
=
T(\psi_\beta)-T(-\psi_\beta).
\label{eq:Tdiff_definition}
\end{equation}
When the corresponding denominator wavenumber is nonzero, these differences are evaluated directly using the expressions for \(S\) and \(T\), together with the small-argument expansions introduced above. For axis-aligned modes, instead, the individual endpoint values are singular, but the singular terms cancel in the differences \(\Delta S\) and \(\Delta T\), which possess finite analytical limits.

For \(h_1=0\) and \(h_3\ne0\), the limiting value of the \(S\)-difference is
\begin{equation}
\Delta S(\psi_\alpha)
=
\frac{4\cot\psi_\alpha}{h_3^2}
\left[
h_3\ell_{\min}\sin(h_3\ell_{\min})
+
\cos(h_3\ell_{\min})
-1
\right].
\label{eq:Sdiff_axis_limit}
\end{equation}
Similarly, for \(h_3=0\) and \(h_1\ne0\), the limiting value of the \(T\)-difference is
\begin{equation}
\Delta T(\psi_\beta)
=
\frac{4\tan\psi_\beta}{h_1^2}
\left[
h_1\ell_{\max}\sin(h_1\ell_{\max})
+
\cos(h_1\ell_{\max})
-1
\right].
\label{eq:Tdiff_axis_limit}
\end{equation}
In the numerical implementation, the limiting expressions in Eqs.~\eqref{eq:Sdiff_axis_limit} and \eqref{eq:Tdiff_axis_limit} are used whenever \(|h_1|<10^{-10}\) and \(|h_3|<10^{-10}\), respectively. For the spatially uniform mode \(h_1=h_3=0\), the elastodynamic traction perturbation vanishes, and the corresponding kernel is set identically to zero.

With these limiting cases treated analytically, the kernels can be evaluated accurately over the complete finite-memory interval. They are subsequently pre-integrated over each time interval using the trapezoidal rule:
\begin{equation}
\overline{\mathcal{K}}^{M}(n_1,n_3,m)
=
\int_{t_m}^{t_{m+1}}
\mathcal{K}^{M}(n_1,n_3,s)\,
\mathrm{d}s
\approx
\frac{\Delta t_{\min}}{2}
\left[
\mathcal{K}^{M}(n_1,n_3,t_m)
+
\mathcal{K}^{M}(n_1,n_3,t_{m+1})
\right],
\qquad
M=2,3,
\label{eq:kernel_preintegration}
\end{equation}
Assuming that the spectral slip coefficient remains constant over each interval, the temporal convolution in Eq.~\eqref{eq:finiteSupportModal} is approximated as
\begin{equation}
\begin{aligned}
\mathcal{C}^{M}_{l}(n_1,n_3,t)
&=
\int_{0}^{t_c}
\mathcal{K}^{M}(n_1,n_3,s)
D_l(n_1,n_3,t-s)\,
\mathrm{d}s
\\
&\approx
\sum_{m=0}^{N_t-1}
\overline{\mathcal{K}}^{M}(n_1,n_3,m)
D_l\!\left(n_1,n_3,t-t_m\right).
\end{aligned}
\label{eq:discretized_convolution}
\end{equation}
The pre-integrated kernels are computed once before the time-marching procedure (explained below) and subsequently reused throughout the simulation.

Because the mode-II kernel contains the complete mode-III contribution (see Eq.~\eqref{eq:KernelModeII}),
the implementation first pre-integrates \(\mathcal{K}^{3}\). It then independently pre-integrates the remaining mode-II contribution,
\begin{equation}
\mathcal{K}^{2}_{\mathrm{diff}}
=
-
\frac{K^a(c_s)}{2\pi c_s^2t}
+
\frac{2c_st}{\pi}
\left[
K^c(c_p)-K^c(c_s)
\right],
\end{equation}
and constructs the complete mode-II kernel as
\begin{equation}
\overline{\mathcal{K}}^{2}
=
\overline{\mathcal{K}}^{3}
+
\overline{\mathcal{K}}^{2}_{\mathrm{diff}}.
\end{equation}
This avoids evaluating and storing the common \(K^b\) contribution twice.

Owing to symmetry under sign changes of the Fourier indices, the scalar kernels need only be evaluated in one quadrant of the spectral domain, taken here as \(n_1\geq0\) and \(n_3\geq0\). The kernel values in the remaining quadrants are recovered by reflection. Furthermore, each Fourier mode can be evaluated independently of all others. The pre-integration is therefore parallelized over all the mode pairs, separately for the mode-III kernel and the additional contribution entering the mode-II kernel.

The integrals defining \(K^a\), \(K^b\), and \(K^c\) are evaluated using Wolfram Mathematica's \texttt{NIntegrate}, with the \texttt{GlobalAdaptive} strategy and symbolic preprocessing disabled. For \(K^a\) and \(K^b\), the settings
$ \texttt{PrecisionGoal}=6, \texttt{AccuracyGoal}=8, \texttt{MaxRecursion}=50$
are used. The evaluation of \(K^c\) employs the stricter settings
$\texttt{PrecisionGoal}=8,
\texttt{AccuracyGoal}=10,
\texttt{MaxRecursion}=50$.
The tighter tolerances for \(K^c\) are required because the mode-II kernel contains the difference $K^c(c_p)-K^c(c_s)$. When the two contributions are close, numerical errors in their individual evaluation can be amplified by the subtraction. The selected tolerances provide stable kernel values over the fault geometries and spectral resolutions considered in this study while maintaining a manageable pre-integration cost.

The resulting pre-integrated kernels are stored as three-dimensional arrays indexed by \((n_1,n_3,m)\), where \(m\) is the time-lag index. Because the exact truncation time \(t_c\) is independent of the Fourier mode, all modes have the same number of stored time lags. This uniform array structure is particularly well suited to the GPU implementation described in sub-section~\ref{subsubsect:GPU_implementation}.

\section{Time marching procedure}
\label{sec:time_marching}
The governing equations are advanced using an adaptive second-order Runge–Kutta predictor–corrector scheme \citep{lapusta_three-dimensional_2009}. As recently emphasized by \citet{cortes_dual_nodate}, the temporal integration of rate-and-state friction plays a central role in the robustness, accuracy, and efficiency of earthquake-cycle simulations. In particular, explicit discretizations of the Dieterich–Ruina aging law may introduce numerical artifacts unrelated to the physical model itself. In the present formulation, these artifacts are avoided by integrating the aging law analytically during each Runge–Kutta stage, while the adaptive time step is selected according to the current frictional evolution time scale.

The minimum admissible time step is imposed by the elastodynamic discretization
\begin{equation}
\Delta t_{\min} = \frac{\beta_{\min}}{c_s} \min \left( \Delta x_1, \Delta x_3 \right),
\end{equation}
where $\Delta x_1$ and $\Delta x_3$ denote the element sizes along the strike and downdip directions, respectively, and $\beta_{\min}$ is a prescribed safety factor (taken as $10^{-1}$ throughout this work). Following \citet{lapusta_three-dimensional_2009}, the characteristic frictional evolution time is estimated as
\begin{equation}
\Delta t_{\mathrm{ev}}
=
\min_i
\left(
\frac{\xi_iD_{c,i}}{V_i}
\right),
\end{equation}
where $D_{c,i}$ and $V_i$ are the characteristic slip distance and slip-rate magnitude at fault element $i$, respectively, and $\xi_i$ is the local stability factor introduced by \citet{lapusta_elastodynamic_2000}. The accepted time step is restricted to integer multiples of the
minimum elastodynamic time step. Specifically,
\begin{equation}
\Delta t
=
\eta\,\Delta t_{\min},
\qquad
\eta
=
\max\left(
1,
\left\lceil
\frac{\Delta t_{\mathrm{ev}}}
{\Delta t_{\min}}
\right\rceil
\right).
\end{equation}
Restricting the adaptive time step to integer multiples of $\Delta t_{\min}$ preserves synchronization between the adaptive time integration and the discretized elastodynamic histories employed by the temporal convolution operator.

The logarithmic state variable $\Theta$, introduced in Section~\ref{sec:friction}, is advanced analytically during each Runge--Kutta stage. Assuming that the slip-rate magnitude remains constant
over a time interval $\Delta t$, Eq.~\eqref{eq:agingLawLog} can be integrated exactly, yielding
\begin{equation}
\Theta^{n+1}
=
\ln\left[
\frac{V_0}{V}
+
\left(
e^{\Theta^n}
-
\frac{V_0}{V}
\right)
\exp\left(
-\frac{V\Delta t}{D_c}
\right)
\right].
\label{eq:ThetaExactUpdate}
\end{equation}
For sufficiently small values of $x=V\Delta t/D_c$, the Taylor expansion proposed by \citet{lapusta_three-dimensional_2009} is employed to avoid subtractive cancellation while remaining analytically equivalent up to $\mathcal{O}(x^2)$. Consequently, the positivity of the dimensional state variable is preserved by construction, avoiding numerical pathology identified by \citet{cortes_dual_nodate}.

At each Runge--Kutta stage, evaluation of the elastodynamic history operator provides the two components $f_j$ of the history-dependent traction. These are combined with the background shear traction to define the driving shear-traction vector
\begin{equation}
b_j=\tau_j^\infty+f_j, \qquad j=1,3,
\end{equation}
with magnitude $\tau_b=\sqrt{b_1^2+b_3^2}$.
The slip-rate magnitude is then obtained by solving
\begin{equation}
\mathcal{R}(V) = \tau_b - \frac{\mu}{2c_s}V - \sigma' f_c(V,\Theta) =0,
\label{eq:nonlinear_slip_rate_equilibrium} 
\end{equation}
independently at every fault element using a Newton--Raphson iteration. The iterations are terminated when the relative correction in slip rate falls below $10^{-12}$. The slip-rate direction is aligned with $\mathbf{b}$, from which the individual slip-rate components are recovered.

Algorithm~\ref{alg:time_marching} summarizes the principal operations performed during one adaptive predictor--corrector time step. The detailed second-order Runge--Kutta predictor and corrector updates follow \citet{lapusta_three-dimensional_2009} and are therefore not repeated here. Instead, the algorithm highlights the computational steps specific to the present implementation, namely the evaluation of the non-periodic elastodynamic history operator through GPU-accelerated temporal convolutions and its coupling with the rate-and-state friction law.

\begin{algorithm}[t]
\caption{Main operations during one adaptive predictor--corrector time step}
\label{alg:time_marching}
\begin{algorithmic}[1]

\Require Solution at time $t^n$, pre-integrated convolution kernels
and their pre-summed forms resident on the GPU, and spectral slip
histories

\State Compute the adaptive time step $\Delta t$
\State Set $k=\Delta t/\Delta t_{\min}, \qquad k\in\mathbb{N}$ 
\State Store the slip-rate components $\dot{\delta}_j^n$

\For{predictor and corrector passes}

    \State Update the slip over $\Delta t$ using the current
    predictor--corrector slip rate

    \State Update the logarithmic state variable analytically
    (Eq.~\eqref{eq:ThetaExactUpdate})

    \State Extend the slip-rate field to the auxiliary Fourier domain

    \State Compute the spectral slip-rate coefficients
    $\dot{D}_j$ by FFT

    \State Update the spectral slip coefficients $D_j$ over
    $\Delta t$

    \State Transfer the current spectral slip coefficients to the GPU

    \State Update the trial entries of the circular spectral-slip
    histories on the GPU

    \If{$k\geq N_t$}
        \State Evaluate the history operator using the pre-summed
        kernels on the GPU
    \Else
        \State Evaluate the complete finite-memory convolutions
        on the GPU
    \EndIf

    \State Apply the modal elastodynamic operators and assemble the
    spectral elastodynamic functional on the GPU

    \State Transfer the spectral elastodynamic functional to the CPU

    \State Compute the physical-space elastodynamic functional by
    inverse FFT

    \State Assemble the driving shear-traction vector and its
    magnitude, and solve
    Eq.~\eqref{eq:nonlinear_slip_rate_equilibrium}
    by Newton--Raphson

    \State Recover the slip-rate components from the slip speed and
    traction direction

    \If{predictor pass}
        \State Set the slip rate for the corrector to the average of
        the old and predicted slip rates
    \EndIf

\EndFor

\State Commit the corrected spectral history and advance the
circular-buffer head by $k$ positions

\State Advance the solution to $t^{n+1}=t^n+\Delta t$

\State Export the solution if required

\end{algorithmic}
\end{algorithm}

\subsection{Acceleration of the temporal convolutions}

The evaluation of the elastodynamic history operator defined by Eq.~\eqref{eq:finiteSupportModal}, or equivalently by its discretized form in Eq.~\eqref{eq:discretized_convolution}, constitutes the dominant computational cost of the proposed solver. Although the spatial elastodynamic operator is diagonalized in Fourier space, the temporal history convolution must still be evaluated for every retained Fourier mode at every Runge--Kutta stage. Let $N_1$ and $N_3$ denote the numbers of retained Fourier modes along the strike and downdip directions, respectively, and let $N_t$ denote the number of discrete time levels within the exact finite elastodynamic memory window. The evaluation of the history operator therefore requires $\mathcal{O}(N_1N_3N_t)$ operations per Runge--Kutta stage, corresponding to $\mathcal{O}(n^2N_t)$ for approximately square spectral grids ($N_1\approx N_3\approx n$).

For a fixed fault geometry, the number of stored time levels scales as $N_t\sim t_c/\Delta t_{\min}$. Since $\Delta t_{\min}$ decreases in proportion to the spatial grid spacing, approximately uniform refinement with $N_1\approx N_3\approx n$ gives $N_t=\mathcal{O}(n)$. The cost of the complete history operator therefore scales approximately as $\mathcal{O}(n^3)$ per Runge--Kutta stage, and the storage required for the corresponding three-dimensional kernel and history arrays follows the same scaling.

Furthermore, Eq.~\eqref{eq:finiteSupportModal} couples the two shear fracture modes, $M=2,3$, with the two in-plane slip components, $l=1,3$, through the elastodynamic tensors $A_{jl}^{\,M}$. Consequently, four complex temporal convolutions must be evaluated for each Fourier mode at every Runge--Kutta stage, corresponding to the four combinations of $M$ and $l$. The resulting convolution values are subsequently contracted with $A_{jl}^{\,M}$ to assemble the two components of the spectral elastodynamic functional. In practice, evaluation of these temporal histories accounts for the majority of the computational cost, substantially exceeding that of the forward and inverse FFTs.

During interseismic and other slowly deforming phases of the earthquake cycle, however, the adaptive time-stepping algorithm allows a substantial simplification of the temporal convolutions. In particular, when the adaptive time step spans the complete finite elastodynamic memory window, explicit traversal of the stored slip histories is no longer required, as described below.

\subsubsection{Fast evaluation during slow deformation}

Let $k=\Delta t/\Delta t_{\min}$ denote the number of minimum time increments advanced during one adaptive step. Since the adaptive time step is constrained to be an integer multiple of $\Delta t_{\min}$, $k$ is a positive integer. When $k\geq N_t$, the adaptive time step spans the complete finite elastodynamic memory window. At the current Runge--Kutta stage, the entire interval contributing to the convolution therefore lies within the current adaptive step, and no slip-history value preceding the beginning of that step contributes to the history operator.

Under the piecewise-constant representation of the spectral slip history employed by the discrete convolution scheme, the slip coefficient is then uniform over the complete memory window,
\begin{equation}
D_l\!\left(n_1,n_3,t-t_m\right)
=
D_l\!\left(n_1,n_3,t\right),
\qquad
m=0,\ldots,N_t-1,
\end{equation}
where $l=1,3$ denotes the two in-plane slip components. The temporal convolution therefore reduces to
\begin{align}
\mathcal{C}^{M}_{l}(n_1,n_3,t)
&=
\sum_{m=0}^{N_t-1}
\overline{\mathcal{K}}^{M}(n_1,n_3,m)
D_l(n_1,n_3,t-t_m)
\\
&=
\overline{\mathcal{K}}_{\mathrm{stat}}^{M}(n_1,n_3)
D_l(n_1,n_3,t),
\qquad
M=2,3,
\end{align}
where
\begin{equation}
\overline{\mathcal{K}}_{\mathrm{stat}}^{M}(n_1,n_3)
=
\sum_{m=0}^{N_t-1}
\overline{\mathcal{K}}^{M}(n_1,n_3,m),
\qquad
M=2,3,
\label{eq:static_modal_kernels}
\end{equation}
defines the pre-summed modal kernels. These quantities are computed once during the kernel pre-integration stage and stored as two-dimensional arrays.

Because the non-periodic elastodynamic kernels have exact finite temporal support, integration over the complete memory window recovers the corresponding elastostatic limit. The spectral elastodynamic functional can therefore be assembled directly as
\begin{equation}
F_j(n_1,n_3,t)
=
-\frac{\mu c_s}{2}
\sum_{M=2}^{3}
\sum_{l\in\{1,3\}}
A_{jl}^{\,M}(h_1,h_3)
\overline{\mathcal{K}}_{\mathrm{stat}}^{M}(n_1,n_3)
D_l(n_1,n_3,t),
\qquad
j=1,3.
\label{eq:fast_static_functional}
\end{equation}

Thus, within the adopted discrete piecewise-constant history representation, the complete temporal convolution is replaced by a multiplication involving the current spectral slip and the pre-summed modal kernels. This eliminates the explicit traversal of the temporal histories and reduces the computational complexity of the history operator from $\mathcal{O}(N_1N_3N_t)$ to $\mathcal{O}(N_1N_3)$ per Runge--Kutta stage. For approximately square spectral grids, the corresponding cost is reduced from approximately $\mathcal{O}(n^3)$ to $\mathcal{O}(n^2)$.

This simplification is particularly effective during interseismic and other slowly deforming periods, for which the adaptive time step commonly satisfies $k\geq N_t$. When $k<N_t$, part of the previously accumulated spectral slip history remains within the finite memory window, and the complete temporal convolution must instead be evaluated.

\subsubsection{GPU implementation}
\label{subsubsect:GPU_implementation}

Both the complete finite-memory convolutions and their accelerated pre-summed counterparts are evaluated on the GPU using NVIDIA's Compute Unified Device Architecture (CUDA). The CUDA kernels are called from Wolfram Mathematica through the \texttt{CUDALink} interface. Since the history operators associated with different Fourier modes are independent, one CUDA thread is assigned to each retained Fourier mode, allowing the modal convolutions to be evaluated concurrently.

For each Fourier mode, four complex temporal convolutions are required, corresponding to the combinations of $M=2,3$ and $l=1,3$. Because the spectral slip histories are complex-valued, their real and imaginary parts are stored and processed separately. The four complex convolutions are therefore evaluated as eight real-valued convolution operations. The resulting values are immediately contracted with the corresponding elastodynamic tensors $A_{jl}^{\,M}$, including the prefactor $-\mu c_s/2$, to assemble the two components of the spectral elastodynamic functional.

The Runge--Kutta predictor--corrector updates, the forward and inverse FFTs, the vectorized Newton--Raphson iterations, and data export are performed on the CPU within the Mathematica environment.

Before time marching begins, the pre-integrated kernels $\overline{\mathcal{K}}^{2}$ and $\overline{\mathcal{K}}^{3}$, together with their pre-summed counterparts $\overline{\mathcal{K}}_{\mathrm{stat}}^{2}$ and $\overline{\mathcal{K}}_{\mathrm{stat}}^{3}$, are transferred once to the GPU and remain in device memory throughout the simulation. The three-dimensional kernel arrays are used whenever the complete history operator must be evaluated ($k<N_t$), whereas the two-dimensional pre-summed kernels are used when $k\geq N_t$. Since the convolution kernels are real-valued, they are stored as contiguous one-dimensional arrays. The complex spectral slip histories are stored as separate real and imaginary arrays, avoiding complex-valued arithmetic within the CUDA kernels.

The spectral slip histories are stored using fixed-length circular buffers of depth $N_t$. Physically shifting the complete history arrays after every accepted adaptive step would require $\mathcal{O}(N_1N_3N_t)$ memory operations. Instead, an integer head index identifies the most recent location in each circular history. For $k<N_t$, the $k$ newly covered history entries overwrite the oldest values, while the remaining entries are left unchanged. During the predictor and corrector evaluations, these trial history entries are updated relative to the same buffer position. Once the corrector has been completed and the adaptive step is accepted, the head index is advanced by $k$ positions. The histories are therefore never physically shifted, and updating the newly covered portion of the history requires only $\mathcal{O}(N_1N_3k)$ memory operations in the complete-history branch.

For $k<N_t$, each CUDA thread reconstructs the chronological ordering of the corresponding spectral slip history through modular indexing relative to the circular-buffer head and evaluates Eq.~\eqref{eq:discretized_convolution}. When $k\geq N_t$, all history values preceding the current adaptive step lie outside the finite support of the kernels, and the convolution is instead evaluated using the pre-summed kernels $\overline{\mathcal{K}}_{\mathrm{stat}}^{2}$ and $\overline{\mathcal{K}}_{\mathrm{stat}}^{3}$, without explicitly traversing the temporal history.

In both cases, the convolution results are contracted on the GPU with the modal elastodynamic tensors $A_{jl}^{\,M}$ to assemble $F_j(n_1,n_3,t)$. Once all Fourier modes have been processed, the two components of the spectral elastodynamic functional are transferred to the CPU and transformed back to physical space by inverse FFT. The resulting history-dependent traction is then used in the nonlinear traction-equilibrium equation \eqref{eq:nonlinear_slip_rate_equilibrium}.

\section{Verification problems}
\subsection{Linear and nonlinear stability of a circular frictional asperity loaded by steady creep}

The first verification problem examines whether the proposed numerical framework reproduces the transitions between steady creep, aseismic slip transients, and dynamic rupture predicted by the semi-analytical linear and nonlinear stability analyses of \citet{viesca_garagash_2025}. 

\subsubsection{Problem definition and theoretical predictions}
\label{sec:circular_asperity_problem}

\begin{figure}[!t]
    \centering
    \includegraphics[width=0.49\linewidth]{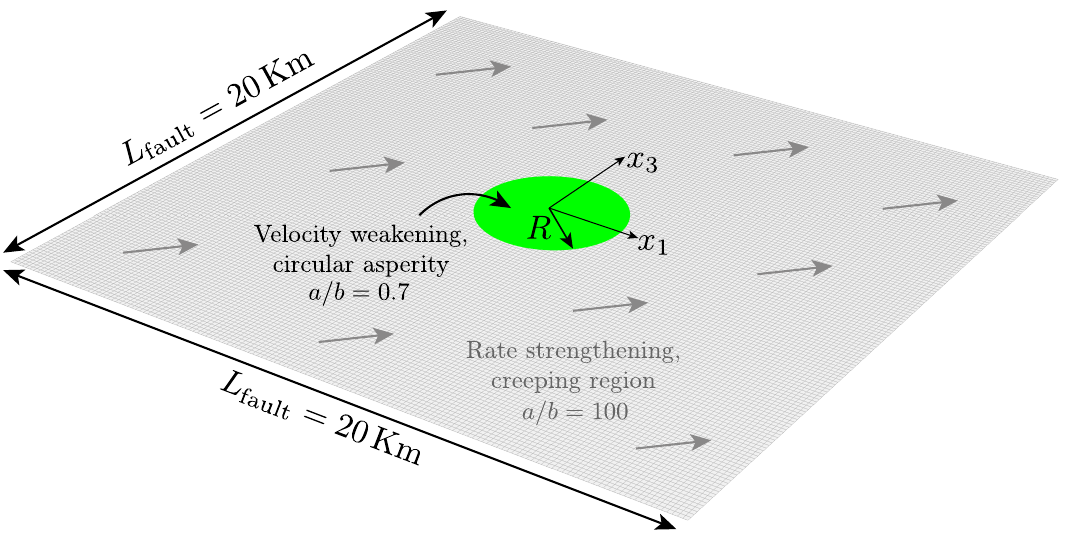}%
    \hfill
    \includegraphics[width=0.49\linewidth]{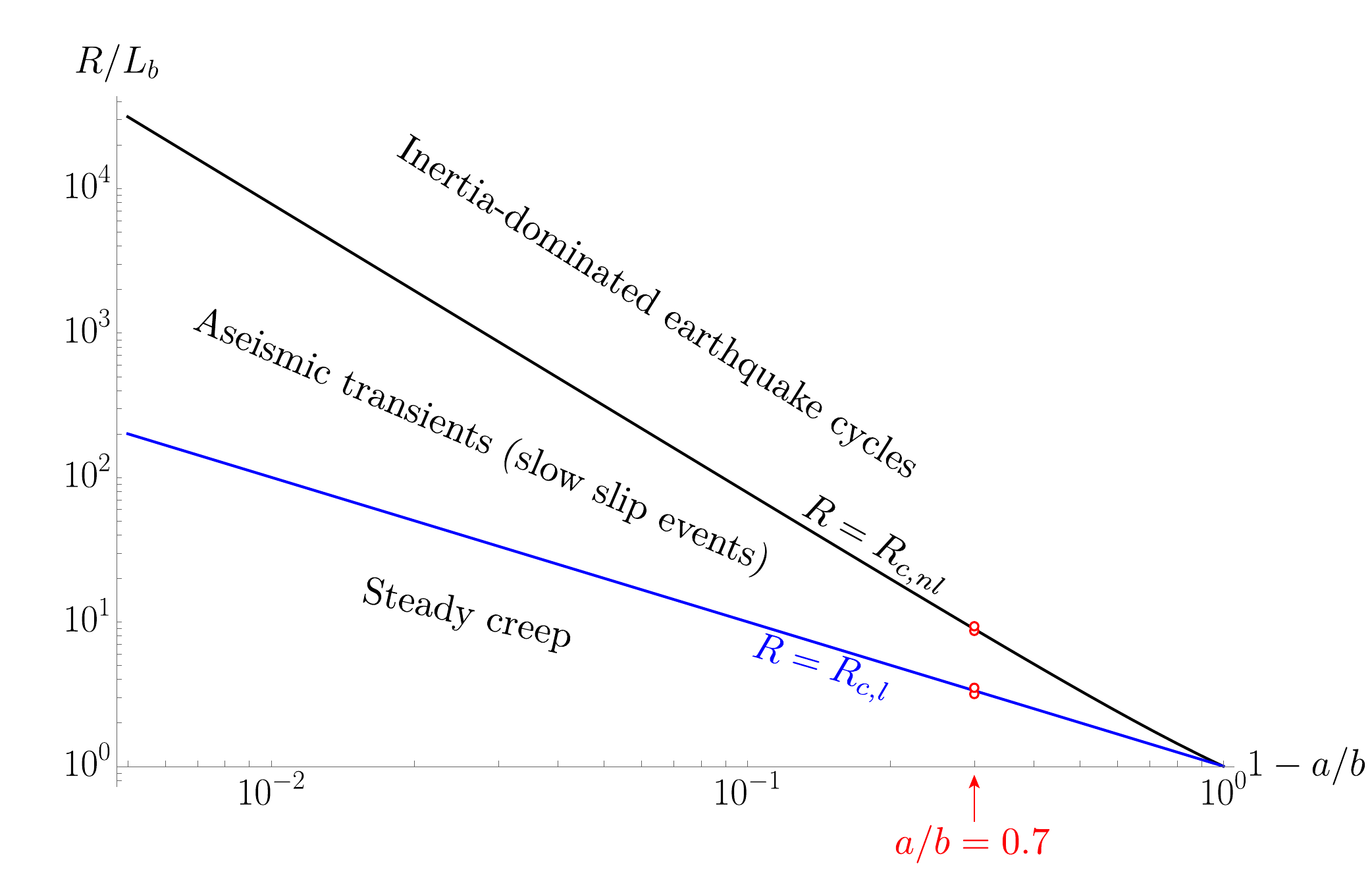}
    \caption{Left: Circular asperity of radius $R$ and $a/b=0.7$
    embedded within a $20 \times 20$~km planar fault.
    The surrounding velocity-strengthening region has $a/b=100$
    and creeps steadily at the imposed loading rate.
    Right: Stability diagram in the $(1-a/b,R/L_b)$ plane.
    The blue and black curves denote the linear and nonlinear
    critical radii, $R_{c,l}$ and $R_{c,nl}$, respectively,
    which delimit the regimes of steady creep, aseismic slip
    transients, and inertia-dominated earthquake cycles.
    The red markers indicate the critical radii corresponding
    to $a/b=0.7$ used to define the numerical verification cases.}
    \label{fig:Rob_benchmark}
\end{figure}

We consider a circular velocity-weakening asperity of radius $R$ embedded within a planar fault whose surrounding region undergoes stable creep, as illustrated in Fig.~\ref{fig:Rob_benchmark}-left. The frictional properties are spatially uniform within the asperity and satisfy $a/b=0.7$. Outside the asperity, $a/b=100$, such that the strongly velocity-strengthening surrounding region remains close to steady creep and effectively constrains the boundary of the velocity-weakening patch.

The nonlinear stability analysis of \citet{viesca_garagash_2025} admits two classes of nucleation solutions, referred to as \emph{free} and \emph{pinned}. In the free-nucleation problem, unstable acceleration develops within a velocity-weakening region sufficiently large that the accelerating patch does not interact with its boundaries. During the late quasi-static stage, the slip rate approaches the finite-time self-similar form $V(r,t) = \dfrac{D_c}{t_f-t} W\!\left(\dfrac{r}{R_f}\right)$, where \(t_f\) is the finite divergence time, \(W\) is the dimensionless similarity profile, and \(R_f\) is the radius of its compact support. Both \(W\) and \(R_f\) are determined as part of the nonlinear free-boundary problem rather than prescribed as model inputs. An accurate approximation for \(R_f\) is given by Eq.~(52) of \citet{viesca_garagash_2025}.

The free solution could therefore be used to verify the numerical solver. Such a test would require simulating a velocity-weakening region substantially larger than \(R_f\), identifying the accelerating patch during the late quasi-static stage, and estimating the divergence time \(t_f\). Verification would then consist of demonstrating that the rescaled numerical slip-rate profiles converge toward the theoretical similarity solution, $\dfrac{t_f-t}{D_c}V(r,t) \rightarrow W\left(\dfrac{r}{R_f}\right)$ as $t\rightarrow t_f$,
and that the measured radius of the accelerating patch converges toward the predicted value \(R_f\). This comparison must be performed before inertial effects become significant and the system transitions to dynamic rupture.

Here, instead, we adopt the pinned-asperity configuration because it provides direct control over the predicted stability transitions. In this configuration, nonlinear acceleration is constrained by the boundary of the circular velocity-weakening asperity. Its radius \(R\) is therefore a prescribed model parameter that can be varied directly across the analytical critical values. The resulting numerical response can then be classified as steady creep, bounded aseismic slip transients, or dynamic rupture without extracting an emergent similarity profile or nucleation radius from the solution.

The relevant elastofrictional length scale is
\begin{equation}
L_b=\frac{\mu D_c}{\sigma' b},
\end{equation}
where $\sigma'$ is the effective normal stress. Linear stability analysis predicts that steady creep loses stability when the asperity radius exceeds \citep{ciardo_viesca_2025,viesca_garagash_2025}
\begin{equation}
\frac{R_{c,l}}{L_b}
=
\frac{1.003059165\dots}{1-a/b}.
\label{eq:Rc_linear}
\end{equation}
For $R<R_{c,l}$, small perturbations decay and the asperity returns to steady creep, whereas for $R>R_{c,l}$ steady creep is linearly unstable and perturbations may grow into spontaneous slip transients.

Loss of linear stability does not necessarily lead to dynamic rupture. For a finite asperity, its boundary may constrain the nonlinear instability and prevent continued acceleration toward seismic slip rates. For the aging law, the nonlinear critical radius $R_{c,nl}$, defined as the minimum pinned radius capable of sustaining acceleration toward dynamic rupture, is approximated by \citep{viesca_garagash_2025}
\begin{equation}
\frac{R_{c,nl}}{L_b}
=
\frac{\pi}{4(1-a/b)^2}
\left[1 + 0.256(1-a/b)^2 + 0.0201(1-a/b)^4\right].
\label{eq:Rc_nonlinear}
\end{equation}

The two critical radii $R_{c,l}$ and $R_{c,nl}$ therefore delimit the three regimes shown in Fig.~\ref{fig:Rob_benchmark}-right. For $R<R_{c,l}$, the asperity is stable and returns to steady creep following a perturbation. For $R_{c,l}<R<R_{c,nl}$, steady creep is linearly unstable, but the asperity is too small to sustain continued nonlinear acceleration toward dynamic rupture; perturbations may therefore develop into bounded aseismic slip transients. Finally, for $R>R_{c,nl}$, the asperity is sufficiently large to sustain nonlinear acceleration toward seismic slip rates and nucleate dynamic rupture. To test whether the numerical framework reproduces these transitions, we perform simulations with asperity radii chosen to bracket both critical values.

The physical fault occupies the square domain
$\Gamma=[-10,10]\ {\rm km}\times[-10,10]\ {\rm km}$
and is embedded within the auxiliary domain required by the non-periodic spectral formulation,
$\Omega=[-20,20]\ {\rm km}\times[-20,20]\ {\rm km}$.
The physical fault is discretized into $150\times150$ square elements, corresponding to
$\Delta x_1=\Delta x_3=133.33\ {\rm m}$ and $22\,500$ fault elements. Including the padding region, the auxiliary domain contains $300\times300$ elements. The circular asperity is represented by assigning velocity-weakening properties to all elements whose centroids satisfy
$x_1^2+x_3^2\leq R^2$.
Its boundary is therefore approximated on the underlying Cartesian mesh.

\begin{figure}[!t]
    \centering
    \begin{overpic}[width=0.49\linewidth]{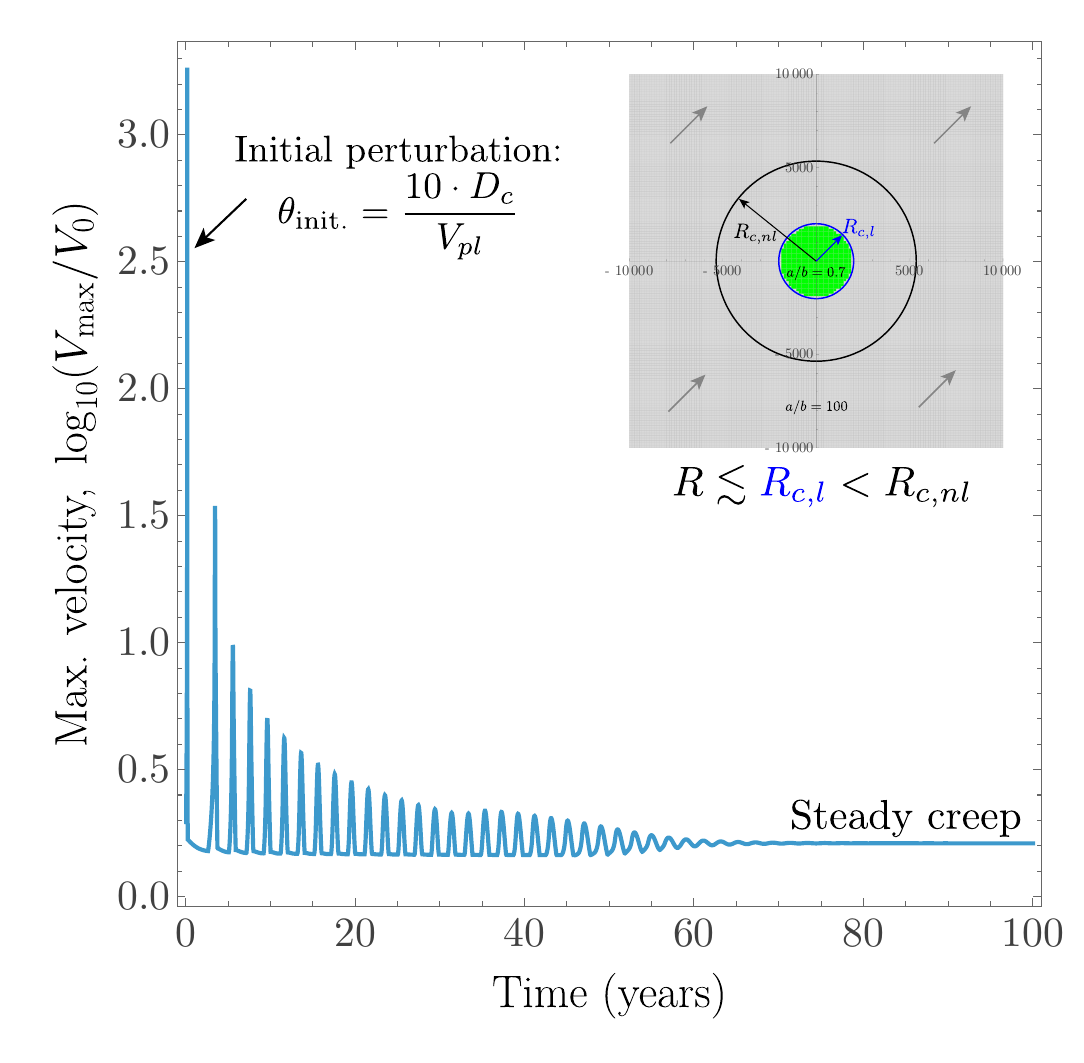}
        \put(3,93){\textbf{(a)}}
    \end{overpic}%
    \hfill
    \begin{overpic}[width=0.49\linewidth]{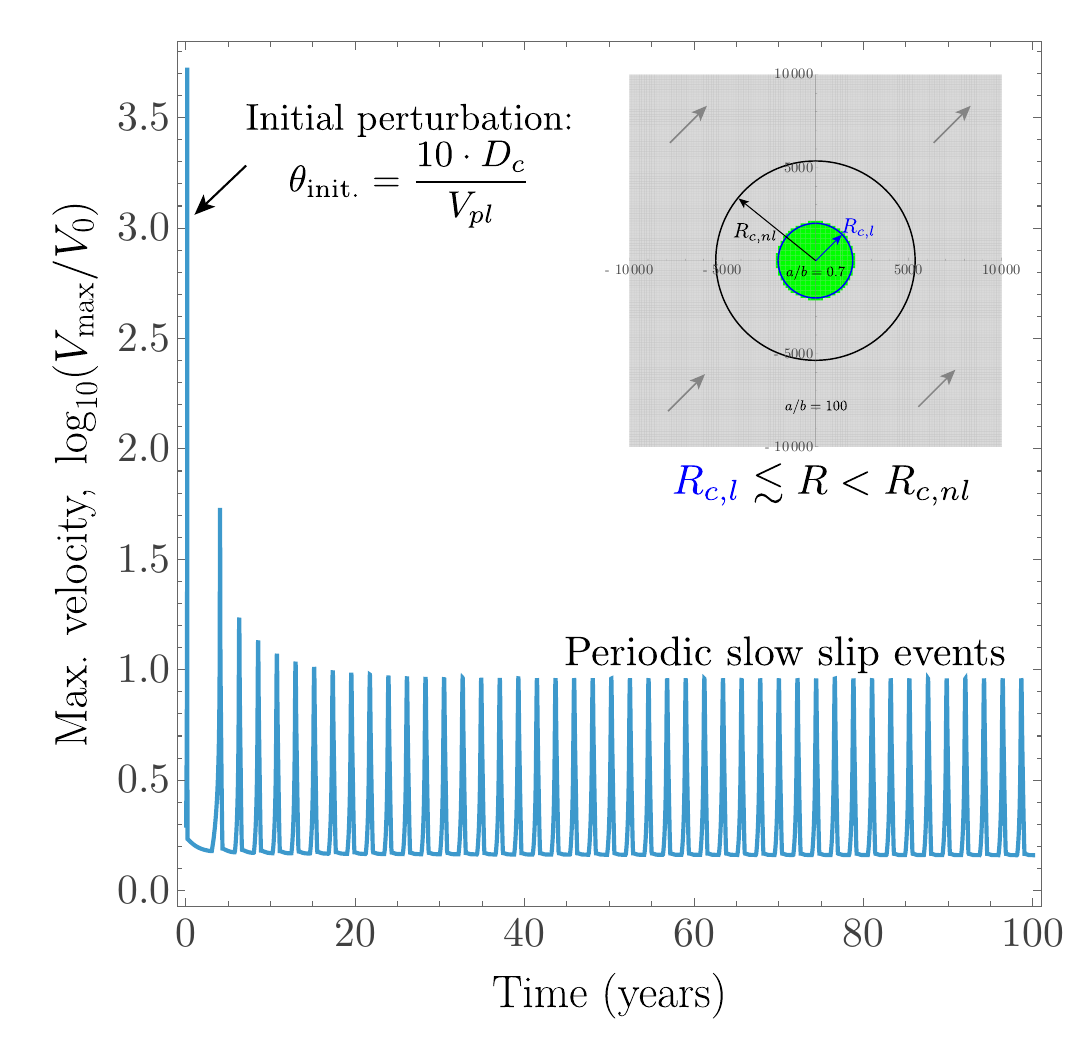}
        \put(3,93){\textbf{(b)}}
    \end{overpic}

    \vspace{0.3cm}

    \begin{overpic}[width=0.49\linewidth]{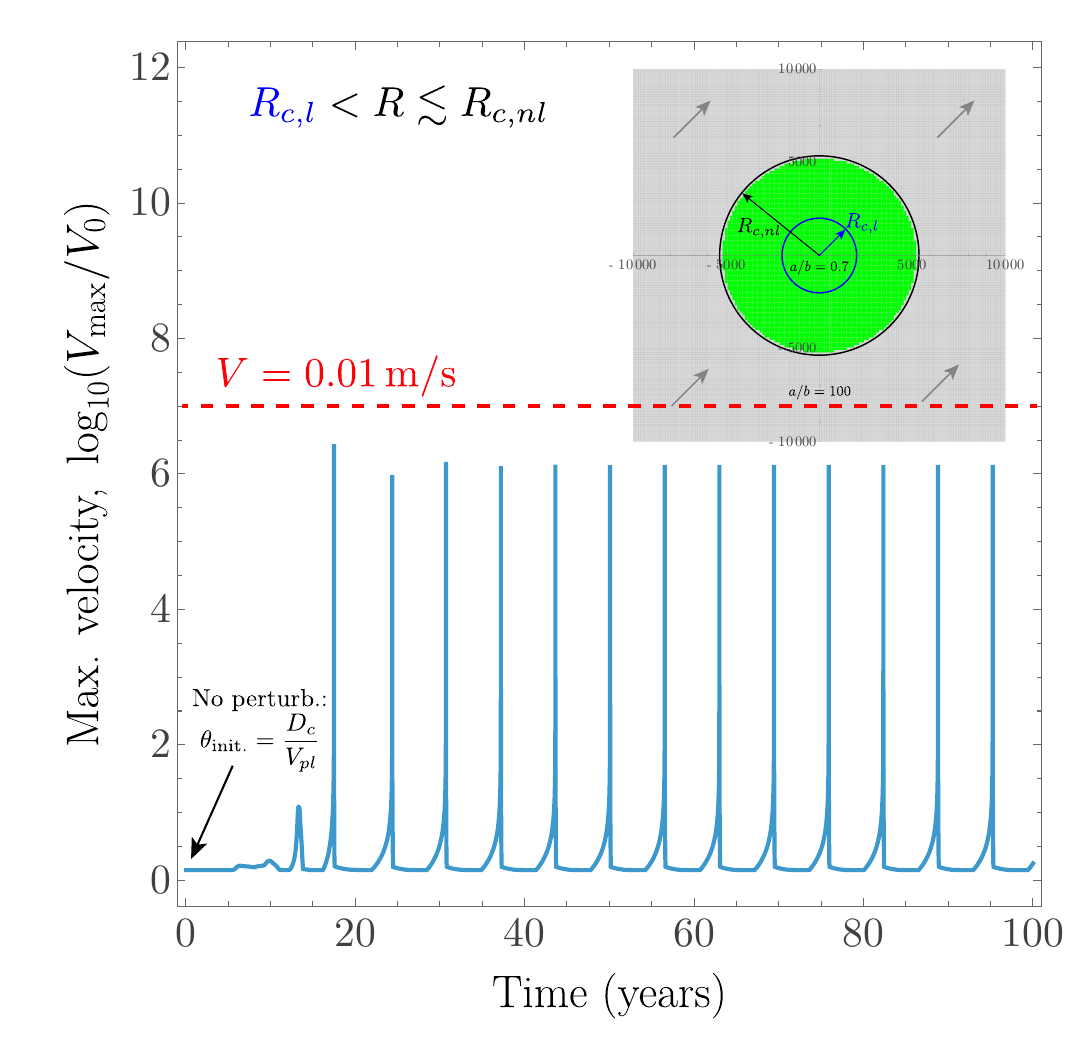}
        \put(3,93){\textbf{(c)}}
    \end{overpic}%
    \hfill
    \begin{overpic}[width=0.49\linewidth]{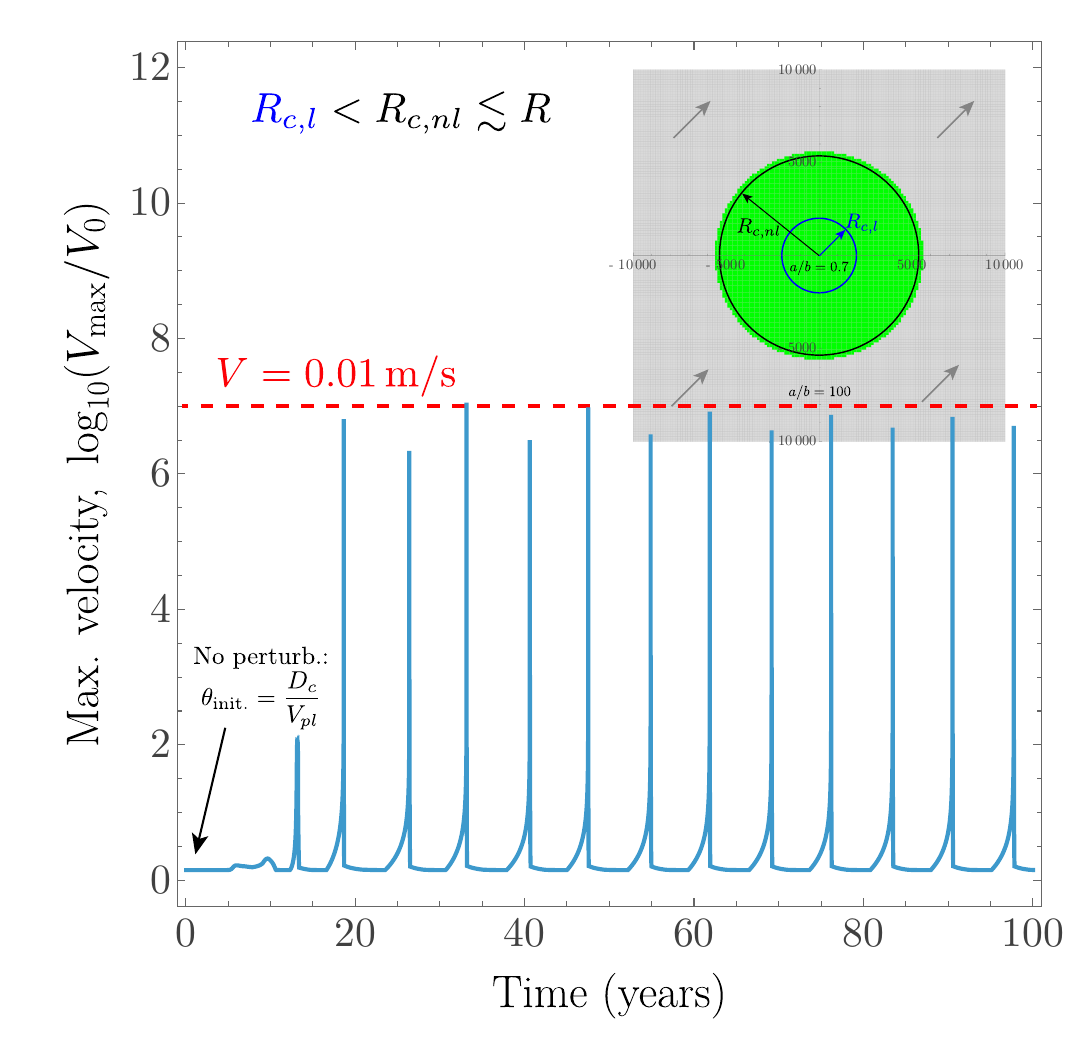}
        \put(3,93){\textbf{(d)}}
    \end{overpic}

    \caption{Evolution of the maximum slip rate for asperity radii
    (a) $R=1900$~m, (b) $R=2100$~m, (c) $R=5200$~m, and
    (d) $R=5600$~m. Cases (a) and (b) bracket the linear critical
    radius $R_{c,l}$, whereas cases (c) and (d) bracket the nonlinear
    critical radius $R_{c,nl}$. The red dashed lines in panels (c)
    and (d) indicate the seismic slip-rate threshold
    $V_{\mathrm{dyn}}=10^{-2}\,\mathrm{m\,s^{-1}}$.
    The insets show the discretized asperity relative to the
    theoretical critical radii.}
    \label{fig:Rob_validation}
\end{figure}

The elastic medium is characterized by
$E=60\ {\rm GPa}$, $\nu=0$, and $\mu=30\ {\rm GPa}$, with shear- and compressional-wave speeds
$c_s=3464\ {\rm m\,s^{-1}}$ and
$c_p=\sqrt{2}\,c_s\simeq4899\ {\rm m\,s^{-1}}$.
The choice $\nu=0$ ensures that an axisymmetric distribution of unidirectional slip produces an axisymmetric traction response, consistent with the assumptions of the theoretical analysis.

The effective normal stress, characteristic slip distance, reference friction coefficient, and reference slip rate are spatially uniform and given by
$\sigma'=50\ {\rm MPa}$,
$D_c=10^{-2}\ {\rm m}$,
$f_0=0.6$, and
$V_0=10^{-9}\ {\rm m\,s^{-1}}$.
With $b=0.01$, these parameters yield $L_b=600\ {\rm m}$. For $a/b=0.7$, Eqs.~\eqref{eq:Rc_linear} and \eqref{eq:Rc_nonlinear} give
\begin{equation}
R_{c,l}=2006.12\ {\rm m},
\qquad
R_{c,nl}=5355.77\ {\rm m}.
\end{equation}

The fault is loaded in a fixed in-plane direction with equal slip-rate components of
$10^{-9}\ {\rm m\,s^{-1}}$ along $x_1$ and $x_3$. The resulting creep-rate magnitude, $V_{\mathrm{pl}}=\sqrt{2}\,V_0=\sqrt{2}\times10^{-9}\ {\rm m\,s^{-1}}$,
is prescribed uniformly as the initial slip rate. The initial state variable $\theta_{\mathrm{init.}}$ is also spatially uniform, and the background shear traction is chosen such that the prescribed slip rate and state satisfy the local traction equilibrium, including radiation damping.

Four asperity radii are considered,
\begin{equation}
R=\{1900,\ 2100,\ 5200,\ 5600\}\ {\rm m},
\end{equation}
corresponding to $R/L_b=\{3.17,\ 3.50,\ 8.67,\ 9.33\}$.
The first two cases bracket the linear critical radius $R_{c,l}$ and are perturbed from steady sliding by setting
$\theta_{\mathrm{init.}} = 10D_c/V_{\mathrm{pl}}$.
The last two cases bracket the nonlinear critical radius $R_{c,nl}$ and are initialized at steady state, $\theta_{\mathrm{init.}} = D_c/V_{\mathrm{pl}}$, allowing the nonlinear transition to be assessed without an imposed state perturbation. Each simulation is advanced for up to $100$ years using the adaptive time-marching procedure described in Section~\ref{sec:time_marching}.

\subsubsection{Results}
\label{sec:circular_asperity_results}
Figure~\ref{fig:Rob_validation} shows the evolution of the maximum slip rate for the four asperity radii. The first two cases are initialized away from steady state and therefore exhibit an initial response to the prescribed state perturbation. For $R=1900$ m, below $R_{c,l}$, the perturbation generates a sequence of aseismic transients whose amplitudes progressively decrease (Fig.~\ref{fig:Rob_validation} top-left). The oscillations decay after approximately $60$ years, after which the asperity approaches steady creep. The numerically attained creep rate is slightly larger than the prescribed value $V_{\mathrm{pl}}=\sqrt{2}V_0$.

For $R=2100$ m, immediately above $R_{c,l}$, the transient amplitudes do not decay. Instead, the solution approaches a sustained sequence of recurring aseismic slip events with approximately constant peak slip rate and recurrence interval (Fig.~\ref{fig:Rob_validation} top-right). The contrasting responses of the two cases reproduce the transition from stable creep to recurring aseismic transients predicted by the linear stability analysis.

The simulations with $R=5200$ and $5600$ m are initialized at steady state and bracket $R_{c,nl}$. For $R=5200$ m, recurring large-amplitude aseismic transients develop, with peak slip rates reaching $\log_{10}\left(V_{\max}/V_0\right)\simeq6.3$, while remaining below the seismic threshold, $\log_{10}\left(V_{\mathrm{dyn}}/V_0\right)=7$.
The finite asperity boundary therefore arrests the nonlinear acceleration for $R<R_{c,nl}$ (Fig.~\ref{fig:Rob_validation} bottom-left).

For $R=5600$ m, above $R_{c,nl}$, successive slip transients increase in amplitude until the seismic threshold is reached (Fig.~\ref{fig:Rob_validation} bottom-right). The asperity is therefore sufficiently large to sustain nonlinear acceleration toward dynamic rupture.

The numerical results bracket both theoretical critical radii and recover the predicted regimes of steady creep, recurring aseismic transients, and dynamic rupture.

\subsection{SCEC SEAS benchmark BP7-FD-A}

The previous verification problem tested whether the numerical framework reproduces analytically predicted transitions between stable creep, aseismic slip transients, and dynamic rupture. We now consider the SCEC SEAS BP7-FD-A benchmark, which provides a standardized fully dynamic three-dimensional earthquake-cycle problem for comparison among independent numerical methods \citep{lambert_seas_nodate}. Here, verification is based on agreement with previously submitted benchmark solutions over both interseismic and coseismic phases.

\begin{figure}[!t]
    \centering
    \includegraphics[width=0.49\linewidth]{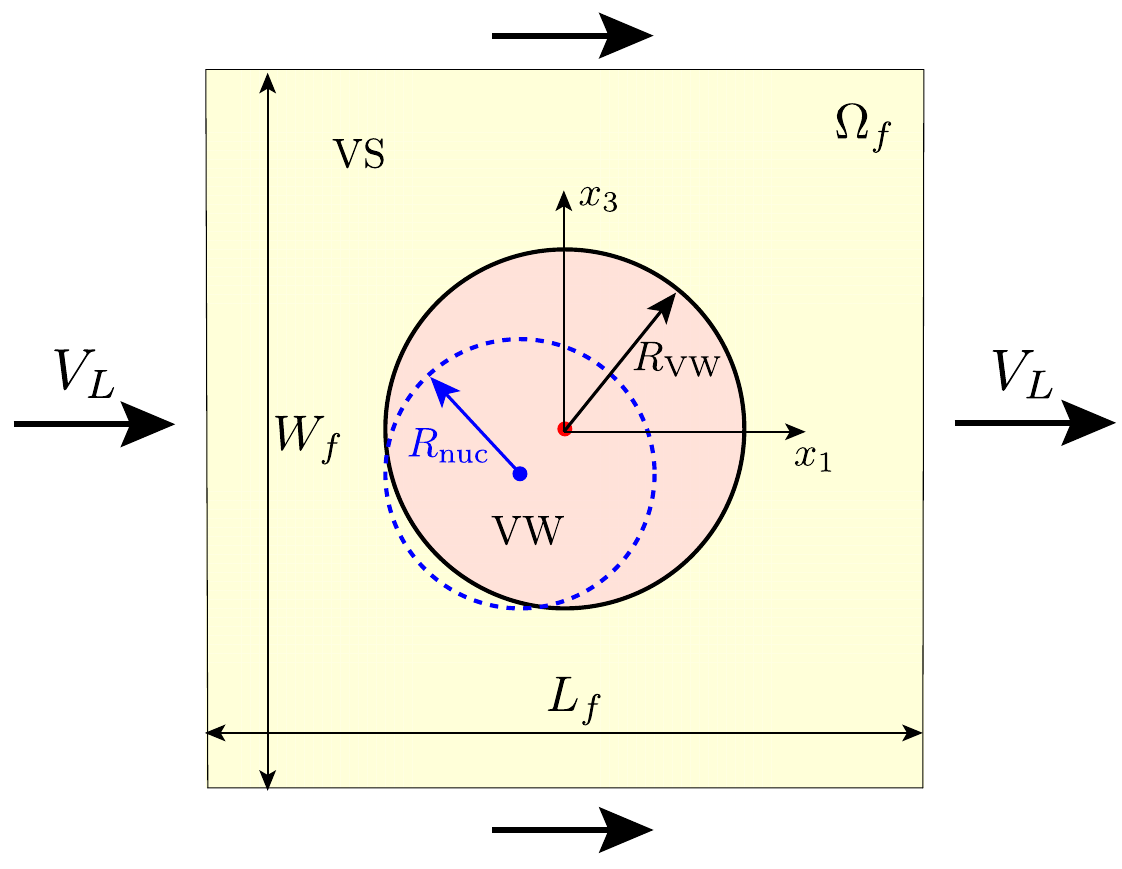}%
    \hfill
    \includegraphics[width=0.49\linewidth]{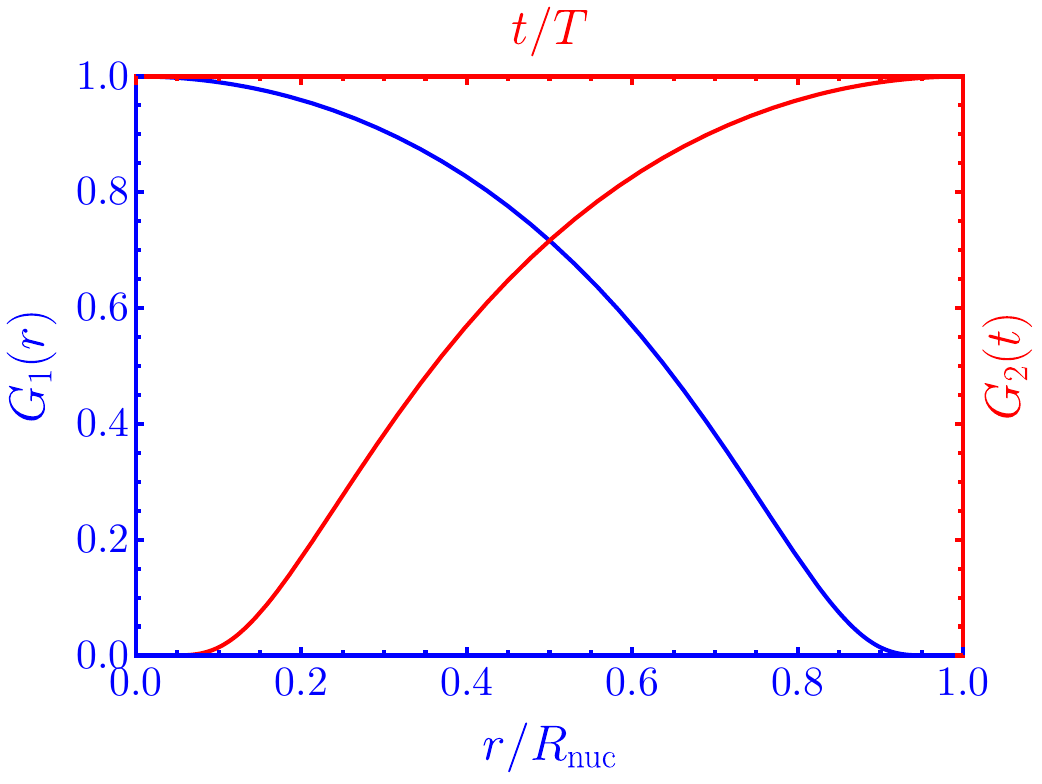}
    \caption{SCEC SEAS BP7-FD-A benchmark configuration.
    Left: Circular velocity-weakening asperity of radius
    $R_{\mathrm{VW}}$ embedded within the rate-and-state frictional
    region $\Omega_f$ and surrounded by prescribed steady creep.
    The artificial nucleation perturbation is centered at
    $(x_{1,\mathrm{nuc}},x_{3,\mathrm{nuc}})=(-50,-50)$~m
    and has radius $R_{\mathrm{nuc}}$.
    Right: Spatial and temporal functions defining the nucleation
    perturbation: $G_1(r)$ (blue) describes its compact spatial
    support, whereas $G_2(t)$ (red) describes its smooth increase
    from zero to full amplitude over the interval $0<t<T$.}
    \label{fig:Scec_problem}
\end{figure}

\subsubsection{Problem definition}
\label{sec:SCEC_problem_definition}

The BP7-FD-A benchmark considers a planar fault embedded in an unbounded, homogeneous, isotropic, linear elastic medium. In the original benchmark notation, the fault lies in the $(x_2,x_3)$ plane and is normal to $x_1$. To remain consistent with the notation adopted throughout this work, we map the benchmark coordinates $(x_2,x_3)$ onto the in-plane coordinates $(x_1,x_3)$ used here. The resulting configuration is illustrated in Fig.~\ref{fig:Scec_problem}-left.

Rate-and-state friction is imposed within the square region
$\Omega_f=[-L_f,L_f]\times[-W_f,W_f]$, with
$L_f=W_f=400\ {\rm m}$. Outside $\Omega_f$, the fault is prescribed to creep steadily along the $x_1$ direction at the imposed loading rate,
\begin{equation}
\dot{\delta}_1=V_L,
\qquad
\dot{\delta}_3=0.
\end{equation}
Within $\Omega_f$, a circular velocity-weakening asperity of radius
$R_{\mathrm{VW}}=200\ {\rm m}$ is centered at the origin and surrounded by a velocity-strengthening region, as illustrated in Fig.~\ref{fig:Scec_problem}. The evolution-effect parameter $b=b_0$ is spatially uniform, whereas the direct-effect parameter is prescribed as
\begin{equation}
a(x_1,x_3)=
\begin{cases}
a_0, & r\leq R_{\mathrm{VW}},\\[3pt]
a_{\max}, & r>R_{\mathrm{VW}},
\end{cases}
\qquad
r=\sqrt{x_1^2+x_3^2},
\label{eq:SCEC_a_distribution}
\end{equation}
with $a_0=0.004$, $a_{\max}=0.016$, and $b_0=0.01$.

Unlike the logarithmic rate-and-state friction law introduced in Section~\ref{sec:friction}, the BP7-FD-A benchmark employs a regularized formulation that remains well behaved as the slip rate approaches zero \citep{lambert_seas_nodate}. The frictional resistance vector is
\begin{equation}
\boldsymbol{\tau}_f
=
\sigma' f_c(V,\theta)
\frac{\dot{\boldsymbol{\delta}}}{V},
\qquad
V=\left\|\dot{\boldsymbol{\delta}}\right\|,
\end{equation}
where
\begin{equation}
f_c(V,\theta)
=
a\,
\sinh^{-1}
\left[
\frac{V}{2V_*}
\exp
\left(
\frac{
f_*+b\ln\left(V_*\theta/D_c\right)
}{a}
\right)
\right].
\label{eq:SCEC_regularized_friction}
\end{equation}
The state variable evolves according to the aging law \eqref{eq:agingLawLog}.

\begin{table*}[t]
\centering
\caption{Parameters used for the SCEC SEAS BP7-FD-A benchmark simulation.}
\label{scecTable}
\renewcommand{\arraystretch}{1.15}
\begin{tabularx}{\textwidth}{
>{\raggedright\arraybackslash}X
>{\centering\arraybackslash}p{0.25\textwidth}}
\toprule
\textbf{Parameter} & \textbf{Value} \\
\midrule
Density, $\rho$
& $2670\ {\rm kg\,m^{-3}}$ \\

Shear-wave speed, $c_s$
& $3.464\ {\rm km\,s^{-1}}$ \\

Shear modulus, $\mu$
& $32.04\ {\rm GPa}$ \\

Poisson's ratio, $\nu$
& $0.25$ \\

Direct-effect parameter inside the VW asperity, $a_0$
& $0.004$ \\

Direct-effect parameter in the VS region, $a_{\max}$
& $0.016$ \\

Evolution-effect parameter, $b_0$
& $0.01$ \\

Effective normal stress, $\sigma'$
& $25\ {\rm MPa}$ \\

Characteristic slip distance, $D_c$
& $0.50\ {\rm mm}$ \\

Plate rate, $V_p$
& $10^{-9}\ {\rm m\,s^{-1}}$ \\

Imposed creep rate, $V_L$
& $10^{-9}\ {\rm m\,s^{-1}}$ \\

Initial slip rate, $V_{\mathrm{init}}$
& $10^{-9}\ {\rm m\,s^{-1}}$ \\

Reference slip rate, $V_*$
& $10^{-6}\ {\rm m\,s^{-1}}$ \\

Reference friction coefficient, $f_*$
& $0.6$ \\

Velocity-weakening radius, $R_{\mathrm{VW}}$
& $200\ {\rm m}$ \\

Rate-and-state region half-length, $L_f$
& $400\ {\rm m}$ \\

Rate-and-state region half-width, $W_f$
& $400\ {\rm m}$ \\

Benchmark-recommended cell size
& $10\ {\rm m}$ \\

Final simulation time
& $10\ {\rm yr}$ \\

Nucleation perturbation amplitude, $\Delta\tau_0$
& $1.75\ {\rm MPa}$ \\

Nucleation radius, $R_{\mathrm{nuc}}$
& $150\ {\rm m}$ \\

Nucleation ramp duration, $T$
& $1\ {\rm s}$ \\

Nucleation center, $(x_{1,\mathrm{nuc}},x_{3,\mathrm{nuc}})$
& $(-50,-50)\ {\rm m}$ \\
\bottomrule
\end{tabularx}
\end{table*}

The fault is initialized at the uniform slip rate
$V_{\mathrm{init}}=10^{-9}\ {\rm m\,s^{-1}}$, with the state variable initially at steady state, $\theta(x_1,x_3,0) = D_c/V_{\mathrm{init}}$.
The reference shear traction is chosen consistently with the steady-state frictional strength corresponding to $V_{\mathrm{init}}$.

The first dynamic event is initiated by an additional shear-traction perturbation applied in the loading direction and centered at
\begin{equation}
\mathbf{x}_{\mathrm{nuc}}
=
(x_{1,\mathrm{nuc}},x_{3,\mathrm{nuc}})
=
(-50,-50)\ {\rm m}.
\end{equation}
The perturbation is
\begin{equation}
\Delta\tau_{\mathrm{nuc}}(x_1,x_3,t)
=
\Delta\tau_0\,
G_1(r_{\mathrm{nuc}})
G_2(t),
\label{eq:SCEC_nucleation}
\end{equation}
where
$r_{\mathrm{nuc}} = \sqrt{ (x_1-x_{1,\mathrm{nuc}})^2 + (x_3-x_{3,\mathrm{nuc}})^2}$.
The spatial dependence is defined by the smooth compactly supported function
\begin{equation}
G_1(r)
=
\begin{cases}
\displaystyle
\exp\left(
\frac{r^2}{r^2-R_{\mathrm{nuc}}^2}
\right),
& r<R_{\mathrm{nuc}},\\[8pt]
0,
& r\geq R_{\mathrm{nuc}},
\end{cases}
\label{eq:SCEC_nucleation_space}
\end{equation}
whereas its temporal evolution is
\begin{equation}
G_2(t)
=
\begin{cases}
\displaystyle
\exp\left[
\frac{(t-T)^2}{t(t-2T)}
\right],
& 0<t<T,\\[8pt]
1,
& t\geq T.
\end{cases}
\label{eq:SCEC_nucleation_time}
\end{equation}
Thus, the perturbation is confined within a circular region of radius $R_{\mathrm{nuc}}$ and increases smoothly to its full amplitude over the interval $0<t<T$, after which it remains constant. The benchmark prescribes $\Delta\tau_0=1.75\ {\rm MPa}$, $R_{\mathrm{nuc}}=150\ {\rm m}$, and $T=1\ {\rm s}$. The spatial and temporal functions are shown in the right panel of Fig.~\ref{fig:Scec_problem}.

The benchmark parameters adopted in the present simulations are summarized in Table~\ref{scecTable}.

\subsubsection{Results}

\begin{figure}[!t]
    \centering
    \includegraphics[width=0.49\linewidth]{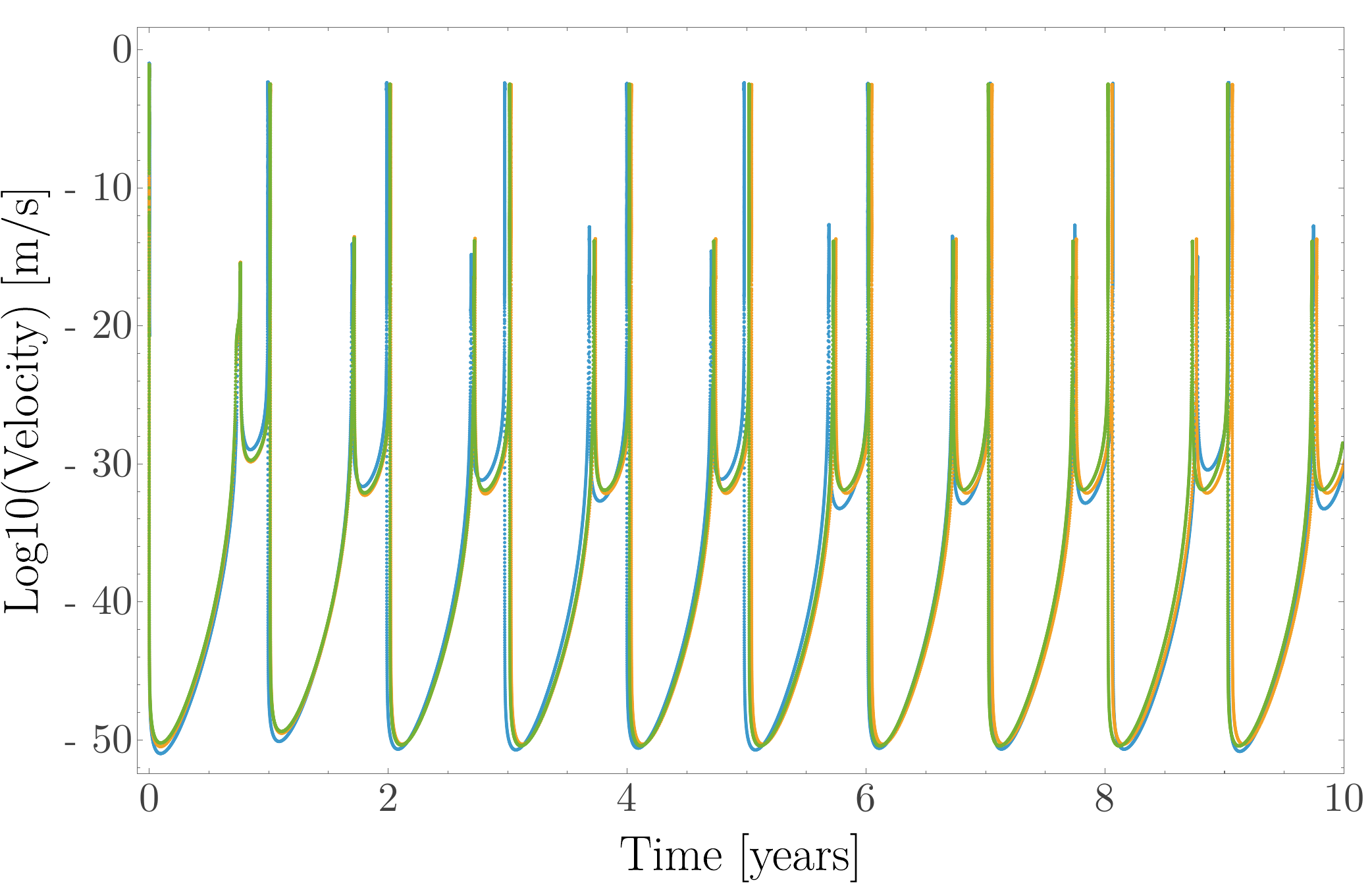}%
    \hfill
    \includegraphics[width=0.49\linewidth]{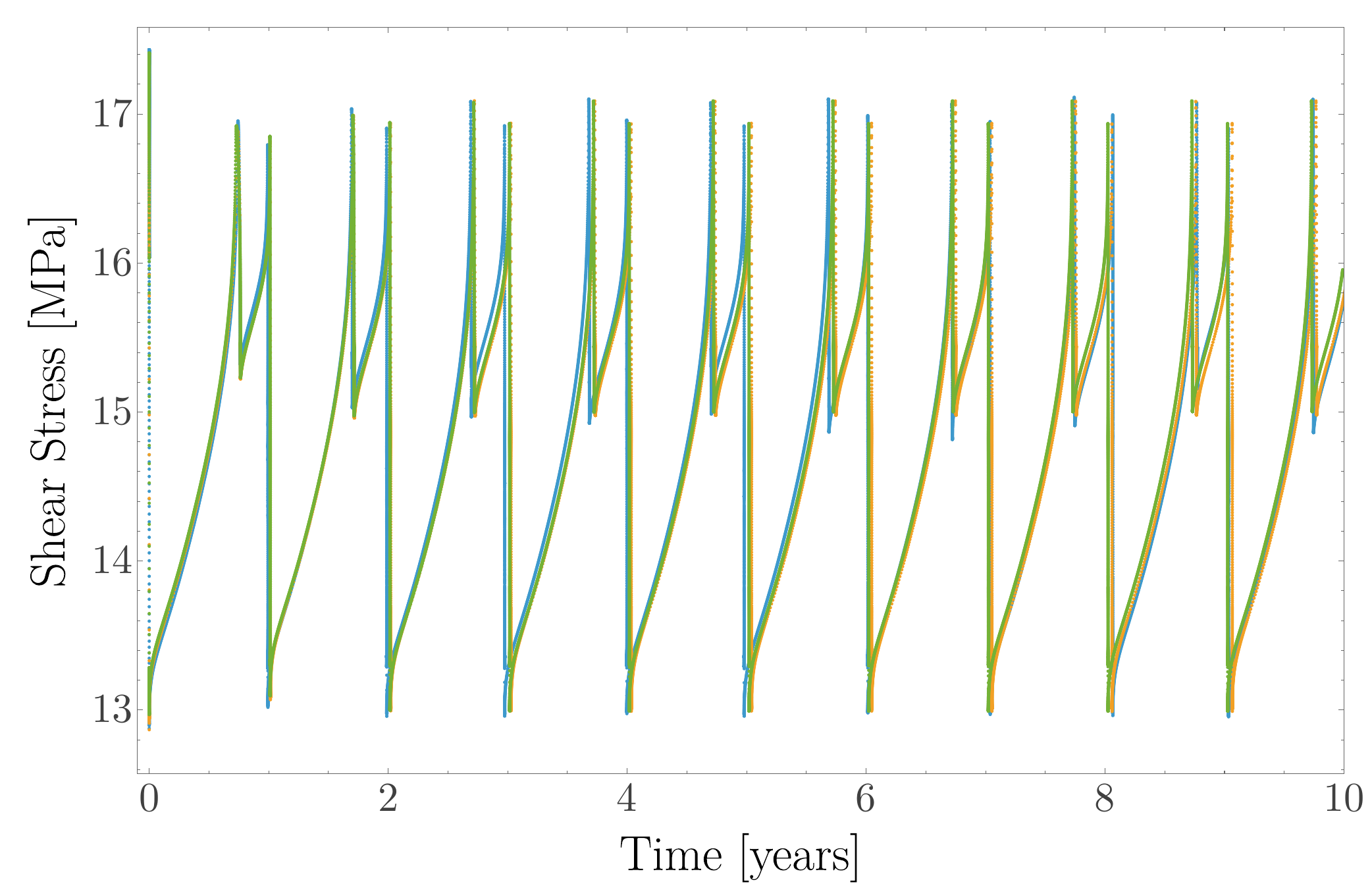}

    \vspace{0.3cm}

    \includegraphics[width=0.49\linewidth]{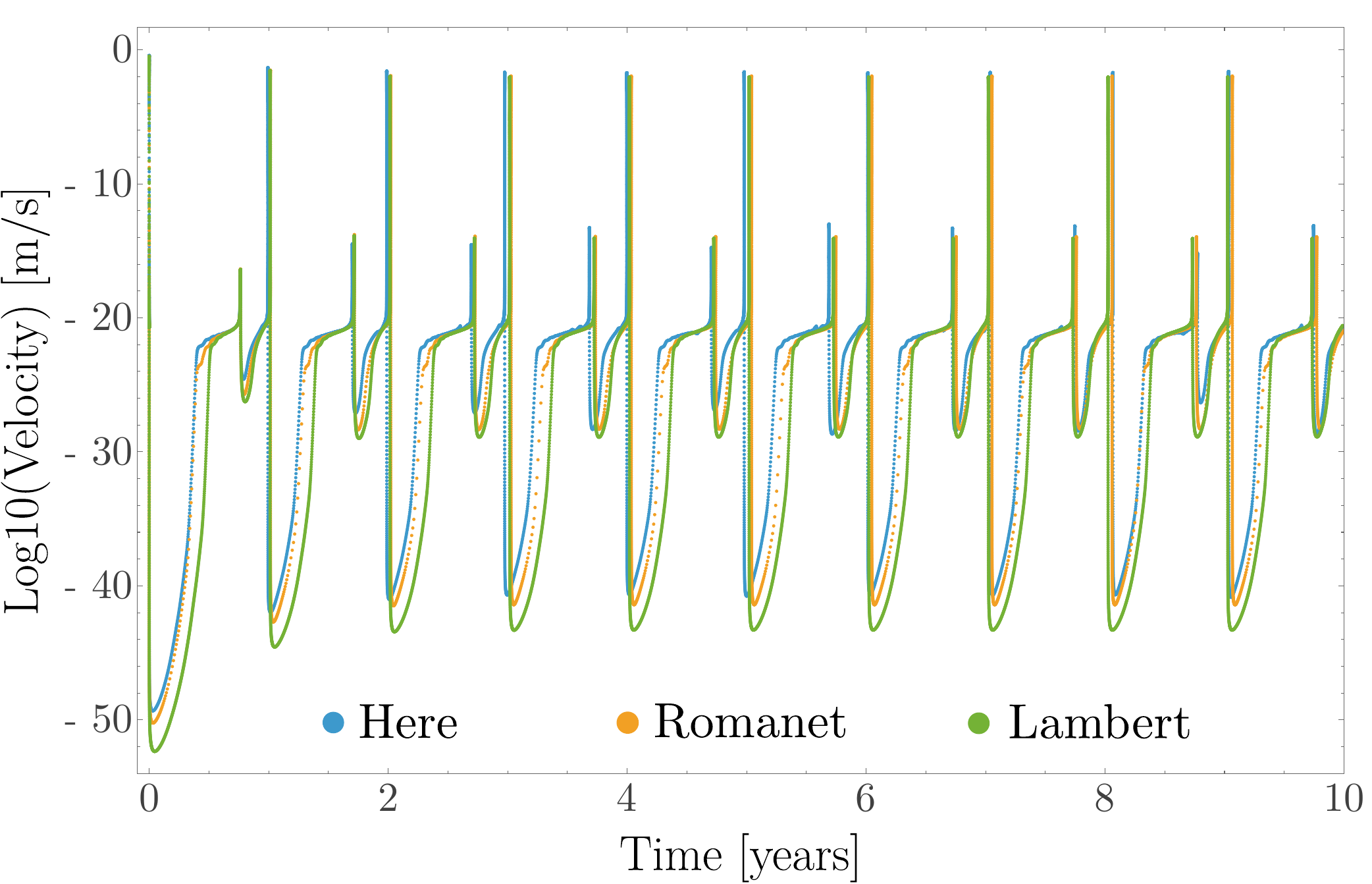}%
    \hfill
    \includegraphics[width=0.49\linewidth]{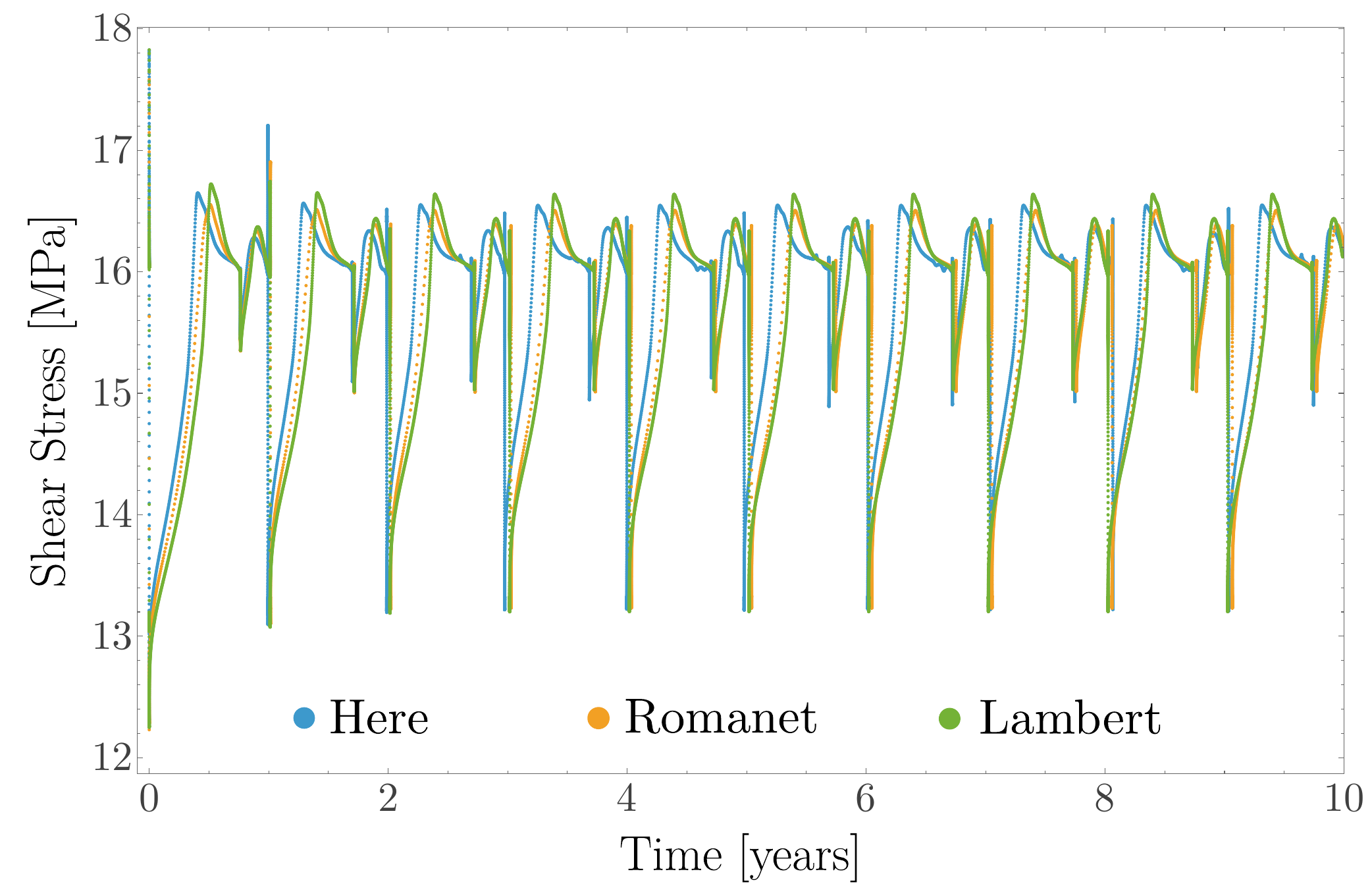}

    \caption{Comparison of the present solution with the independent
    solutions of Romanet and Lambert for the SCEC SEAS BP7-FD-A
    benchmark over the ten-year simulation.
    Top: Resultant slip-rate and shear-stress histories at
    $(x_1,x_3)=(0,0)$~m.
    Bottom: Corresponding histories at $(x_1,x_3)=(100,100)$~m.}
    \label{figSCEC_validation}
\end{figure}

\begin{figure}[!t]
    \centering
    \includegraphics[width=0.49\linewidth]{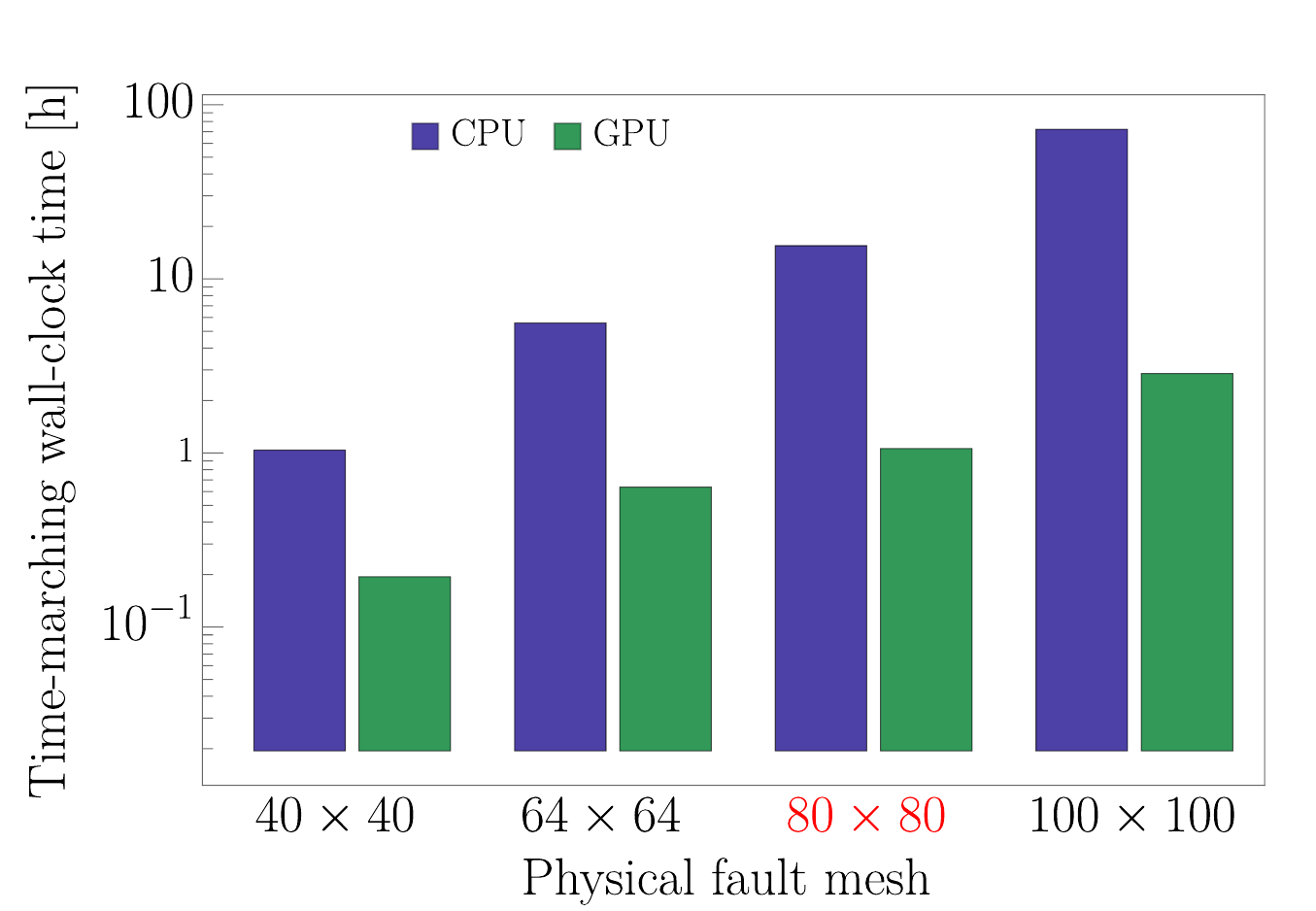}%
    \hfill
    \includegraphics[width=0.49\linewidth]{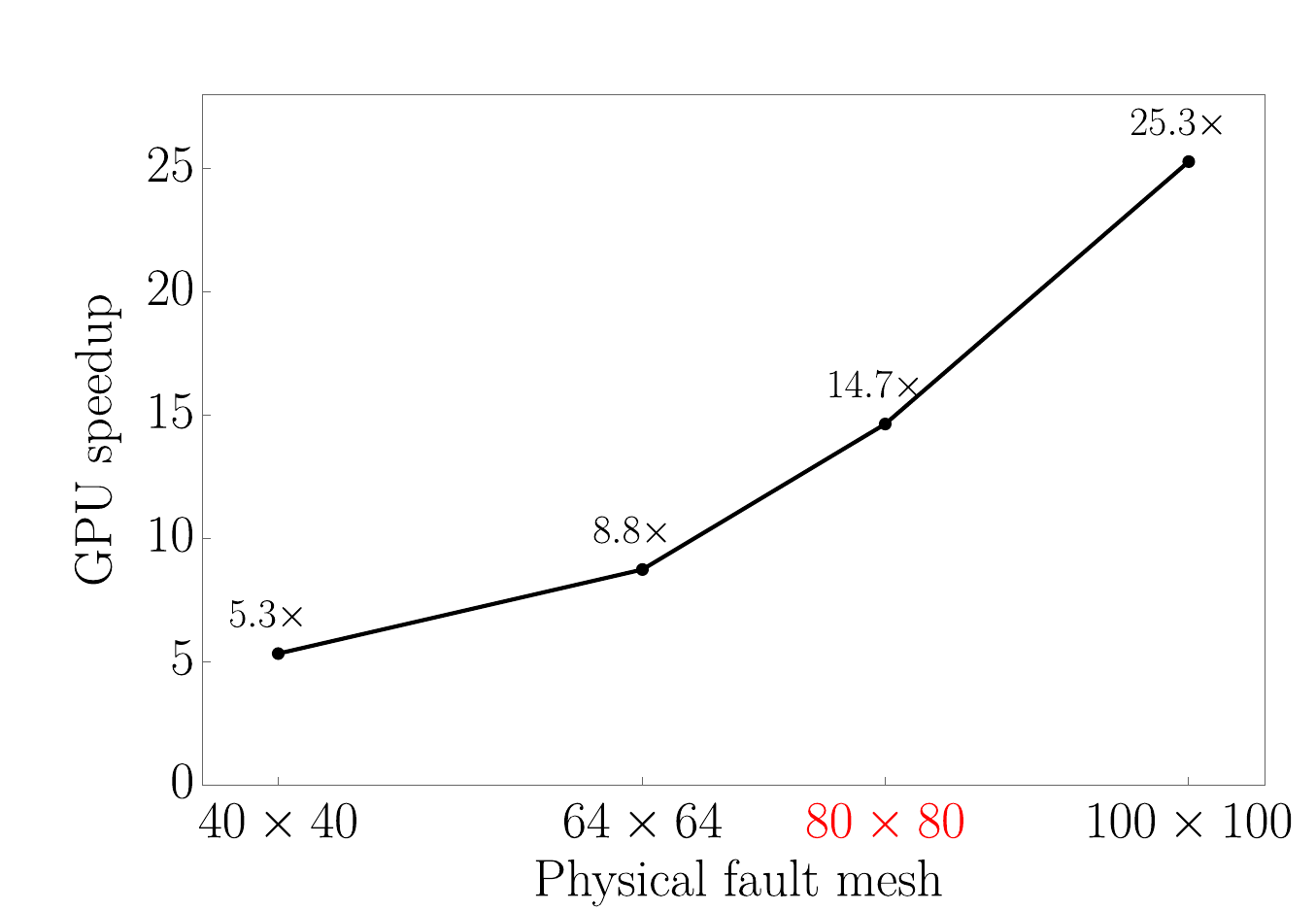}
    \caption{Time-marching performance for the ten-year SCEC SEAS 
    BP7-FD-A simulations at four spatial resolutions. 
    Left: Wall-clock times for the CPU implementation using 
    16 CPU cores and the GPU-assisted implementation using one 
    NVIDIA A100 GPU. A logarithmic vertical scale is used because 
    the measured runtimes span more than two orders of magnitude. 
    Right: Corresponding GPU speedup, defined as 
    $S_{\mathrm{march}}=T_{\mathrm{CPU}}/T_{\mathrm{GPU}}$. 
    The $80 \times 80$-element reference discretization used for 
    benchmark verification is highlighted in red. 
    The CPU and GPU-assisted calculations used the same 
    pre-integrated kernels, numerical settings, and output operations. 
    Kernel pre-integration is excluded from these timings.}
    \label{fig:SCEC_performance_scaling}
\end{figure}
\paragraph{Benchmark comparison}
Figure~\ref{figSCEC_validation} compares the present solution with the independently obtained Romanet and Lambert benchmark solutions, available through the SCEC SEAS code-verification repository (\url{https://strike.scec.org/cvws/seas/}), at two prescribed on-fault observation points. Panels at the top show the evolution of resultant slip rate and shear stress at the center of the velocity-weakening asperity, $(x_1,x_3)=(0,0)$ m, whereas panels at the bottom show the corresponding quantities at $(x_1,x_3)=(100,100)$ m.

At the asperity center, the three solutions remain in close agreement throughout the ten-year simulation. The present formulation reproduces the sequence of major dynamic events, the smaller interevent slip-rate accelerations, and the long periods of very low slip rate separating successive events. The corresponding shear-stress history is also closely reproduced, including the gradual interseismic stress buildup, the smaller stress variations associated with the intermediate transients, and the abrupt stress drops accompanying the major dynamic events.

A similarly good agreement is obtained at $(x_1,x_3)=(100,100)$ m. At this location, the slip-rate and stress histories exhibit a more complex sequence of intermediate transients, providing a more stringent test of the spatially varying fault response. Nevertheless, the present solution closely follows the reference solutions in the timing and amplitude of both the major events and the smaller intervening accelerations, as well as in the associated stress evolution.

Small differences in the timing of individual transients become visible over the later earthquake cycles, but no systematic drift in the recurrence behavior or event amplitudes is observed. Both the Romanet and Lambert reference solutions employ periodic SBIEM formulations, whereas the present solution
uses the non-periodic formulation developed here. In addition, the Romanet solution employs a different time-stepping algorithm from that adopted in the present implementation. At this stage, it is difficult to determine whether the small discrepancies among the solutions originate from the periodic versus
non-periodic treatment, differences in the time-stepping algorithms, or other implementation details not yet identified.


The agreement at two distinct locations within the velocity-weakening asperity, and simultaneously in both slip rate and shear stress, demonstrates that the non-periodic SBIEM accurately reproduces the coupled interseismic and fully dynamic response of the BP7-FD-A benchmark over the complete earthquake sequence.

\paragraph{Computational performance}

All performance measurements reported below were obtained on Northwestern University's Quest high-performance computing cluster. Kernel pre-integration was performed using 32 CPU cores, whereas the CPU time-marching simulations used 16 CPU cores. 
The GPU-assisted simulations were performed on a single NVIDIA A100 PCIe GPU with 40~GB of device memory. The CUDA kernels were compiled using CUDA 11.8. Mathematica 13.2 was used.
The CPU and GPU-assisted simulations used the same pre-integrated kernels, numerical tolerances, adaptive time-stepping parameters, and output settings. The reported time-marching wall-clock times include the same output operations in both implementations but exclude the one-time kernel pre-integration.

The performance tests use four discretizations of the same BP7-FD-A configuration: $40\times40$, $64\times64$, $80\times80$, and $100\times100$ physical fault elements, corresponding to $\Delta x=20$, $12.5$, $10$, and $8$~m, respectively. The $80\times80$ discretization is the reference resolution used for the benchmark verification, while the remaining discretizations are included to examine computational scaling.

Figure~\ref{fig:SCEC_performance_scaling}-left compares the CPU and GPU-assisted time-marching wall-clock times for the complete ten-year simulations. As the physical mesh is refined from $40\times40$ to $100\times100$ elements, the CPU runtime increases from $1.04$ to $72.20$~h, whereas the GPU-assisted runtime increases from $0.194$ to $2.855$~h. The corresponding speedups, shown in Fig.~\ref{fig:SCEC_performance_scaling}-right, are $5.34\times$, $8.75\times$, $14.65\times$, and $25.29\times$ for the four discretizations, respectively. The increasing speedup shows that GPU acceleration becomes progressively more effective as both the number of Fourier modes and the length of the finite elastodynamic histories increase. For the reference $80\times80$-element problem, the CPU calculation required $15$~h $29$~min $56$~s, whereas the GPU-assisted calculation required $1$~h $3$~min $28$~s, corresponding to a time-marching speedup of approximately $14.7\times$.

It is worth mentioning that the reported speedups are based only on the measured wall-clock times for the CPU and GPU configurations used here. Differences in hardware cost and power consumption are not considered.

The time-marching measurements above assume that the non-periodic elastodynamic kernels have already been constructed. We next quantify the one-time cost of this preprocessing stage and examine how this cost is amortized when the same kernels are reused.

\begin{figure}[!t]
    \centering
    \includegraphics[width=0.49\linewidth]{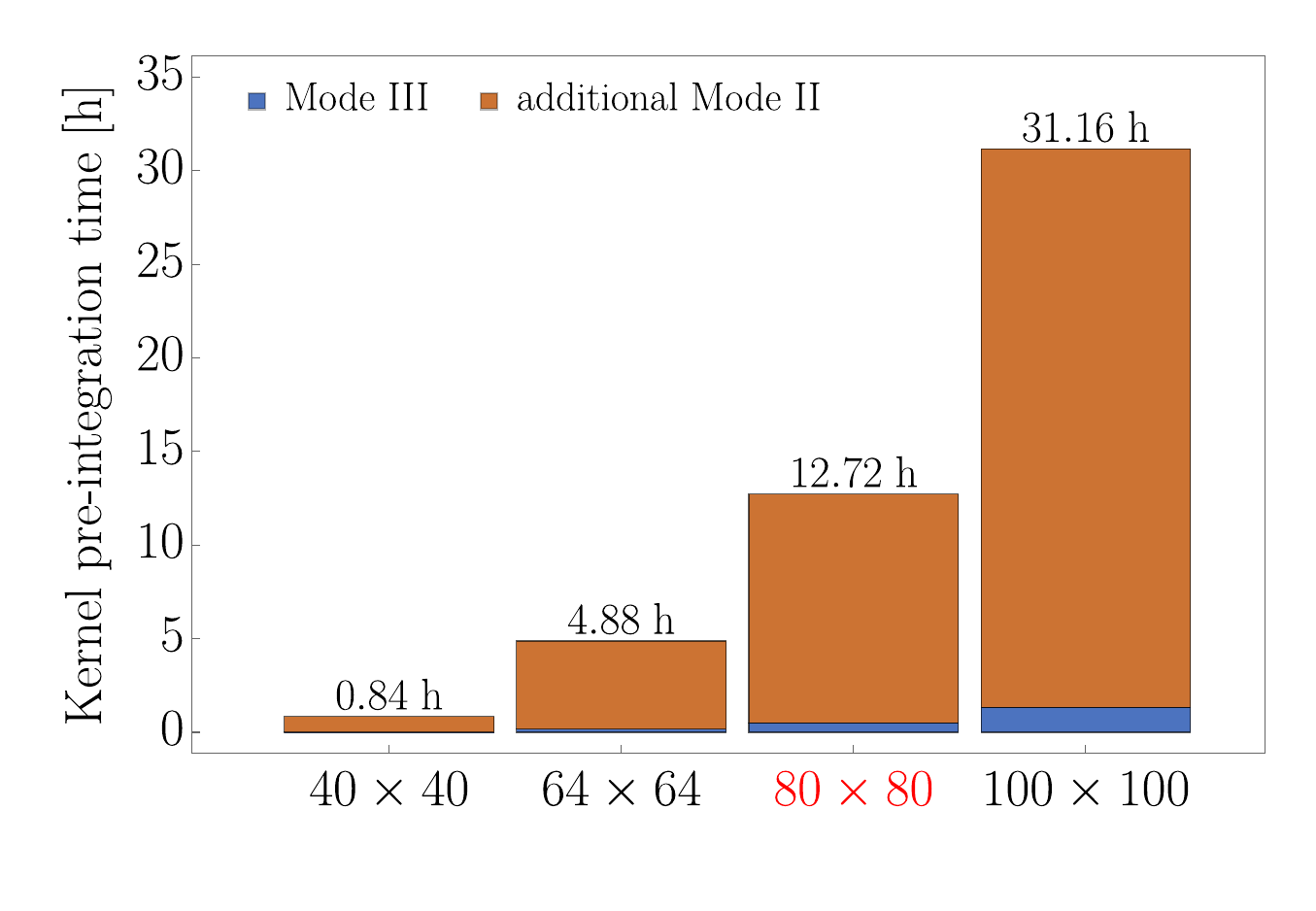}%
    \hfill
    \includegraphics[width=0.49\linewidth]{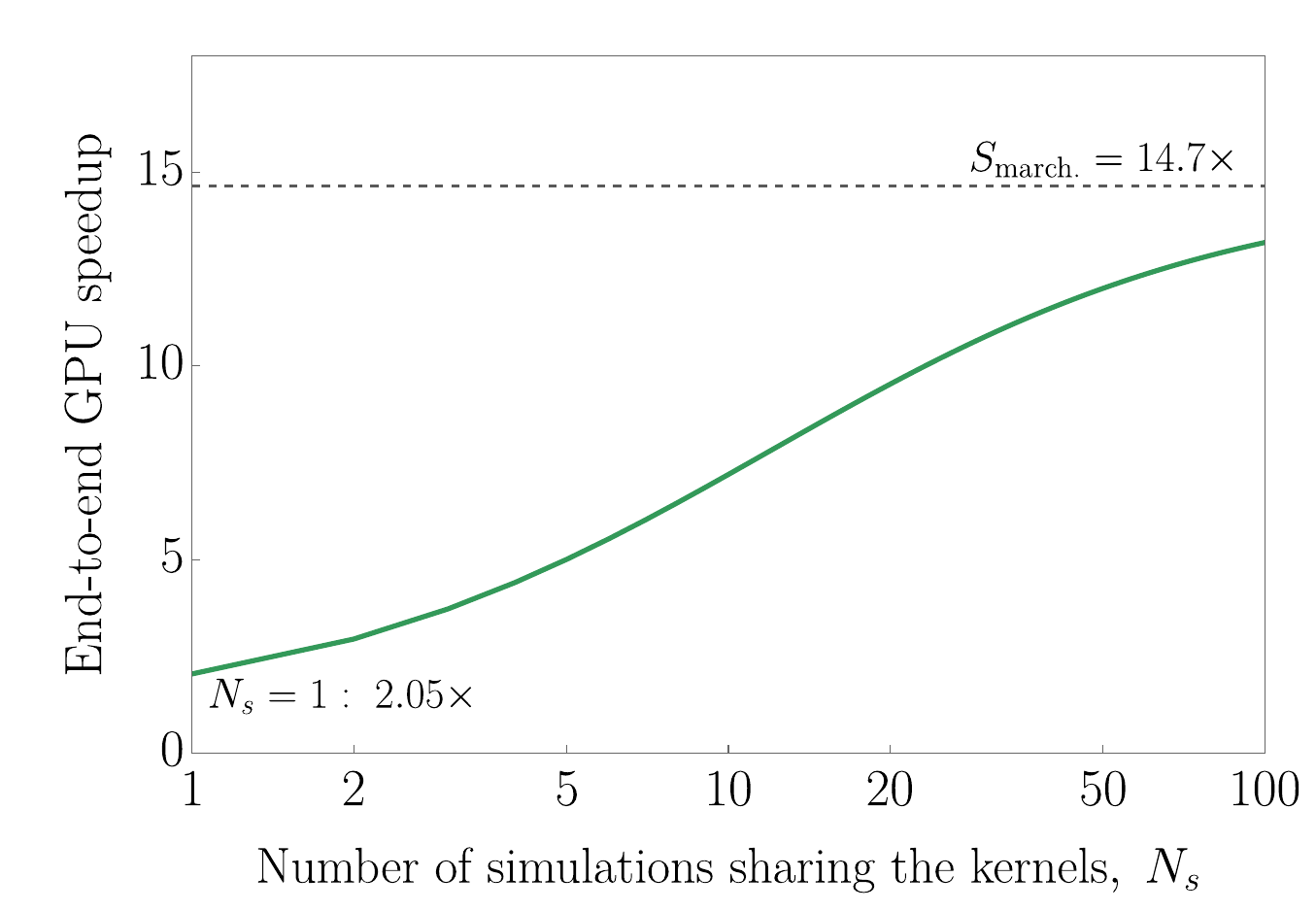}
    \caption{Computational cost of kernel pre-integration and its 
    amortization across repeated simulations. 
    Left: Wall-clock time required to construct the three-dimensional 
    non-periodic kernels for different spatial discretizations of 
    the BP7-FD-A problem. The reference $80 \times 80$-element 
    discretization is highlighted in red. The stacked bars show 
    the contributions from evaluation of the mode-III kernel and 
    of the additional mode-II contribution. Array assembly and 
    trapezoidal time integration require a negligible fraction of 
    the total computational time and are not shown separately. 
    All kernel pre-integrations were performed using 32 CPU cores. 
    Right: End-to-end GPU speedup for the reference 
    $80 \times 80$-element ($\Delta x=10$~m) problem as a function 
    of the number of simulations $N_s$ sharing the same 
    pre-integrated kernels. The curve is obtained from 
    Eq.~\eqref{eq:amortization} using the measured preprocessing 
    and time-marching costs. For a single simulation requiring 
    kernel construction, the end-to-end speedup is approximately 
    $2.05\times$. As the preprocessing cost is amortized over 
    repeated simulations, the cumulative speedup approaches the 
    measured time-marching speedup of approximately $14.7\times$.}
    \label{fig:amortization}
\end{figure}

The elastodynamic kernels need to be pre-integrated only \textit{once} for a given fault geometry, elastic properties, spatial discretization, and minimum time step, and can subsequently be reused by simulations sharing the same elastodynamic discretization. For instance, changes in
the fault frictional properties do not require recomputation of the kernels, provided that the spatial discretization and minimum time step remain unchanged. For the $\Delta x_1=\Delta x_3=10$~m BP7-FD-A configuration, kernel pre-integration required $12.72$~h using 32 CPU
cores, as shown in the left panel of Fig.~\ref{fig:amortization}. Including this one-time preprocessing cost, the computational times for a first simulation starting without precomputed kernels are approximately $28.22$~h for the CPU workflow and $13.78$~h for the GPU-assisted
workflow, corresponding to an end-to-end speedup of approximately $2.05\times$.

The left panel of Fig.~\ref{fig:amortization} shows how the computational cost of kernel pre-integration increases with spatial resolution. For physical grids containing $40\times40$, $64\times64$, $80\times80$, and $100\times100$ elements, the measured pre-integration times are
$0.84$, $4.88$, $12.72$, and $31.16$~h, respectively. At all four resolutions, the computational cost is dominated by evaluation of the additional mode-II contribution, which accounts for approximately $96$--$97\%$ of the total pre-integration time. Evaluation of the mode-III kernel accounts for most of the remaining cost, whereas array assembly and trapezoidal pre-integration together contribute less than $0.03\%$ and are therefore not shown separately. Over the range of resolutions considered here, the measured total pre-integration time scales approximately as $n^{3.95}$, where $n$ denotes the number of elements along one side of the physical fault. This empirical scaling is steeper than the $\mathcal{O}(n^3)$ growth in the number of stored mode--time entries, indicating that the average numerical cost per kernel entry also increases with spectral resolution.

Because kernel pre-integration is performed only once, its cost can be amortized over multiple simulations sharing the same elastodynamic discretization. For $N_s$ such simulations, the cumulative end-to-end GPU speedup is
\begin{equation}
S_{\mathrm{tot}}(N_s) = \frac{T_{\mathrm{pre}}+N_s T_{\mathrm{CPU}}}{T_{\mathrm{pre}}+N_s T_{\mathrm{GPU}}},
\label{eq:amortization}
\end{equation}
where $T_{\mathrm{pre}}$ denotes the one-time kernel pre-integration cost, while $T_{\mathrm{CPU}}$ and $T_{\mathrm{GPU}}$ denote the wall-clock times of one CPU and GPU-assisted time-marching simulation, respectively. The right panel of Fig.~\ref{fig:amortization} shows the resulting speedup for the reference $80\times80$-element problem. For a single simulation requiring kernel construction, the end-to-end speedup is approximately $2.05\times$. The speedup increases as the same kernels are reused and progressively approaches the time-marching value of $14.7\times$ as the preprocessing cost becomes small relative to the accumulated simulation cost.

For the finer $100\times100$-element discretization, including the measured $31.16$~h pre-integration cost gives first-simulation times of approximately $103.37$~h for the CPU workflow and $34.02$~h for the GPU-assisted workflow. The resulting end-to-end speedup is approximately $3.04\times$. Thus, the benefit of GPU acceleration increases with problem size even before the kernel-construction cost is amortized over multiple simulations.

Memory requirements provide a second practical constraint on the size of the three-dimensional simulations. The dominant persistent storage is associated with arrays that retain the complete finite-memory dimension. These comprise the two real-valued pre-integrated mode-II and mode-III kernels, the real-valued slip-rate histories for the two in-plane components, and the corresponding complex-valued spectral-slip histories. Denoting by $N_1N_3$ the number of modes on the auxiliary Fourier grid and by $N_t$ the number of stored time levels, the raw storage required by these arrays in double precision is
\begin{equation}
M_{\mathrm{mem}} = \left( 2\times8 + 2\times8 + 2\times16 \right) N_1N_3N_t = 64N_1N_3N_t
\quad\mathrm{bytes}.
\label{eq:memory}
\end{equation}
The three terms correspond, respectively, to the two real kernel arrays, the two real slip-rate histories, and the two complex spectral-slip histories.

For a physical $n\times n$ mesh, the non-periodic auxiliary Fourier grid contains $2n\times2n$ points. For a fixed fault geometry, $N_t\propto1/\Delta t_{\min}$ and therefore increases approximately linearly with spatial resolution because $\Delta t_{\min}\propto\Delta x$. Consequently, $N_1\sim N_3\sim n$ and $N_t=\mathcal{O}(n)$ under uniform refinement, giving a dominant memory requirement of $\mathcal{O}(n^3)$.

\begin{table}[t]
\centering
\caption{Estimated storage required by the dominant arrays for the BP7-FD-A discretizations considered here. The two kernels and the two slip-rate histories are stored as double-precision real values, whereas the two spectral-slip histories are complex-valued. Memory values are reported in decimal GB and assume one copy of each array. Smaller two-dimensional arrays, FFT workspace, temporary allocations, and possible host--device copies are not included.}
\label{tab:memory}
\begin{tabular}{ccccccc}
\hline
Physical grid &
Auxiliary grid &
$N_t$ &
Kernels &
Slip-rate histories &
Spectral-slip histories &
Total \\
&
&
&
[GB] &
[GB] &
[GB] &
[GB] \\
\hline
$40\times40$   & $80\times80$   & 566  & 0.058 & 0.058 & 0.116 & 0.232 \\
$64\times64$   & $128\times128$ & 906  & 0.238 & 0.238 & 0.475 & 0.950 \\
$80\times80$   & $160\times160$ & 1132 & 0.464 & 0.464 & 0.927 & 1.855 \\
$100\times100$ & $200\times200$ & 1415 & 0.906 & 0.906 & 1.811 & 3.622 \\
\hline
\end{tabular}
\end{table}

Table~\ref{tab:memory} shows that the dominant arrays require approximately $1.85$~GB for the reference $80\times80$-element problem and approximately $3.62$~GB for the $100\times100$-element discretization. These values quantify the raw storage of the principal history-dependent arrays rather than the peak memory allocated by the complete program. Additional memory is required for smaller two-dimensional arrays, including the pre-summed kernels and current spectral fields, as well as for the FFT workspace, temporary arrays, and implementation-dependent copies.

Importantly, the spectral histories are stored in fixed-length circular buffers of depth $N_t$. Their storage therefore remains bounded and does not increase with the total simulated duration. Spatial resolution, rather than the number of simulated earthquake cycles, is consequently the principal control on memory usage.

\section{Simulation of intersonic rupture in an elastic half-space}
\label{sec:intersonic_halfspace}

\begin{figure}[!t]
    \centering
    \includegraphics[width=\linewidth]{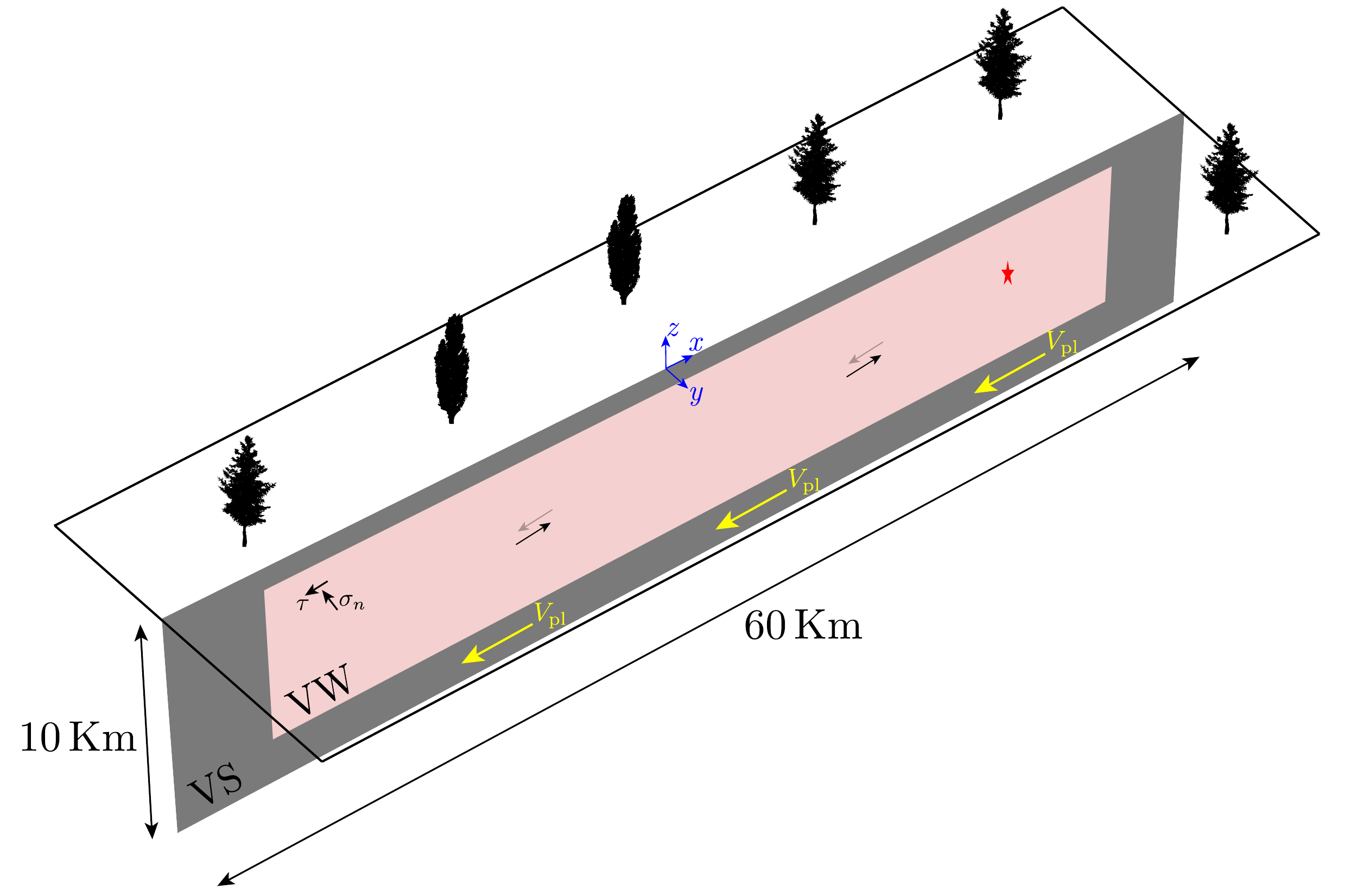}
    \caption{Geometry of the three-dimensional strike-slip fault 
    intersecting a free surface, approximately represented using 
    the method of images. The vertical fault is $60$~km long 
    and $10$~km deep and intersects a traction-free surface at 
    $z=0$. The central velocity-weakening (VW) region is surrounded 
    by velocity-strengthening (VS) portions of the fault. 
    Steady tectonic loading is imposed in the along-strike direction 
    at the plate rate $V_{\mathrm{pl}}$. The red star marks the 
    center of the imposed nucleation perturbation.}
    \label{fig:intersonic_geometry}
\end{figure}

Having verified the numerical formulation against analytical stability predictions and the SCEC SEAS BP7-FD-A benchmark, we finally consider a three-dimensional rupture in an elastic half-space. This example is designed to demonstrate the ability of the approach to resolve the off-fault elastodynamic wavefield associated with intersonic rupture. When the rupture speed exceeds the shear-wave speed, shear-wave disturbances emitted by the advancing rupture front form a Mach front. The resulting Mach cone provides a characteristic signature of intersonic propagation and a direct diagnostic of the fully elastodynamic response.

\subsection{Problem definition}
\label{sec:intersonic_problem}

We consider a vertical strike-slip fault in an elastic half-space, with the physical medium occupying $z\leq0$. The fault extends $60$ km along strike, in the $x$-direction, and $10$ km in depth, as illustrated in Fig.~\ref{fig:intersonic_geometry}.

To account for the free surface while retaining the full-space Green's functions underlying the non-periodic SBIEM, we employ the method of images. The physical fault at $z<0$ is mirrored across $z=0$, yielding an extended computational fault. For each point $(x,z)$ on the physical fault, the corresponding image point $(x,-z)$ is constrained by
\begin{equation}
\delta_x(x,-z,t)=\delta_x(x,z,t),
\qquad
V_x(x,-z,t)=V_x(x,z,t),
\label{eq:image_x}
\end{equation}
and
\begin{equation}
\delta_z(x,-z,t)=-\delta_z(x,z,t),
\qquad
V_z(x,-z,t)=-V_z(x,z,t),
\label{eq:image_z}
\end{equation}
Thus, the along-strike component is symmetric across the free surface, whereas the vertical component is antisymmetric. The corresponding shear tractions satisfy the same conditions,
\begin{equation}
\tau_x(x,-z,t)=\tau_x(x,z,t),
\qquad
\tau_z(x,-z,t)=-\tau_z(x,z,t).
\end{equation}
These constraints are enforced throughout the time integration.

\begin{table*}[t]
\centering
\caption{Geometric, elastic, frictional, loading, and nucleation parameters used in the intersonic rupture simulation.}
\label{tab:intersonic_parameters}
\renewcommand{\arraystretch}{1.15}
\begin{tabularx}{\textwidth}{
>{\raggedright\arraybackslash}X
>{\centering\arraybackslash}p{0.30\textwidth}}
\toprule
\textbf{Parameter} & \textbf{Value} \\
\midrule

Physical fault dimensions
& $60\times10\ {\rm km}$ \\

Element size, $\Delta x=\Delta z$
& $200\ {\rm m}$ \\

Shear modulus, $\mu$
& $30\ {\rm GPa}$ \\

Poisson's ratio, $\nu$
& $0.25$ \\

Density, $\rho$
& $2500\ {\rm kg\,m^{-3}}$ \\

Shear-wave speed, $c_s$
& $3464\ {\rm m\,s^{-1}}$ \\

Compressional-wave speed, $c_p$
& $6000\ {\rm m\,s^{-1}}$ \\

Reference friction coefficient, $f_0$
& $0.6$ \\

Evolution-effect parameter, $b$
& $0.01$ \\

Minimum $a/b$
& $0.2$ \\

Outer velocity-strengthening $a/b$
& $1.5$ \\

Surface characteristic slip distance, $D_c^{\rm surf}$
& $3\times10^{-2}\ {\rm m}$ \\

Deep characteristic slip distance, $D_c^{\rm deep}$
& $10^{-2}\ {\rm m}$ \\

Maximum normal stress, $\sigma_n^{\max}$
& $50\ {\rm MPa}$ \\

Plate rate, $V_{\rm pl}$
& $10^{-9}\ {\rm m\,s^{-1}}$ \\

Nucleation center, $(x_{\rm nuc},d_{\rm nuc})$
& $(20,\ 4.5)\ {\rm km}$ \\

Nucleation radius, $R_{\rm nuc}$
& $1\ {\rm km}$ \\

Maximum nucleation stress increment, $\Delta\tau_{\max}$
& $3\ {\rm MPa}$ \\

Simulation duration
& $8\ {\rm s}$ \\

\bottomrule
\end{tabularx}
\end{table*}

In three dimensions, this construction provides only an approximate representation of the traction-free boundary. At $z=0$, indeed, it enforces
$\sigma_{zx}=\sigma_{zy}=0$ and $u_z=0$, rather than the complete condition
$\sigma_{zx}=\sigma_{zy}=\sigma_{zz}=0$.
Nevertheless, \citet{lapusta_three-dimensional_2009}, using a periodic SBIEM, showed that, for predominantly strike-slip rupture, the resulting solutions closely reproduce those obtained with numerical methods that impose the traction-free surface explicitly. We therefore adopt the same approximation here.

The physical fault is discretized using $300\times50$ square elements, corresponding to $\Delta x=\Delta z=200~{\rm m}$ and a total of $15\,000$ physical fault elements. Application of the method of images
doubles the fault extent in the vertical direction, giving an extended computational fault containing $300\times100=30\,000$ elements. As required by the non-periodic spectral formulation, this extended fault is then embedded within an auxiliary Fourier domain having twice its dimensions in each in-plane direction. The resulting grid used for the forward and inverse FFTs therefore contains $600\times200=120\,000$ points. Thus, relative to the physical fault, the combined image construction and
non-periodic padding increase the number of grid points by a factor of eight.

The principal geometric, elastic, frictional, loading, and nucleation parameters are summarized in Table~\ref{tab:intersonic_parameters}.

Fault friction is governed by the rate-and-state aging law introduced in Section~\ref{sec:friction}. The evolution-effect parameter $b$ is spatially uniform, whereas the ratio $a/b$ varies with depth and along strike. Within the central portion of the fault, $|x|\leq25$ km, the depth-dependent profile is prescribed as
\begin{equation}
\frac{a}{b}(d)=
\begin{cases}
1.5-0.5\,d,
& 0\leq d<1~{\rm km},\\[3pt]
1-0.8\,(d-1),
& 1~{\rm km}\leq d<2~{\rm km},\\[3pt]
0.2,
& 2~{\rm km}\leq d\leq7~{\rm km},\\[3pt]
0.2+0.8\,(d-7),
& 7~{\rm km}<d\leq8~{\rm km},\\[3pt]
1+0.25\,(d-8),
& 8~{\rm km}<d\leq10~{\rm km},
\end{cases}
\label{eq:intersonic_ab_profile}
\end{equation}
where $d=-z=|z|$ denotes depth. The relatively low value $a/b=0.2$ within the velocity-weakening region is chosen to promote strongly unstable slip and facilitate the transition to intersonic rupture speeds. Outside $|x|\leq25$ km, the fault is velocity strengthening with $a/b=1.5$.

\begin{figure}[!t]
    \centering
    \includegraphics[width=0.49\linewidth]{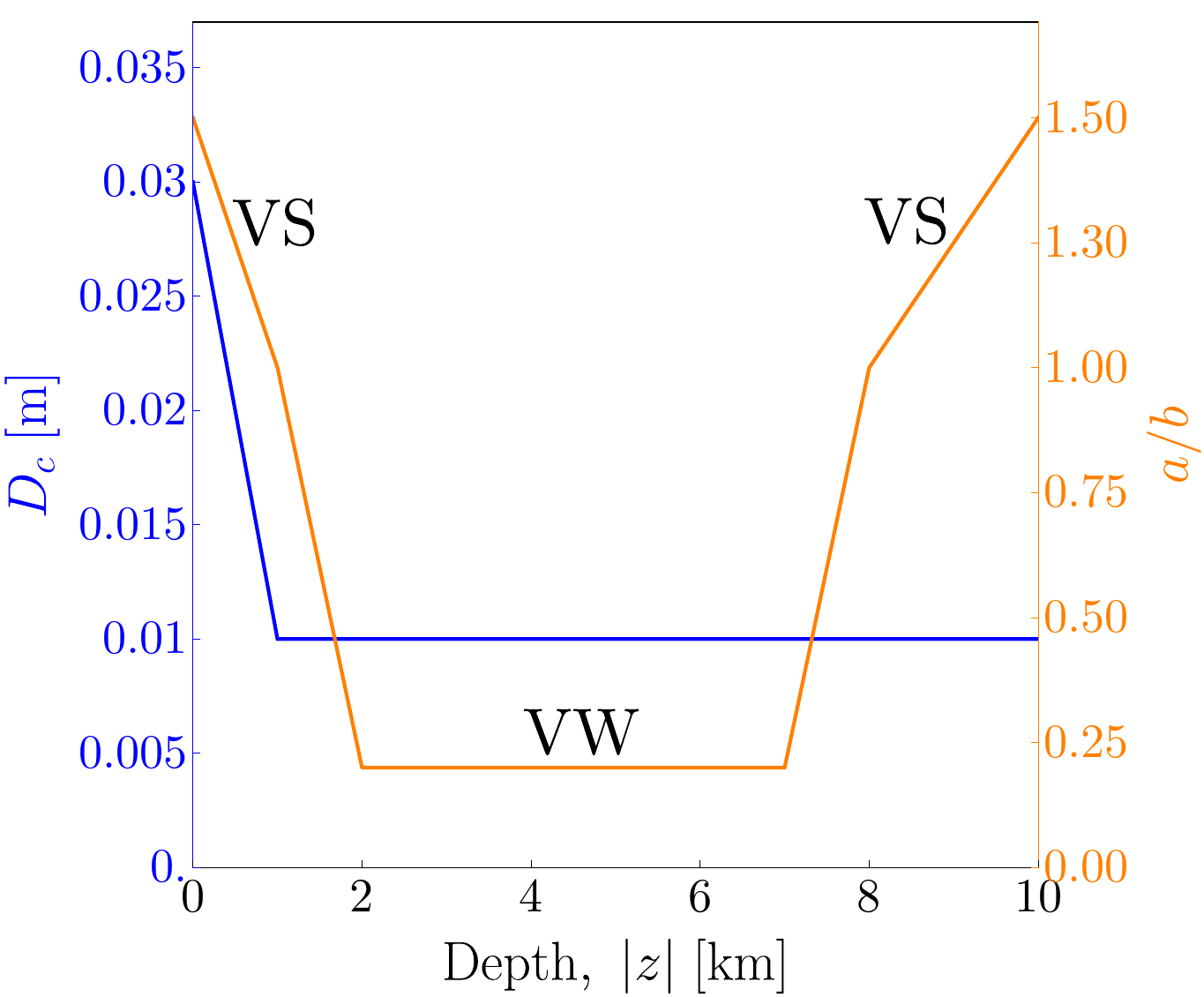}%
    \hfill
    \includegraphics[width=0.49\linewidth]{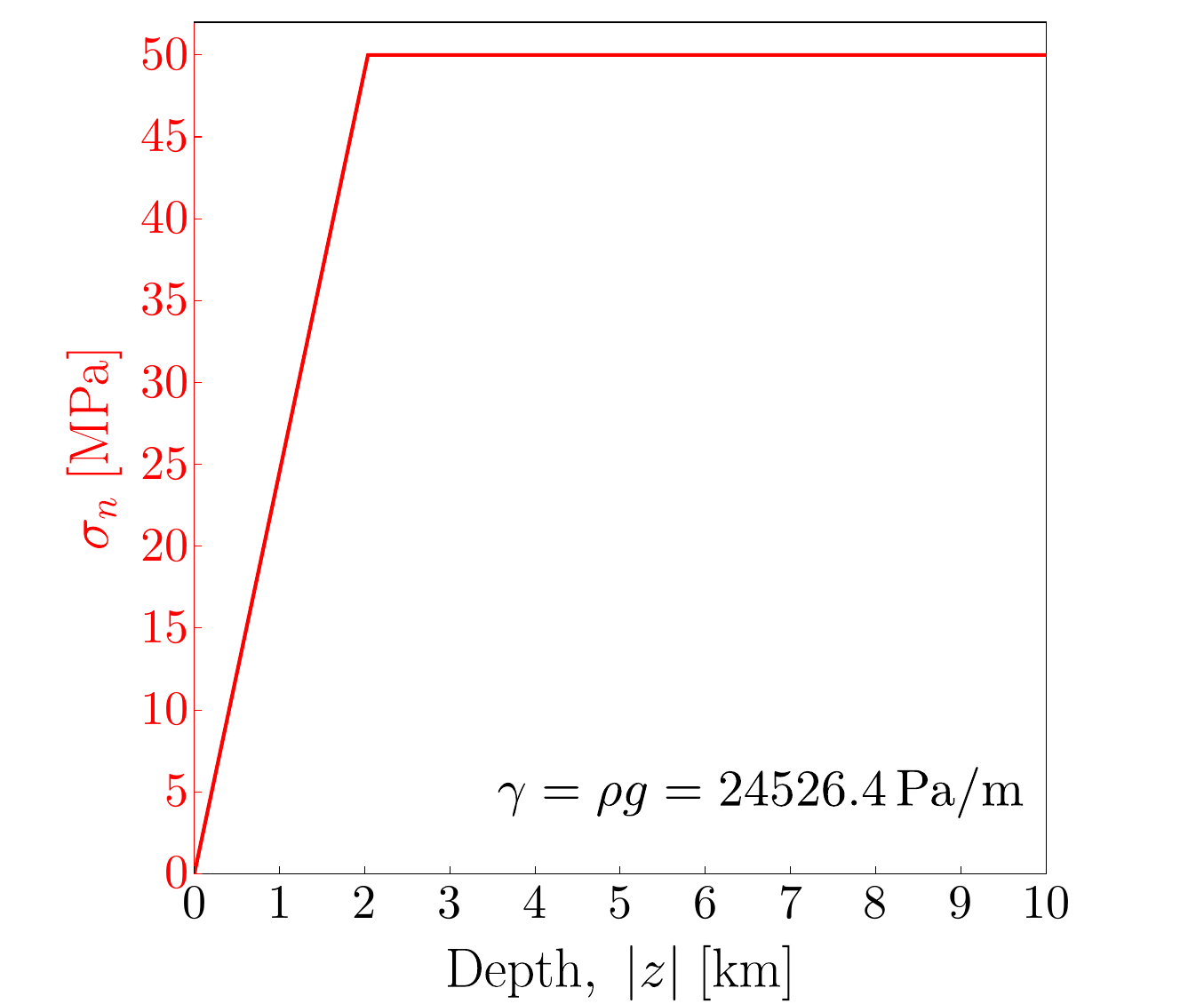}
    \caption{Left: Characteristic slip distance $D_c$ (blue) and 
    ratio $a/b$ (orange) as functions of depth, with the shallow 
    and deep velocity-strengthening (VS) regions surrounding 
    the central velocity-weakening (VW) zone. 
    Right: Compressive effective normal stress $\sigma_n$, 
    increasing lithostatically with gradient 
    $\gamma=\rho g=24526.4\,\mathrm{Pa\,m^{-1}}$ and capped 
    at $50$~MPa below approximately $2.04$~km depth.}
    \label{fig:intersonic_profiles}
\end{figure}

The characteristic slip distance also varies with depth,
\begin{equation}
D_c(d)=
\begin{cases}
D_c^{\rm surf}
+
\left(D_c^{\rm deep}-D_c^{\rm surf}\right) d,
& 0\leq d<1~{\rm km},\\[7pt]
D_c^{\rm deep},
& d\geq1~{\rm km},
\end{cases}
\label{eq:intersonic_Dc_profile}
\end{equation}
with $D_c^{\rm surf}=3\times10^{-2}$ m and
$D_c^{\rm deep}=10^{-2}$ m.

The compressive normal stress increases lithostatically with depth and is capped at $50$ MPa,
\begin{equation}
\sigma_n(d)
=
\min\left[
50~{\rm MPa},
\,\rho g d
\right].
\label{eq:intersonic_sigma_profile}
\end{equation}
For $\rho\simeq2500~{\rm kg\,m^{-3}}$, the $50$ MPa plateau is reached at a depth of approximately $2.04$ km and remains constant below. In contrast to \citet{lapusta_three-dimensional_2009}, who imposed a constant normal stress near the free surface for numerical tractability, the present formulation remains numerically stable despite the very low normal stresses in the shallowest portion of the fault. The resulting depth dependence of $a/b$, $D_c$, and $\sigma_n$ is summarized in Fig.~\ref{fig:intersonic_profiles}.

The fault is embedded within a creeping region that slips steadily in the along-strike direction at the prescribed plate rate,
\begin{equation}
V_{\rm pl}=10^{-9}\ {\rm m\,s^{-1}}, \qquad \dot{\delta}_z=0.
\end{equation}
This uniform background motion does not contribute to the elastodynamic stress perturbation; the slip rate is allowed to depart from $V_{\rm pl}$ only on the physical fault.

The fault is initialized at steady sliding at the imposed plate rate. The initial slip is set to zero, and the physical state variable is initialized at its steady-state value, $\theta_0=D_c/V_{\rm pl}$. The transformed state variable used in the numerical implementation, $\Theta=\ln\left(V_0\theta/D_c\right)$, therefore satisfies $\Theta_0=0$, since $V_0=V_{\rm pl}$.

Dynamic rupture is initiated by superimposing a localized along-strike shear-stress perturbation centered within the velocity-weakening region at $x_{\rm nuc}=20\ {\rm km}$, and $d_{\rm nuc}=4.5\ {\rm km}$ (see red star in Fig.~\ref{fig:intersonic_geometry}). The perturbation has radius $R_{\rm nuc}=1$ km and peak amplitude
$\Delta\tau_{\max}=3$ MPa. Defining
\begin{equation}
s=
\frac{
(x-x_{\rm nuc})^2+(d-d_{\rm nuc})^2
}{
R_{\rm nuc}^2
},
\end{equation}
its spatial distribution is
\begin{equation}
\Delta\tau_{\rm nuc}(s)
=
\begin{cases}
\displaystyle
\Delta\tau_{\max}
\exp\left(
1-\frac{1}{1-s}
\right),
& s<1,\\[7pt]
0,
& s\geq1.
\end{cases}
\label{eq:intersonic_nucleation}
\end{equation}

\begin{figure}[!t]
    \centering
    \includegraphics[width=0.95\linewidth]{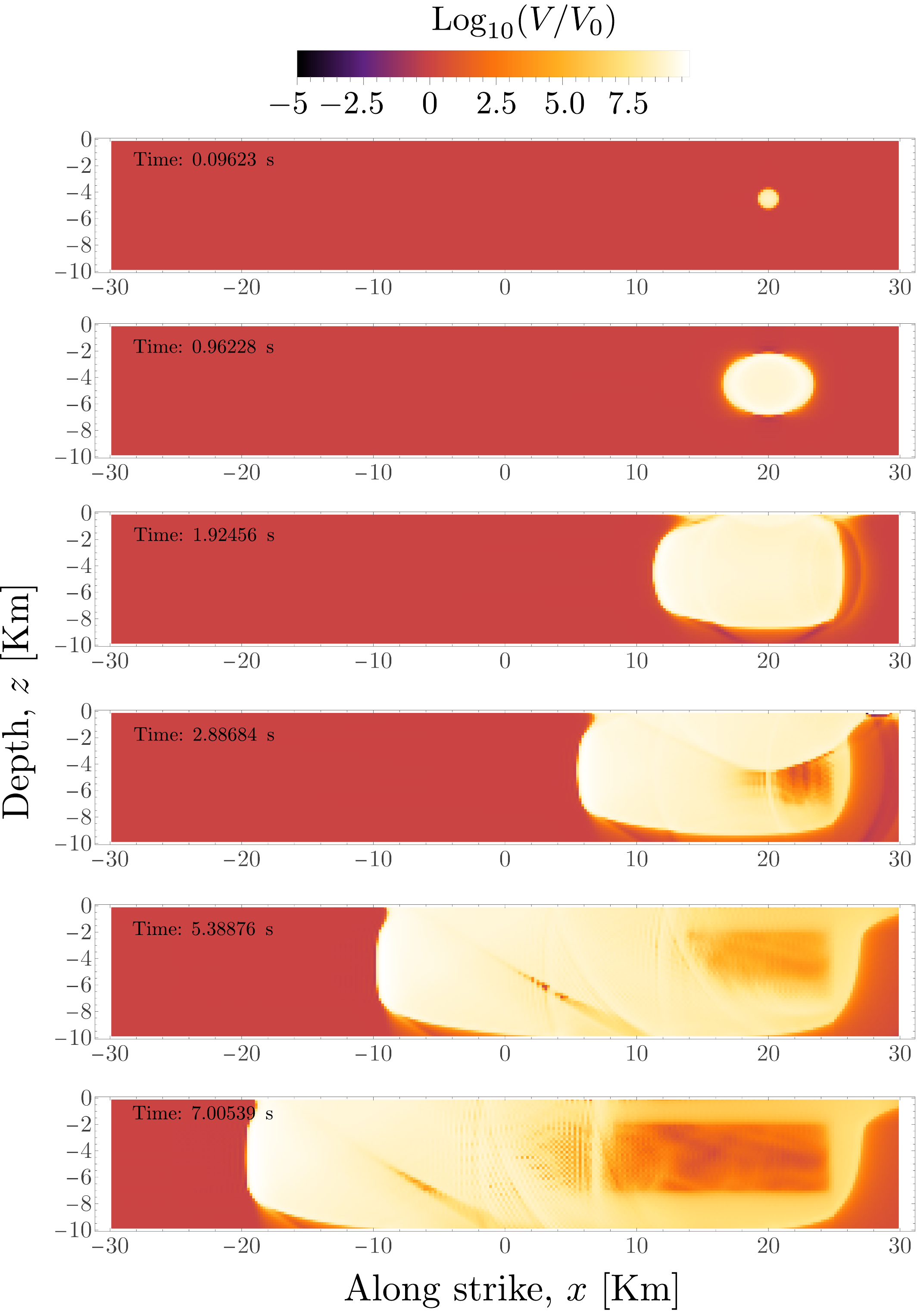}
    \caption{Evolution of the slip-rate magnitude on the physical 
    fault at selected times after nucleation. Colors indicate 
    $\log_{10}(V/V_0)$. Rupture nucleates near 
    $(x,d)=(20,4.5)$~km and subsequently expands through the 
    velocity-weakening region, with the dominant rupture front 
    propagating toward decreasing $x$.}
    \label{fig:intersonic_snapshots}
\end{figure}
\subsection{Results}
\label{sec:intersonic_results}
Figure~\ref{fig:intersonic_snapshots} shows snapshots of the evolution of the resultant on-fault slip-rate field, $V=\sqrt{V_x^2+V_z^2}$, following the imposed nucleation. The initial acceleration remains localized around the nucleation patch before developing into a dynamic rupture that expands through the velocity-weakening region. Despite the shallow velocity-strengthening region, the rupture is not arrested and propagates through it to reach the free surface. The associated elastodynamic waves are then reflected from the traction-free boundary, producing a distinct secondary disturbance in the on-fault slip-rate field. Because nucleation occurs near the positive-$x$ end of the fault, the subsequent rupture is dominated by a front propagating toward decreasing $x$.

\subsubsection{Off-fault elastodynamic field and Mach cone}
\label{sec:intersonic_mach}

To characterize the wavefield radiated by the rupture, we reconstruct the off-fault particle velocity from the computed fault slip-rate history using the three-dimensional Stokes fundamental solution for an unbounded, homogeneous, isotropic elastic medium \citep{bonnet_boundary_1999}. To remain consistent with the approximate free-surface representation introduced in Section~\ref{sec:intersonic_problem}, the reconstruction includes contributions from both the physical fault and its image. We denote their union by $\Gamma_{\rm ext} = \Gamma_{\rm phys}\cup\Gamma_{\rm img}$.

Let $\mathbf{x}$ denote a source point on $\Gamma_{\rm ext}$ and $\mathbf{y}$ an observation point in the surrounding medium, and define
\begin{equation}
r=|\mathbf{y}-\mathbf{x}|,
\qquad
\gamma_i=\frac{y_i-x_i}{r},
\qquad
\beta=\frac{c_s}{c_p}.
\end{equation}
The displacement Green's tensor, corresponding to the response to a point force applied at $\mathbf{x}$ in the $\mathbf{e}_k$ direction with impulsive time dependence $\delta(t)$, is
\begin{equation}
G_{ik}(\mathbf{y},t;\mathbf{x})
=
\frac{1}{4\pi\mu r}
\left[
B(r,t)\gamma_i\gamma_k
+
\left(
A(r,t)
+
\delta\left(t-\frac{r}{c_s}\right)
\right)\delta_{ik}
\right],
\label{eq:stokes_green}
\end{equation}
where
\begin{equation}
A(r,t)
=
\int_1^\beta
\alpha\,
\delta\left(t-\frac{\alpha r}{c_s}\right)
\,{\rm d}\alpha,
\end{equation}
and
\begin{equation}
B(r,t)
=
-3A(r,t)
-
\delta\left(t-\frac{r}{c_s}\right)
+
\beta^2
\delta\left(t-\frac{r}{c_p}\right).
\end{equation}

The corresponding stress Green's tensor, $\Sigma_{ijk}$, is obtained from Eq.~\eqref{eq:stokes_green} through the elastic constitutive relation. For the fault normal $\mathbf{n}=\mathbf{e}_y$, the associated traction kernel is
\begin{equation}
T_{ik}(\mathbf{y},t;\mathbf{x})
=
\Sigma_{ijk}(\mathbf{y},t;\mathbf{x})\,n_j.
\label{eq:stokes_traction_kernel}
\end{equation}
For the present geometry, slip occurs in the $x$- and $z$-directions, and five traction kernels are required: $T_{11}$, $T_{12}$, $T_{13}$, $T_{32}$, and $T_{33}$, with $T_{31}=T_{13}$.

The displacement representation involves the convolution of the traction Green's function with the displacement discontinuity. Differentiating this representation with respect to time gives the particle velocity in terms of the fault slip rate. Since the initial slip is zero in the present simulation, no additional initial-slip term arises.
The three components of the off-fault particle velocity are obtained by convolving these kernels with the fault slip-rate history,
\begin{equation}
\begin{bmatrix}
v_x\\
v_y\\
v_z
\end{bmatrix}
=
-
\int_{\Gamma_{\rm ext}}
\int_0^t
\begin{bmatrix}
T_{11} & T_{13}\\
T_{12} & T_{32}\\
T_{13} & T_{33}
\end{bmatrix}
\begin{bmatrix}
\dot{\delta}_x\\
\dot{\delta}_z
\end{bmatrix}
\,{\rm d}\tau\,{\rm d}\Gamma,
\label{eq:offfault_velocity}
\end{equation}
where each kernel is evaluated at
$(\mathbf{y},t-\tau;\mathbf{x})$. On the image fault, the slip-rate components satisfy the symmetry conditions introduced in Eqs.~(\ref{eq:image_x}-\ref{eq:image_z}). The minus sign in Eq.~\eqref{eq:offfault_velocity} follows from the displacement-discontinuity convention adopted here.

\begin{figure}[!t]
    \centering
    \includegraphics[width=0.65\linewidth]{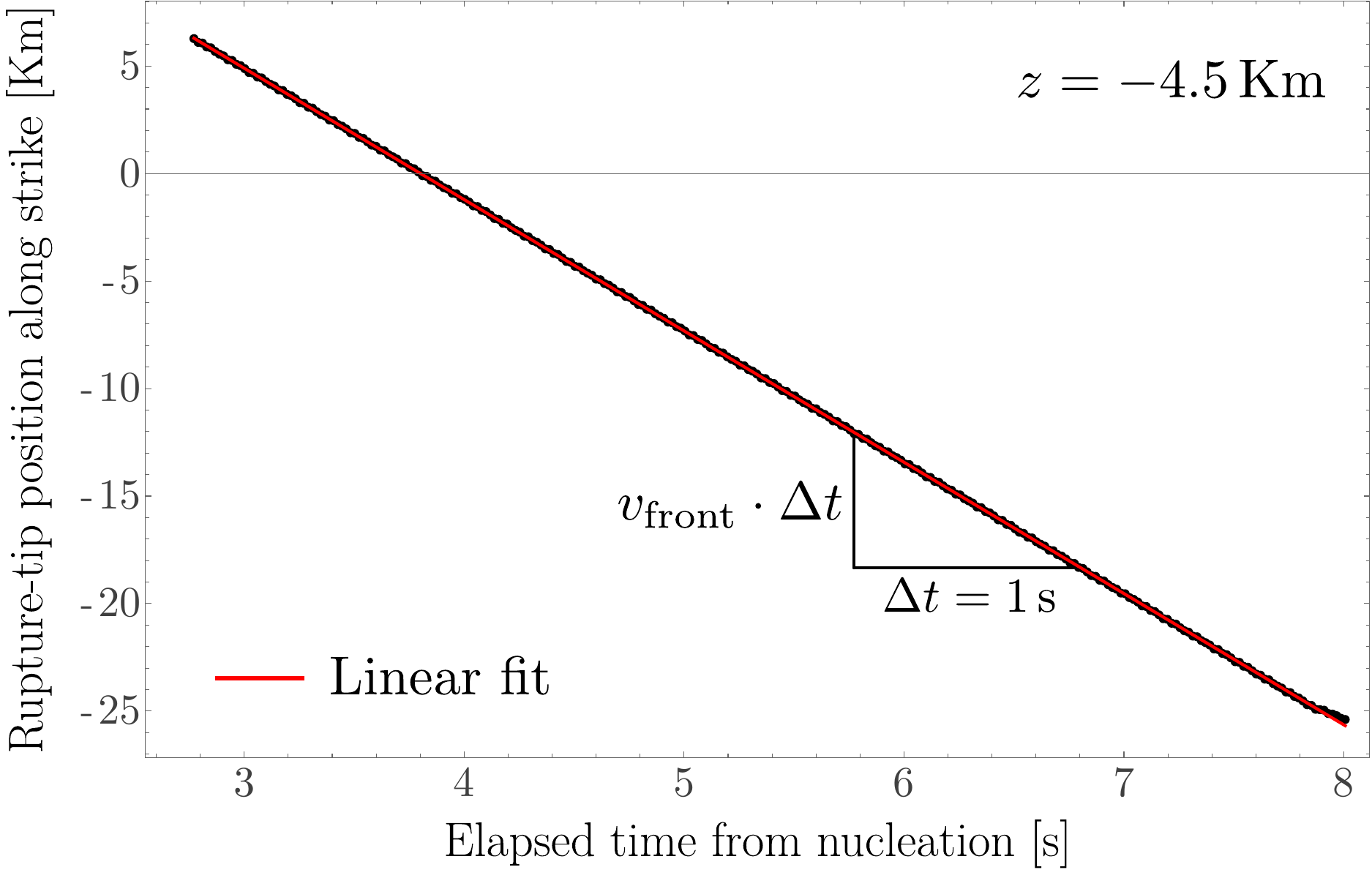}

    \vspace{0.5cm}

    \includegraphics[width=\linewidth]{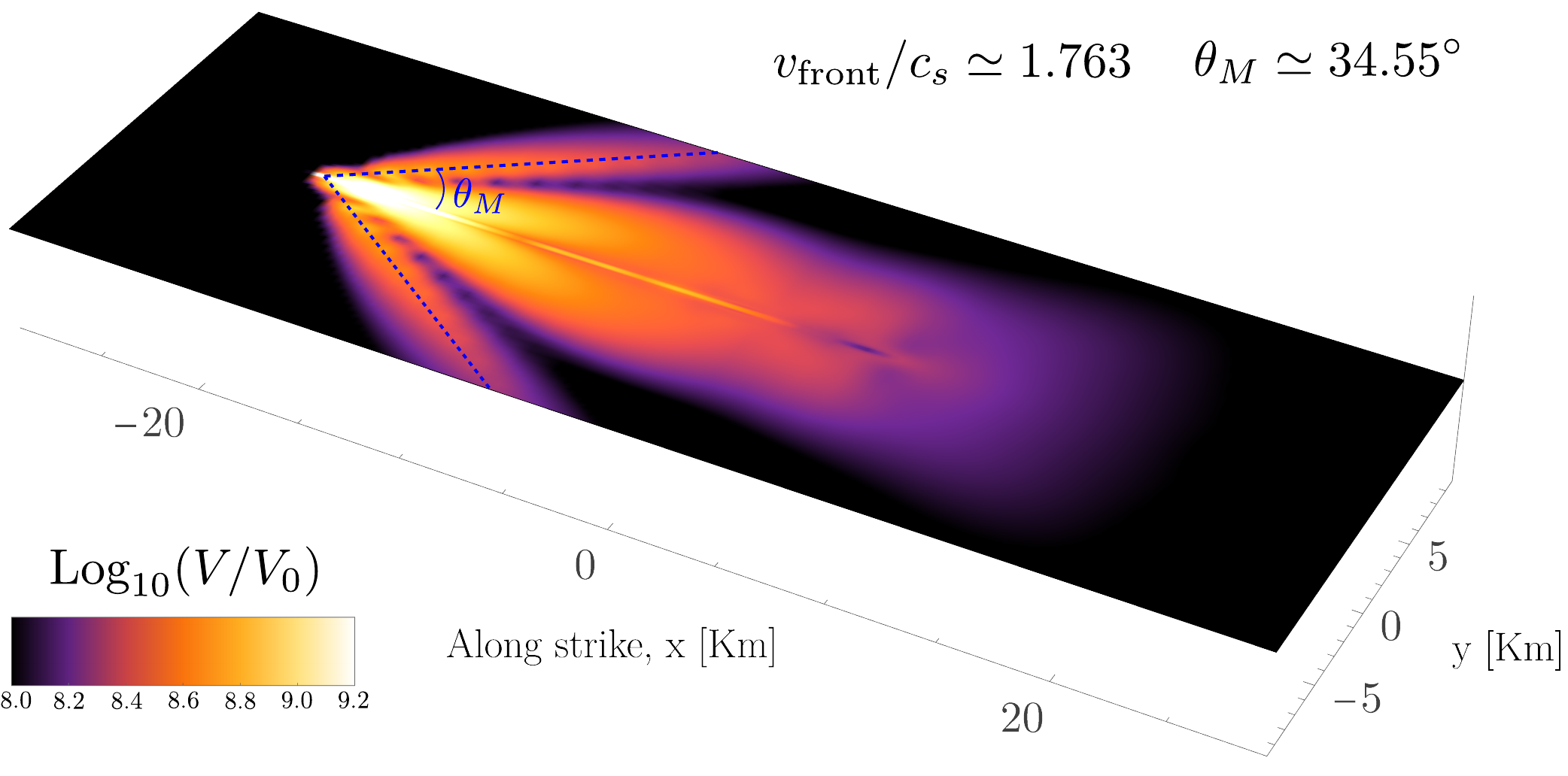}
    \caption{Top: Along-strike position of the rupture front at 
    $z=-4.5$~km as a function of time. A linear fit gives 
    $v_{\mathrm{front}}/c_s \simeq 1.763$, corresponding to 
    $\theta_M \simeq 34.55^\circ$. 
    Bottom: Reconstructed resultant particle-velocity field at 
    $z=-4.5$~km. The dashed lines indicate the Mach angle predicted 
    from $\sin\theta_M=c_s/v_{\mathrm{front}}$.}
    \label{fig:intersonic_mach}
\end{figure}

The particle-velocity field is evaluated at the centroids of a three-dimensional background mesh containing $35\,200$ cells. The mesh is refined in the fault-normal direction near the fault to better resolve the near-fault wavefield and is used exclusively for post-processing; it does not enter the SBIEM solution itself. The evaluation of the velocity field over the background mesh is parallelized across CPU cores.

Figure~\ref{fig:intersonic_mach} compares the reconstructed off-fault velocity field with the propagation of the dominant rupture front. The front is tracked along strike at $z=-4.5$~km and is  defined as the position at which the slip-rate magnitude first exceeds $0.1$~m~s$^{-1}$. The black symbols denote the resulting front positions, while the red line shows a linear fit over the approximately steady propagation regime. The slope of this fit gives the apparent propagation speed of the selected slip-rate contour, $v_{\rm front}/c_s\simeq1.763$.
This value is slightly larger than $c_p/c_s\simeq1.732$ for the elastic properties considered here. Because the front is identified through a finite slip-rate threshold rather than through a mathematical rupture tip, $v_{\rm front}$ should be interpreted as an apparent front speed associated with the selected slip-rate contour. In particular, the small excess over $c_p$ is not interpreted here as evidence for physical rupture propagation faster than the compressional-wave speed.

For a front propagating faster than the shear-wave speed, the envelope of the radiated shear waves forms a Mach front. Using the measured propagation speed of the slip-rate contour as an estimate of the rupture-front speed, the corresponding Mach angle is
\begin{equation}
\sin\theta_M=\frac{c_s}{v_{\rm front}}.
\label{eq:mach_angle}
\end{equation}
This gives $\theta_M\simeq34.55^\circ$. As shown in Fig.~\ref{fig:intersonic_mach}, the reconstructed off-fault particle-velocity field exhibits a pronounced shear-wave Mach front whose orientation closely follows this kinematic estimate. The agreement provides a direct elastodynamic signature of supershear propagation and a consistency check between the propagation of the high-slip-rate front and the independently reconstructed off-fault wavefield.

\section{Conclusions and future perspectives}

We have implemented and verified the three-dimensional non-periodic spectral boundary integral formulation of \citet{cochard_spectral_1997} for fully dynamic simulations of sequences of earthquakes and aseismic slip on finite planar faults. We have also revisited its derivation to make the connection with classical periodic SBIEM more transparent and to clarify how Fourier-space diagonalization is preserved when spatial replication is eliminated. The computational developments comprise stable evaluation of the complete mode-II and mode-III kernels using analytical limits and Taylor expansions, their pre-integration for use in an adaptive earthquake-cycle solver, and GPU acceleration of the elastodynamic history operator.

The implementation exploits the exact finite temporal support of these three-dimensional kernels. For a rectangular fault, the kernels vanish for time lags greater than $t_c=\sqrt{\ell_1^2+\ell_3^2}/c_s$, independently of the Fourier mode. This provides an exact, mode-independent limit on the required history length. In contrast, periodic kernels decay only asymptotically, so finite-memory implementations require approximate truncation of their long-time tails. The non-periodic construction also requires an auxiliary Fourier domain only twice the physical fault dimensions in each in-plane direction, allowing isolated finite-fault simulations without the larger padding domains used to suppress replica interactions in conventional periodic implementations.

The finite-memory structure also enables substantial acceleration over earthquake-cycle time scales. During slowly deforming phases, when the adaptive time step spans the complete memory window, the adopted piecewise-constant representation of the spectral slip history reduces the temporal convolution to an operation involving pre-summed modal kernels. The cost of the history operator is consequently reduced from $\mathcal{O}(N_1N_3N_t)$ to $\mathcal{O}(N_1N_3)$ per Runge--Kutta stage. When the adaptive time step is shorter than the memory window, the complete finite-memory histories are retained. Both operations are evaluated in parallel on the GPU, while circular buffers provide an efficient representation of the spectral slip histories. Together with adaptive time stepping and analytical integration of the rate-and-state aging law, these strategies provide an efficient framework for simulations spanning the widely separated time scales of earthquake cycles.

The numerical formulation was assessed through two complementary verification problems. Simulations of a circular velocity-weakening asperity recovered the regimes predicted by the linear and nonlinear stability analyses of \citet{viesca_garagash_2025}, including stable creep, recurring aseismic slip transients, and dynamic rupture. The SCEC SEAS BP7-FD-A benchmark further showed close agreement with independent solutions over a complete ten-year sequence in both slip rate and shear stress.

For the tested CPU and GPU-assisted configurations, the time-marching speedup increased with problem size, from approximately $5.34\times$ for the $40\times40$-element problem to $25.29\times$ for the $100\times100$-element problem. At the reference $80\times80$-element resolution, GPU acceleration reduced the ten-year time-marching wall-clock time from $15$~h $29$~min $56$~s to $1$~h $3$~min $28$~s, corresponding to a speedup of approximately $14.7\times$.

These time-marching gains must be considered together with the one-time cost of constructing the non-periodic kernels. At the reference resolution, kernel pre-integration required $12.72$~h using 32 CPU cores. Including this cost gives total first-simulation times of approximately $28.22$~h for the CPU workflow and $13.78$~h for the GPU-assisted workflow, corresponding to an end-to-end speedup of approximately $2.05\times$. This speedup increases as the same kernels are reused and progressively approaches the time-marching value. Over the range of resolutions considered, the measured kernel pre-integration cost increased approximately as $n^{3.95}$, with evaluation of the additional mode-II contribution accounting for approximately $96$--$97\%$ of the total preprocessing time.

The dominant memory requirement scales as $\mathcal{O}(n^3)$ under uniform refinement because the number of Fourier modes grows as $\mathcal{O}(n^2)$ and the number of stored time levels grows as $\mathcal{O}(n)$. The estimated raw storage of the two pre-integrated kernels, the two real slip-rate histories, and the two complex spectral-slip histories is approximately $1.85$~GB for the reference $80\times80$-element problem and $3.62$~GB for the $100\times100$-element discretization. Because the spectral histories are stored in fixed-length circular buffers, this storage remains bounded and does not increase with the total duration of the simulated earthquake sequence.

Beyond the computational developments, the three-dimensional formulation enables physical configurations that cannot be represented by two-dimensional reductions. Finite frictional asperities can evolve within a two-dimensional fault surface, and spatial variations of friction, characteristic slip distance, loading, or normal stress can be prescribed independently along strike and downdip. Rupture fronts are likewise finite and may evolve non-uniformly over the fault surface rather than being constrained to propagate along a single coordinate. The supershear example considered here illustrates these capabilities: rupture evolves over a finite strike-slip fault with depth-dependent properties, interacts with the approximate free-surface boundary, and generates a three-dimensional off-fault elastodynamic field containing a shear-wave Mach front. These capabilities open the possibility of studying how finite rupture-front geometry, depth dependence, and fault boundaries influence the connection between earthquake-cycle evolution and dynamic rupture.

Although the present implementation considers shear fracture modes II and III, the finite-support construction of \citet{cochard_spectral_1997} also extends to mode-I opening. The same kernel pre-integration, finite-memory treatment, and GPU-accelerated convolution strategies can therefore be applied to tensile and mixed-mode fracture problems. Likewise, the elastodynamic operator is independent of the constitutive law imposed on the fault. Rate-and-state friction was adopted here because of the focus on earthquake-cycle simulations, but slip-weakening, rate-weakening, and other constitutive relations can be incorporated without modifying the underlying spectral elastodynamic formulation.

Several extensions are particularly relevant for future applications. Coupling the formulation with fluid flow would enable fully dynamic hydromechanical simulations of fault slip and earthquake sequences driven by pore-pressure evolution or fluid injection. The additional diffusive time scales may require a more general adaptive time-stepping strategy, for example one based on direct control of the local numerical error while retaining the elastodynamic CFL constraint \citep{romanet_fully_2021}.

A further direction is the simulation of geometrically complex three-dimensional fault-zone structures. The three-dimensional non-periodic implementation presented here could provide an efficient solver for large planar portions of a fault system, while interactions involving secondary faults or non-planar geometrical features could be treated using a space--time boundary integral formulation, following the hybrid strategy developed in two dimensions by \citet{ciardo_divideandconquer_2026}. In three dimensions, maintaining the efficiency of such a hybrid formulation will require highly efficient compression of the resulting dense interaction operators, for example through efficient hierarchical-matrix techniques. Combining this compression with the finite-memory and GPU-acceleration strategies developed here provides a path toward efficient fully elastodynamic earthquake-cycle simulations on complex three-dimensional fault systems.

\section*{CRediT authorship contribution statement}

\textbf{Anubhav Roy:} Formal analysis, Validation, 
Writing -- original draft.
\textbf{Federico Ciardo:} Conceptualization, Formal analysis, 
Funding acquisition, Investigation, Methodology, 
Project administration, Software, Data curation, Supervision, 
Validation, Visualization, Writing -- original draft.
\textbf{Pierre Romanet:} Validation, Writing -- review \& editing.

\section*{Declaration of generative AI and AI-assisted technologies in the manuscript preparation process}

During the preparation of this work, the authors used ChatGPT (OpenAI) to improve the language and readability of the manuscript. After using this tool, the authors reviewed and edited the content as needed and take full responsibility for the content of the published article.

\section*{Declaration of competing interests}
The authors declare that they have no known competing financial interests or personal relationships that could have appeared to influence the work reported in this paper.

\section*{Acknowledgments}
F.C. gratefully acknowledges financial support from Northwestern  University through his faculty startup package.
This research was supported in part through the computational resources and staff contributions provided for the Quest high performance computing facility at Northwestern University which is jointly supported by the Office of the Provost, the Office for Research, and Northwestern University Information Technology.

\appendix
\refstepcounter{section}
\label{App:Appendix_A}
\section*{Appendix \thesection: auxiliary kernels}

For a generic in-plane wave vector $\boldsymbol{\kappa}=(\kappa_1,\kappa_3)$, the homogeneous quadratic polynomial matrices associated with shear fracture modes II and III are
\begin{align}
\textbf{A}^{\mathrm{II}}
&=
\begin{bmatrix}
\kappa_1^2 & 0 & \kappa_1 \kappa_3 \\
0 & 0 & 0 \\
\kappa_1 \kappa_3 & 0 & \kappa_3^2
\end{bmatrix},
\qquad
\textbf{A}^{\mathrm{III}}
=
\begin{bmatrix}
\kappa_3^2 & 0 & -\kappa_1 \kappa_3 \\
0 & 0 & 0 \\
-\kappa_1 \kappa_3 & 0 & \kappa_1^2
\end{bmatrix}.
\tag{A.1}
\label{Eqqmodes}
\end{align}
In the periodic formulation, $(\kappa_1,\kappa_3)=(k_1,k_3)$, whereas in the non-periodic
formulation, $(\kappa_1,\kappa_3)=(h_1,h_3)$.

The corresponding temporal convolution kernels are
\begin{align}
C_{\mathrm{II}}(T)
={}&
\frac{J_1(T)}{T}
+
4T
\left[
\mathcal{W}\!\left(\frac{c_pT}{c_s}\right)
-
\mathcal{W}(T)
\right]-
4\frac{c_s}{c_p}
J_0\!\left(\frac{c_pT}{c_s}\right)
+
3J_0(T),
\notag\\[4pt]
C_{\mathrm{III}}(T)
={}&
\frac{J_1(T)}{T}.
\tag{A.2}
\label{eq:app-fourier-kernels}
\end{align}
where $J_0$ and $J_1$ denote Bessel functions of the first kind of orders zero and one, respectively, and $\mathcal{W}(T)$ is defined as
\begin{equation}
\mathcal{W}(T)
=
1-
\int_0^T
\frac{J_1(x)}{x}\,\mathrm{d}x.
\tag{A.3}
\end{equation}

The kernels $K^{a}$, $K^{b}$ and $K^{c}$ are given as conditional functions as
\begin{align}
\left.
\begin{aligned}
K^{a}(c)
&=2\pi c^2t\,J_0\!\left(q_{13}ct\right),
\\[3pt]
K^{b}(c)
&=2\pi (ct)^2\frac{J_1\!\left(q_{13}ct\right)}{q_{13}ct},
\\[3pt]
K^{c}(c)
&=2\pi q_{13}\left[W\!\left(q_{13}ct\right)
-\frac{J_0\!\left(q_{13}ct\right)}{q_{13}ct}-1\right]
\end{aligned}
\right\}
&\;\;0\leq ct<\ell_{\min}.
\tag{A.4}
\label{EqKernelConditionOne}
\end{align}

\begin{align}
\left.
\begin{aligned}
K^{a}(c)
&=2c^2t\int_{-\psi_{\alpha}}^{\psi_{\alpha}}
\cos\!\left[B(ct,\psi)\right]\,\mathrm{d}\psi,
\\[3pt]
K^{b}(c)
&=\int_{-\psi_{\alpha}}^{\psi_{\alpha}}C(ct,\psi)\,\mathrm{d}\psi
+S(-\psi_{\alpha})-S(\psi_{\alpha}),
\\[3pt]
K^{c}(c)
&=\int_{-\psi_{\alpha}}^{\psi_{\alpha}}D(ct,\psi)\,\mathrm{d}\psi
+\int_{\psi_{\alpha}}^{\pi-\psi_{\alpha}}
D\!\left(\frac{\ell_{\min}}{\sin\psi},\psi\right)\,\mathrm{d}\psi
\end{aligned}
\right\}
&\;\;\ell_{\min}\leq ct<\ell_{\max}.
\tag{A.5}
\label{EqKernelConditionTwo}
\end{align}

\begin{align}
\left.
\begin{aligned}
K^{a}(c)
&=2c^2t\left[
\int_{-\psi_{\alpha}}^{-\psi_{\beta}}\cos\!\left[B(ct,\psi)\right]\,\mathrm{d}\psi
+\int_{\psi_{\beta}}^{\psi_{\alpha}}\cos\!\left[B(ct,\psi)\right]\,\mathrm{d}\psi
\right],
\\[3pt]
K^{b}(c)
&=\int_{-\psi_{\alpha}}^{-\psi_{\beta}}C(ct,\psi)\,\mathrm{d}\psi
+\int_{\psi_{\beta}}^{\psi_{\alpha}}C(ct,\psi)\,\mathrm{d}\psi
\\
&\quad+S(-\psi_{\alpha})-S(\psi_{\alpha})
+T(\psi_{\beta})-T(-\psi_{\beta}),
\\[3pt]
K^{c}(c)
&=\int_{-\psi_{\alpha}}^{-\psi_{\beta}}D(ct,\psi)\,\mathrm{d}\psi
+\int_{\psi_{\beta}}^{\psi_{\alpha}}D(ct,\psi)\,\mathrm{d}\psi
\\
&\quad+\int_{\psi_{\alpha}}^{\pi-\psi_{\alpha}}
D\!\left(\frac{\ell_{\min}}{\sin\psi},\psi\right)\,\mathrm{d}\psi
+\int_{-\psi_{\beta}}^{\psi_{\beta}}
D\!\left(\frac{\ell_{\max}}{\cos\psi},\psi\right)\,\mathrm{d}\psi
\end{aligned}
\right\}
&\;\;\ell_{\max}\leq ct<\ell_{\text{diag}}.
\tag{A.6}
\label{EqKernelConditionThree}
\end{align}

\begin{align}
\left.
\begin{aligned}
K^{a}(c)
&=0,
\\[3pt]
K^{b}(c)
&=0,
\\[3pt]
K^{c}(c)
&=\int_{\psi_{\gamma}}^{\pi-\psi_{\gamma}}
D\!\left(\frac{\ell_{\min}}{\sin\psi},\psi\right)\,\mathrm{d}\psi
+\int_{-\psi_{\gamma}}^{\psi_{\gamma}}
D\!\left(\frac{\ell_{\max}}{\cos\psi},\psi\right)\,\mathrm{d}\psi
\end{aligned}
\right\}
&\;\;\ell_{\text{diag}}\leq ct.
\tag{A.7}
\label{EqKernelConditionFour}
\end{align}
where  $C$, $S$ and $T$ are given as 
\begin{align}
C(r,\psi)
&=
\frac{2r^2\{\cos[B(r,\psi)]-1\}}{[B(r,\psi)]^2}
+\frac{2r^2\sin[B(r,\psi)]}{B(r,\psi)}, \notag\\
S(\psi)
&=
-\frac{4\sin\psi}{B(h_1,\psi)}
\sin^2\!\left[
B\!\left(\frac{\ell_{\min}}{2\sin\psi},\psi\right)
\right], \notag\\
T(\psi)
&=
\frac{4\cos\psi}{B(h_3,\psi)}
\sin^2\!\left[
B\!\left(\frac{\ell_{\max}}{2\cos\psi},\psi\right)
\right].
\tag{A.8}
\label{EqCSTFunctions}
\end{align}
in which  $B$,  $D$ are given as 
\begin{align}
B(r,\psi)
&=r(h_1\cos\psi+h_3\sin\psi), \notag\\
D(r,\psi)
&=
-\frac{2\cos[B(r,\psi)]}{r}
-\frac{2B(r,\psi)}{r}
\int_{0}^{B(r,\psi)}\frac{\sin u}{u}\,\mathrm{d}u.
\tag{A.9}
\label{EqBDFunctions}
\end{align}
Finally, 
\begin{align}
q_{13} &= \sqrt{h_1^2+h_3^2}, \qquad
\ell_{\min}=\min(\ell_1,\ell_3), \qquad
\ell_{\max}=\max(\ell_1,\ell_3), \qquad \ell_{\text{diag}}=\sqrt{\ell_1^2+\ell_3^2},\notag\\
\psi_{\alpha} &= \arcsin\!\left(\frac{\ell_{\min}}{ct}\right), \qquad
\psi_{\beta}=\arccos\!\left(\frac{\ell_{\max}}{ct}\right), \qquad
\psi_{\gamma}=\arctan\!\left(\frac{\ell_{\min}}{\ell_{\max}}\right).
\tag{A.10}
\label{EqKernelAngles}
\end{align}



\IfFileExists{bibliography.bib}{
 \bibliographystyle{elsarticle-harv}
  \bibliography{bibliography}
}{
 \PackageWarningNoLine{RoyCiardoRomanet2026}{Missing bibliography.bib; citations cannot be resolved}%
}

\end{document}